# Raman Spectroscopy of Layered Metal Chalcophosphates: From Structural Signatures to Quantum Phenomena

Rahul Rao[1],* Ruth Pachter[1], Thuc T. Mai,[1,2] Michael A. Susner[1]

[1]Foundational Technologies Directorate, Air Force Research Laboratory, Wright-Patterson AFB, OH 45433, United States

[2]AV Inc., Dayton, OH 45432, United States

*Correspondence – rahul.rao.2@us.af.mil

## Abstract

Two-dimensional (2D) layered metal chalcophosphates (MCPs) host diverse correlated and ferroic phenomena including magnetic ordering, ferroelectricity, and strong spin–lattice coupling. Their distinct crystal structures and tunable compositions govern structure–property relationships that are highly sensitive to lattice symmetry and interlayer interactions. Raman spectroscopy has emerged as a primary tool for probing these lattice dynamics, structural phase behaviors, and emergent many-body excitations. However, despite rapid growth in experimental and theoretical studies, a consolidated spectroscopic reference is missing. This review provides a systematic overview of Raman scattering in 2D MCPs by integrating experimental observations with first-principles and symmetry-based analyses. We first establish the foundational vibrational fingerprints of the MCP family using group-theory-based mode analysis, benchmarking characteristic Raman signatures against structural symmetry. Next, we discuss how polarized and low-frequency Raman spectroscopy elucidate layer-dependent behaviors, stacking configurations, atomic substitution effects, and strain-induced phonon renormalization. We place particular emphasis on temperature- and pressure-dependent Raman studies that reveal emergent quantum phenomena, such as spin–phonon and magnon–phonon coupling, structural instabilities, and ferroelectric ordering. Finally, we address current experimental challenges, including sample stability in the ultrathin limit, and outline future opportunities for advanced Raman methodologies to accelerate 2D MCP-based optoelectronic, ferroic, and spintronic technologies.

# Introduction

The isolation of graphene and the subsequent explosion of interest in other two-dimensional (2D) materials such as transition metal dichalcogenides (TMDs) has fundamentally altered the landscape of condensed matter physics and materials science. For nearly two decades, these archetypal van der Waals (vdW) materials have served as the primary platforms for exploring materials physics in the reduced-dimensionality limit [1]. However, intrinsic limitations in these early-generation 2D materials such as the absence of ferroelectric polarization and long-range magnetic ordering have restricted the utility of graphene, hBN and the majority of TMDs in next-generation spintronic and multiferroic devices.

A new avenue of research opened with the emergence of 2D metal chalcophosphates (MCPs), which constitute a structurally diverse family of ternary and quaternary vdW materials with the general chemical formula $M_1M_2P_2X_6$ (where M is a metal and X = S, Se) [2]. MCPs were first investigated in the late $20^{th}$ century, mainly as semiconducting hosts for lithium ion intercalation [3], although their magnetic properties were well-characterized in the $MPS_3$ subset of compounds such as $FePS_3$, $NiPS_3$ and $MnPS_3$ [4]. Spurred on by the rise of 2D TMDs over a decade ago (and the discovery of magnetism in monolayers of metal trihalides [5]), researchers subsequently revisited these magnetic $MPX_3$ compounds and discovered the persistence of magnetism in exfoliated flakes down to the ultrathin limit [6]. Concurrently, room temperature ferroelectricity was observed to remain in exfoliated $CuInP_2S_6$ flakes as thin as 4 nm [7]. These exciting developments encouraged further research efforts to investigate and use MCPs and related functional 2D materials in devices to advance quantum technologies. MCPs have rapidly climbed to the forefront of solid-state research because many of them naturally host coexisting and highly correlated electronic, magnetic, and structural phases within layers only a few atoms thick.

The versatility of properties in the MCPs stems from their crystal structure. Whereas TMDs are noted for their relatively simple structures involving covalent bonding of the metal atoms to the chalcogen atoms forming either trigonal prisms (H and 3R phases) or octahedra (T and T’ phases), the crystalline framework of an MCP layer is built upon a complex arrangement of different bonding types: 1) van der Waals bonding between the lamellae; 2) covalent bonds among the P and S atoms forming an ethane-like $[P_2X_6]^{4-}$ structure with the P-P bonds (taking up 1/3 of the octahedral sites) aligned parallel to the stacking direction; and 3) ionic bonding between these anionic groups and metal cations sitting in the remaining 2/3 of the octahedral sites. The diversity of cations that can allow for charge balancing these anionic groups in turn allow for the wide array of ferroic ordering present in this materials class. Monometallic and divalent cations such as $Mn^{2+}$, $Fe^{2+}$, $Co^{2+}$, and $Ni^{2+}$ carry magnetism and allow for a wide array of different magnetic structures [2,8]. When mixed monovalent and trivalent cations are incorporated into these structures, $Cu^+$ and $Ag^+$ typically evince ferroelectric ordering such as ferroelectricity (or ferrielectricity) and antiferroelectricity through symmetry breaking movements away from the lamella center. When the monovalent cations are combined with a trivalent cation known to carry magnetism such as $Cr^{3+}$, multiferroicity is manifested [9–11].

As shown in **Figure 1**, the variation in the metal cation in terms of chemistry and charge results in a variety of structural configurations. The simplest structure corresponds to the monometallic MCPs (e.g., $FePX_3$), where the metal ions are located uniformly within the octahedral sites (**Figure 1a)** forming two interpenetrating hexagonal sublattices. These were the first MCPs studied and can be considered the prototype for the entire class of materials [12,13]. Variants of the monometallic MCP structures include $M^{4+}(P_2X_6)^{4-}$ (**Figure 1b)** (where one of these sublattices is vacant, e.g. $SnP_2X_6$) and $M_{4/3}^{3+}(P_2X_6)^{4-}$ (**Figure 1c)** (where an ordered, vacant site accounts for the charge balance, e.g. $In_{4/3}P_2X_6$). The bimetallic MCPs are also structurally diverse, with a monovalent cation (either a coinage metal or a Group I element) paired together with either bi- or -trivalent metals (**Figures 1d - 1f)**. The quaternary compounds involving both mono- and bivalent metals show two monovalent cations sharing an S-bounded octahedra by migrating to the extrema near the van der Waals interface (**Figure 1d**). The quaternary compounds with mixed mono- and trivalent metals in the non-P octahedral sites can arrange themselves into two distinct structural paradigms. The first is a modification of the aforementioned prototype MCP bivalent structure where the two inter-penetrating hexagonal sublattices are filled by two separate atoms, e.g. $CuInP_2S_6$, $AgInP_2Se_6$. The second represents an interesting structural modification, seen only in the sulfide systems, where two different elements are arranged in stripes or “zig-zags” to alleviate differences in strain due to size discrepancies between the larger $Ag^+$ cation and smaller trivalent $Cr^{3+}$ or $V^{3+}$. This arrangement allows for so-called 1D ferromagnetic chains in $AgCrP_2S_6$ which are, in turn, antiferromagnetically coupled to each other [14,15]. Notably, no selenide phase has thus far been seen as exhibiting this structural modification.

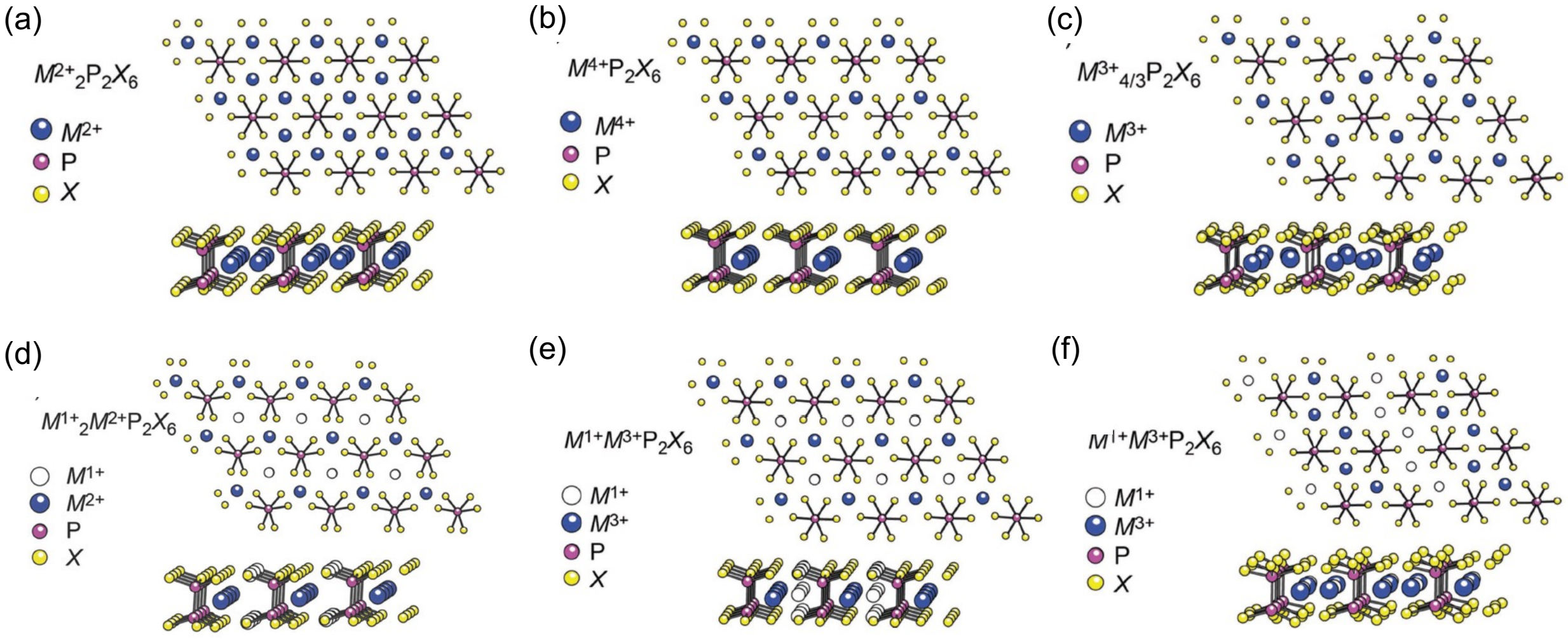

**Figure 1.** Individual layers of six crystal structures adopted by transition metal thiophosphates. (a) $M_2^{2+}(P_2X_6)^{4-}$, (b) $M^{4+}(P_2X_6)^{4-}$, (c) $M_{4/3}^{3+}(P_2X_6)^{4-}$, (d) $M_2^{1+}M^{2+}(P_2X_6)^{4-}$, (e) $M_1^{1+}M_2^{3+}(P_2X_6)^{4-}$, (f) $M_1^{1+}M_2^{3+}(P_2X_6)^{4-}$. The $M^{1+}$ sites in the upper, middle, and lower positions in the bottom of e) are partially occupied, with relative occupation depending upon temperature. Both the upper and lower $M^{1+}$ positions are fully occupied in (d). The metal–chalcogen bonds in (a)-(f) have been omitted to simplify the representation. Note the similarity between the $P_2S_6$ lattices. Reproduced with permission [2].

The large diversity in metal cations in the MCPs results in various crystal symmetries and structures, electronic band gaps, and functionalities. The properties of several known sulfur- and selenium-based MCPs are presented in **Table 1**. The electronic band gaps of these materials vary from ~1 to 3.5 eV, which covers the near infrared (NIR) to ultraviolet (UV) wavelength ranges. In general, the selenides possess lower band gaps compared to the sulfides. This can be attributed to the larger ionic radii of the Se ions, which results in a larger overlap between the Se 4*p* orbitals and metal *d* orbitals, raising the valence band maximum, and consequently lowering the band gap [16]. Because of the structural diversity and range of properties exhibited by the MCPs, Raman spectroscopy is an important tool for investigating and characterizing this family of materials. Raman spectra provide a fingerprint of the crystal structure, enabling easy identification of the material. At the same time, the spectral features are very sensitive to the local bonding environments, offering valuable insights into changes in the structural, electronic and magnetic environment of the material. The peak frequencies depend on atomic masses and bond strengths, making them sensitive to structural distortions, strain, chemical composition, and charge transfer doping. The peak widths are also sensitive to lattice disorder, and provide information about phonon lifetimes, anharmonicity, and coupling between the lattice vibrations and electronic or magnetic excitations. Changes in peak intensities and their polarization dependence can offer insights into crystal symmetry, cation ordering, and the selection rules governing the Raman-active modes. The Raman spectra can be further accentuated with the use of resonance excitation (i.e., by using a laser excitation energy close to the band gap of the material), which provides important insights that are otherwise not available through non-resonance Raman spectroscopy. Thus, as discussed further in the sections below, by combining temperature-, polarization-, and excitation energy-dependent measurements with group theoretical analysis and first-principles calculations, Raman spectroscopy offers a powerful technique for structural fingerprinting and for connecting the vibrational properties of MCPs to their structural, electronic, magnetic, and ferroic behavior.

**Table 1**. Crystal symmetries, experimentally measured band gaps (or calculated where experimental values are unavailable), functional properties and ordering temperatures of the bulk crystals for various MCPs. AFM = antiferromagnetic, FE/AFE = ferroelectric/antiferroelectric. HP indicates the high pressure phase.

| Material | Symmetry | Layer stacking | Band gap (eV) | Functional property (Magnetic model, spin order) | Ordering temperature | Transition Pressures |
|---|---|---|---|---|---|---|
| $CdPS_3$ | $C2/\mathrm{m}$ | AAA | 3.1-3.4[17,18] | | | |
| $CoPS_3$ | $C2/\mathrm{m}$ | AAA | 1.2[19] | XXZ,<br>zigzag AFM | 120 K | 17 GPa, HP-I ($P\bar{3}$) |
| $FePS_3$ | $C2/\mathrm{m}$ | AAA | 1.5-1.6[20] | Ising, zigzag AFM | 120 K | 10 GPa, HP-I ($C2/\mathrm{m}$)<br>18 GPa, HP-II ($P\bar{3}m1$) |
| $HgPS_3$ | $P\bar{1}$ | AAA | 2.68[21] | | | |
| $MnPS_3$ | $C2/\mathrm{m}$ | AAA | 3[22] | Heisenberg,<br>Néel AFM | 77 K | |
| $In_{4/3}P_2S_6$ | $P2/\mathrm{c}$ | AAA | 2.8[23] | | | |
| $NiPS_3$ | $C2/\mathrm{m}$ | AAA | 1.6[20] | XXZ, zigzag AFM | 155 K[24] | 13 GPa, HP-I ($P\bar{3}$)<br>16 GPa, HP-II ($P\bar{3}m1$)<br>24 GPa, HP-III ($P3m1$)<br>27 GPa, HP-IV ($P\bar{3}$) |
| $SnP_2S_6$ | $R3$ | ABC | 2.3[25] | | | |
| $VPS_3$ | $C2/\mathrm{m}$ | AAA | | Heisenberg, Néel AFM | | |
| $ZnPS_3$ | $C2/\mathrm{m}$ | AAA | 3.5[17] | | | |
| $AgBiP_2S_6$ | $P\bar{1}$ | | 1.7[26] | | | |
| $AgCrP_2S_6$ | $P2/a$ | | 1.35[27] | | | |
| $AgInP_2S_6$ | $P\bar{3}1c$[28] | ABAB | 2.95[29] | | | |
| $AgScP_2S_6$ | $P31c$[30] | | 2.8[31] | | | |
| $AgVP_2S_6$ | $P2/a$ | AAA | 0.44[32] | FE | | |
| $CuBiP_2S_6$ | $C2/m$ | | 2.07*[33] | | | |
| $CuCrP_2S_6$ | $P\bar{3}1c$ | ABAB | 1.2[34] | AFE, AFM | 150 K, 30 K[35] | |
| $CuInP_2S_6$ | $Cc$ [36] | ABAB | 2.8 – 2.9[37,38] | FE | | |
| $CuScP_2S_6$ | | | 2.23*[39] | | | |
| $CuVP_2S_6$ | $C2$ | AAA | | | | |
| $CdPSe_3$ | $R\bar{3}$ | ABC | 2.29[18] | | | |
| $FePSe_3$ | $R\bar{3}$ | ABC | 1.3[17] | Zigzag-type Ising AFM | 110 K | 18 GPa, HP-I ($R\bar{3}$) |
| $HgPSe_3$ | $C2/c$ | ABAB | 1.95[21] | | | |
| $In_{4/3}P_2Se_6$ | $R3$ | ABC | 1.99[40] | | | |
| $MnPSe_3$ | $R\bar{3}h$ | ABC | 2.5[17] | Néel-type Heisenberg AFM | 77 K | 25 GPa, HP-I ($C2/m$) |
| $NiPSe_3$ | $C2/m$ [41] | AAA | 0.99*[42] | Zigzag-type XXZ AFM | 206 K[4] | 6.3 GPa, HP-I ($C2/m$)<br>25.7 GPa, HP-II ($P\bar{3}1m$) |
| $VPSe_3$ | $P\bar{3}'1m$ | | 1.45*[43] | | | |
| $SnP_2Se_6$ | $R3$[44] | ABC | 1.32[44] | | | |
| $ZnPSe_3$ | $R\bar{3}$[45] | ABAB | 2.35[45] | | | |
| $AgBiP_2Se_6$ | $R\bar{3}$ | | 1.4[26] | AFE | 296 K | |
| $AgCrP_2Se_6$ | $P3_112$[46] | ABC | 1.25[46] | AFM | 42 K[46] | |
| $AgErP_2Se_6$ | $P\bar{3}1c$[47] | ABAB | 1.9[47] | | | |
| $AgInP_2Se_6$ | $P\bar{3}1c$ | ABAB | 1.44*[48] | | | |
| $AgSbP_2Se_6$ | $C2/m$ [49] | | 0.51*[49] | | | |
| $AgScP_2Se_6$ | $P\bar{3}1c$ | ABAB | 1.55[50] | | | |
| $AgVP_2Se_6$ | $C2$ | AAA | 2.14[51] | FM | 19 K[51] | |
| $CuAlP_2Se_6$ | $R\bar{3}$ [52] | ABC | | | | |
| $CuBiP_2Se_6$ | $R\bar{3}$ | | 1.2[26] | | | |
| $CuCrP_2Se_6$ | $C2/m$ | AAA | | AFM | 40 K[53] | |
| $CuInP_2Se_6$ | $P\bar{3}1c$ | ABAB | 1.85[54] | FE, AFE | 230 K[53] | |

*indicates calculated bandgap

## Aspects of theoretical methodologies

In this section we describe briefly selected aspects of Raman spectra calculations. Early work on Raman scattering in crystals [55,56] demonstrated that the measured Raman spectra can be interpreted as symmetry fingerprints of crystalline materials [57]. This implied that selection rules could be derived for lattice vibrations for IR and Raman responses [58], and normal mode symmetries could be determined from space groups, Wyckoff positions, site symmetries, and factor-group correlations [59]. Raman scattering in crystals was also formulated in terms of response functions [60], such that a Raman tensor comprises dielectric susceptibility changes when atoms move along a vibrational normal coordinate. First principles Raman calculations thus require accurate lattice dynamics and an accurate description of electronic response changes under atomic displacements. A density functional theory (DFT) finite difference formulation for non-resonant Raman activities was thereafter introduced [61]. The vibrational problem was first solved for the case where the Hessian matrix provides normal mode frequencies and eigenvectors and each normal coordinate defines a displacement. Raman activities were then obtained from derivatives of the molecular polarizability tensor with respect to these coordinates. This method evaluated response properties for slightly displaced structures and used finite differences to approximate the required derivatives. The NRLMOL implementation [62] is an example of a finite difference DFT method for calculating Raman intensities. However, a finite difference calculation over all atomic degrees of freedom can become computationally intensive because each displaced configuration requires a separate electronic response calculation. A high-order density-matrix perturbation approach [63], where Raman intensities are calculated from the second-order derivative of the electronic density matrix with respect to a uniform electric field, enabled application to large periodic systems [64] and provided a route beyond finite displacements.

Further, linear response lattice dynamics [65,66] demonstrated that interatomic force constants can be expressed as second derivatives of the Born-Oppenheimer ground-state energy with respect to nuclear coordinates. Following the notation of Baroni *et al*.,[67] the Hessian can be written as

$$\frac{\partial^2 E(\boldsymbol{R})}{\partial \boldsymbol{R}_I \partial R_J} \equiv -\frac{\partial \boldsymbol{F}_I}{\partial \boldsymbol{R}_J} = \int \frac{\partial n_{\mathbf{R}}(\boldsymbol{r})}{\partial \boldsymbol{R}_J} \frac{\partial V_{\mathbf{R}}(\boldsymbol{r})}{\partial \boldsymbol{R}_I} \, d\boldsymbol{r} + \int n_{\boldsymbol{R}}(\boldsymbol{r}) \frac{\partial^2 V_{\mathbf{R}}(\boldsymbol{r})}{\partial \boldsymbol{R}_I \partial \boldsymbol{R}_J} \, dr + \frac{\partial^2 E_N(\boldsymbol{R})}{\partial \boldsymbol{R}_I \partial \boldsymbol{R}_J}, \tag{1}$$

where $\frac{\partial \boldsymbol{F}_I}{\partial \boldsymbol{R}_J}$ is the force acting on nucleus I in the electronic ground-state, $n_{\mathbf{R}}(\boldsymbol{r})$ is the ground-state electron density for nuclear configuration $R$, $V_{\mathbf{R}}(\boldsymbol{r})$ is the electron-nucleus external potential, and $E_N(\boldsymbol{R})$ is the electrostatic interaction between different nuclei. Combining this response method with the Kohn-Sham (KS) equations of DFT [68,69] led to DFPT [70,71]. For a general perturbation parameter $\lambda$, the first and second derivatives of the electronic ground-state energy are given by

$$\frac{\partial E}{\partial \lambda_i} = \int \frac{\partial V_\lambda(\mathbf{r})}{\partial \lambda_i} \, n_\lambda(\mathbf{r}) \, d\mathbf{r} \tag{2}$$

and

$$\frac{\partial^2 E}{\partial \lambda_i \partial \lambda_j} = \int \frac{\partial^2 V_\lambda(\mathbf{r})}{\partial \lambda_i \partial \lambda_j} \, n_\lambda(\mathbf{r}) d\mathbf{r} + \int \frac{\partial n_\lambda(\mathbf{r})}{\partial \lambda_i} \frac{\partial V_\lambda(\mathbf{r})}{\partial \lambda_j} \, d\mathbf{r}. \qquad (3),$$

such that once the first-order electronic response is known, second derivatives of the energy can be evaluated without explicitly constructing a full set of independently displaced structures. The DFPT response method was generalized for computations of nonlinear optical susceptibilities, Raman efficiencies and electro-optic tensors [72]. This method treats Raman tensors as mixed higher-order response functions involving electric field and atomic displacement perturbations. An efficient method for calculating Raman spectra of solids with impurities, alloys, and other large cell features was also introduced [73].

As mentioned above, consideration of resonant Raman spectroscopy, where the laser energy is close to an electronic excitation, is of interest. For example, when excitonic effects were taken into account for Si [74], a tenfold increase in the intensity was observed, obtaining improved agreement with experimental data. A finite difference scheme was employed on the dielectric function obtained by $G_0W_0$ (Green’s function approximation with a screened Coulomb interaction W) quasiparticle calculations performed with BSE (Bethe-Salpeter equation) calculations to account for excitonic electron-hole interactions. A second-order resonant Raman method that explicitly included exciton-phonon coupling was developed and implemented, and applied with excellent agreement with experiment, thus further extending the treatment of resonant Raman scattering [75]. A comprehensive theoretical approach for resonant Raman scattering has been further developed [76], involving a sum over intermediate electronic states, electron-photon coupling, electron-phonon coupling, and finite lifetimes of excited states. Nonadiabatic exciton-phonon coupling was treated in the Raman spectroscopy of layered materials [77].

In the context of resonant and double resonant Raman prediction of observables, the Quantum ESPRESSO (QE) program [78–80] can provide the ground state electronic bands, phonon dispersions, and DFPT values used as inputs to Raman workflows. Whereas first-order resonant Raman scattering generally samples phonons near the Brillouin zone center ($\Gamma$ point), double resonance pathways can involve finite-$q$ phonons connected through electronic scattering processes. The electronic bands, phonon dispersions and electron-phonon matrix elements must be evaluated or interpolated on sufficiently dense k- and q-point grids. The EPW software package [81] uses Wannier-Fourier interpolation to evaluate electron-phonon coupling matrix elements efficiently on the dense Brillouin-zone grids that are used for resonant and double resonant Raman processes. In this case, the electron-phonon matrix element is obtained from a modified EPW code [81].

The QR2 implementation was introduced as an open source program for double resonance Raman spectra [82]. The method is designed to calculate resonance and double resonance Raman spectra using electronic and phonon dispersions, electron-phonon matrix elements, and polarization-dependent Raman amplitudes. We note that resonance Raman involves a phonon scattering event close to the $\Gamma$ point, allowing the photoexcited carrier to recombine with the hole, while double resonance Raman involves finite-$q$ phonons, often in pairs with opposite momenta, so it can probe phonons away from $\Gamma$ and reveal information about electronic dispersion and electron-phonon coupling across the Brillouin zone, serving as a promising basis for future applications.

Considerations in launching computational Raman predictions for MCPs include the magnetic order and cell size, possible inclusion of U, J corrections and spin-orbit coupling, corrections for London dispersion, and specific computational parameters to ensure the quality of the results. Employed exchange-correlation functionals in DFT include, among others, PBE,[83] PBEsol that was parametrized for solids [84], SCAN [85], hybrid functionals such as PBE0 [86], a range-separated functional, e.g., HSE [87], or possibly LDA [88]. In addition, a correction for London dispersion (e.g. Grimme’s D3 correction) is used [89]. For structural relaxation and harmonic phonons, PBEsol or a semi-local functional combined with a dispersion treatment, such as PBE+D3 or SCAN+rVV10, would be appropriate to be benchmarked against experimental in-plane and interlayer lattice parameters. However, semi-local functionals commonly underestimate band gaps, and therefore a range separated functional, e.g., HSE, or a quasiparticle method such as $G_0W_0$, could be considered for electronic transitions, while BSE calculations are required when excitonic effects are important. The electronic structure software package Vienna Ab initio Simulation Package (VASP)[90,91] employs the projector augmented wave (PAW) pseudopotential [92].

Phonopy is an open source phonon package for lattice dynamics workflows from first principles force constants [93], and provides phonon frequencies, eigenvectors, irreducible representations, normal modes, displacement patterns, density of states (DOS), and visualization phonon data. In finite difference Raman workflows, Phonopy is used to generate and analyze normal modes, while dielectric tensors or polarizabilities are computed by an electronic structure code for structures displaced along those modes, as used in efficient solid-state Raman workflows [94]. In a finite difference approach for the Raman tensors, the zone-center phonons and normal mode eigenvectors are calculated from finite atomic displacements; the structure is then displaced along each normal coordinate, the dielectric tensor is computed for each displaced structure, and Raman tensors are obtained from numerical derivatives of the dielectric susceptibility with respect to the normal coordinate. Phonopy-Spectroscopy extends the software with tools for simulating spectra [95], and available at https://github.com/skelton-group/Phonopy-Spectroscopy.

DFPT is implemented in the ABINIT DFT electronic structure software package [96,97] for calculating responses to atomic displacement and electric field perturbations. The Raman tensor in ABINIT is obtained from a mixed third derivative of the total energy with respect to two electric fields and one atomic displacement [72]. As mentioned, the QE electronic structure software package (open source) [78–80] includes a non-resonant Raman functionality in the phonon code using the second-order response formalism. The CRYSTAL periodic electronic structure code is based on localized Gaussian-type basis sets [98,99]. The Raman implementation is associated with coupled-perturbed Hartree-Fock or KS response theory, where analytical derivatives of the polarizability with respect to normal modes provide Raman intensities for periodic systems [100].

We note that machine-learned interatomic potentials (MLIPs) are of interest in this context, and have been applied to ferroelectric $CuInP_2S_6$. For example, experiments indicated anomalous polarization switching in $CuInP_2S_6$ under an applied field, but the transition is of order-disorder, requiring thermal sampling over large cells and long times. Training a machine-learned potential on a DFT dataset enabled large-scale atomistic simulation of the temperature-driven order-disorder transition, and the switching mechanism that emerged is not the domain-wall motion but the flipping of individual Cu dipoles [101]. Experiment combined with simulations based on a MLIP were also used to explain higher-order polarization states in $CuInP_2S_6$ [102]. The MLIP was built with a dataset spanning the bulk phase and monolayer through quadlayer films, and trained against DFT reference data. The simulations attributed the double, quadruple and sextuple states to one, two and three ferroelectric domains respectively, coupled antiferroelectrically across the domain boundaries, with Cu ion migration. Further, using a MLIP, the phonon free energies were calculated across configurations in $CuInP_2S_6$, which would be prohibitive at DFT cost, and found that intralayer ferroelectric ordering has the lower phonon free energy already in the monolayer, that this preference persists with increasing thickness, and that interlayer coupling contributes only marginally [103]. Including the vibrational contribution therefore reversed the ordering, such that the ferrielectric state became the finite-temperature ground state for multilayers, in agreement with experiment. The bilayer remains antiferroelectric, so the effect is thickness dependent.

A group theoretical approach considering Raman tensors provides information regarding sample orientation, crystallinity, and even symmetry-breaking phase transitions in MCPs. To experimentally achieve this, it is necessary to use polarization-resolved Raman spectroscopy. A review of the experimental methodology, application on examples with and without anisotropic Raman tensors and some of the associated pitfalls can be found in Ref. [104]. In the case of MCPs, the materials can be generally divided into crystals with and without 3-fold rotational symmetry (i.e., $C2/\mathrm{m}$ vs. $R\bar{3}$) at room temperature. Note that, although an individual layer might contain this 3-fold symmetry, the stacking order can break it. Therefore, the Raman tensor measurement in these layered materials can be easily influenced by crystal defects such as stacking faults. The more intriguing aspect comes from the lowering of symmetry that might occur due to magnetic ordering. The spin-only magnetic structure, which includes time-inversion (even or odd) symmetry, can be very different from the crystallographic one. The influence of the magnetic (spin) structure on the phonon (lattice) is an active field of research and is heavily dependent on the microscopic details of each material. However, since spin-orbit coupling (SOC) is the fundamental mechanism tying the electron spins and lattice ions together, MCPs with higher SOC metals tend to show more dramatic spin-lattice effects [105,106].

## Raman modes of monometallic MCPs

We start with the monometallic MCPs, which are structurally simpler than the bimetallic MCPs. As listed in Table 1, most of the $MPS_3$ compounds correspond to the centrosymmetric $C2/\mathrm{m}$ space group with monoclinic crystal structures. The exception is $SnP_2S_6$, which contains an ordered array of $Sn^{4+}$ ions and vacant sites, resulting in a non-centrosymmetric chiral $R3$ symmetry. Similarly, $In_{4/3}P_2S_6$ is structurally similar to $SnP_2S_6$ but contains ordered arrays of $In^{3+}$ ions and vacant sites in the lattice; this material belongs to the $P2/\mathrm{c}$ space group. Thus, despite the differences in crystal structures, most of the $MPX_3$ materials exhibit similarities in their vibrational modes [107–109] at room temperature. Taking $FePS_3$ as an example, the bulk form corresponds to the $C_{2h}$ point group, with a unit cell comprising two formula units ($Fe_2P_2S_6$) in each layer. The irreducible representation of the $\Gamma$ point modes is given by $\Gamma = 8A_\mathrm{g} + 6A_\mathrm{u} + 7B_\mathrm{g} + 9B_\mathrm{u}$. For exfoliated flakes of 2D materials, the typical spectral collection configuration is in the backscattered geometry where the laser is incident perpendicular to the stacking axis of the material. Thus, in the backscattered geometry there are 15 measurable Raman-active phonon modes ($8A_\mathrm{g}$ and $7B_\mathrm{g}$).

The unit cells of the $MPSe_3$ materials (e.g. $CdPSe_3$, $FePSe_3$ and $MnPSe_3$) are similar, each containing two $M^{2+}$ ions and one $P_2Se_6$ cluster. While the overall crystal structure of the $MPSe_3$ compounds crystallizing in the $R\bar{3}$ space group ($C_{3\mathrm{i}}$ point group) is rhombohedral, the $M^{2+}$ ions are arranged within the octahedra in two interpenetrating hexagonal lattices. Note that some studies have reported slight structural distortions in these materials, resulting in a non-centrosymmetric $R3$ symmetry [107]. $NiPSe_3$ is an exception, reportedly corresponding to the monoclinic $C2/\mathrm{m}$ space group [41], although this has yet to be experimentally verified. Additionally, $In_{4/3}P_2Se_6$ and $SnP_2Se_6$ belong to the non-centrosymmetric $R3$ space group. Returning to the bulk $MPSe_3$ ($CdPSe_3$, $FePSe_3$ and $MnPSe_3$), considering the $C_{3\mathrm{i}}$ point group and 10 atoms per primitive cell, 30 phonon modes are expected at the $\Gamma$ point. 3 of these modes are acoustic and the other 27 are optical modes. The irreducible representation for these $MPSe_3$ materials in their bulk forms is given by $\Gamma = 3A_{1\mathrm{g}} + 2A_{2\mathrm{g}} + A_{1\mathrm{u}} + 4A_{2\mathrm{u}} + 5E_\mathrm{g} + 5E_\mathrm{u}$. Thus, there are 8 Raman-active modes that can be measured in backscattering geometry [110].

The symmetries of a monolayer differ in comparison to those exhibited by the bulk material. The point groups for the nonmagnetic and antiferromagnetic (AFM) ordered phases is $D_{3d}$ [107,111]. In this case, the irreducible representation for a monolayer is given by $\Gamma = 3A_{1\mathrm{g}} + 2A_{2\mathrm{g}} + A_{1\mathrm{u}} + 4A_{2\mathrm{u}} + 5E_\mathrm{g} + 5E_\mathrm{u}$, resulting in 8 Raman modes ($3A_{1\mathrm{g}}$ and $5E_\mathrm{g}$) that can be measured in the backscattering configuration (the $A_{2\mathrm{g}}$ modes are forbidden in the backscattered spectra) [107,112]. For the zigzag AFM phases (e.g. $FePS_3$, $NiPS_3$ and $CoPS_3$) below the Néel temperature ($T_\mathrm{N}$), the point group is $C_{2h}$. The corresponding supercells are larger and result in 60 vibrational modes. The irreducible representations at the zone center are given by $\Gamma = 16A_\mathrm{g} + 14A_\mathrm{u} + 12B_\mathrm{g} + 18B_\mathrm{u}$; thereby giving 28 Raman-active ($A_\mathrm{g}$ and $B_\mathrm{g}$) modes [111].

To compare between the sulfides and selenides, we show in **Figure 2a** room temperature polarized Raman spectra from bulk single crystals of $FePS_3$ and $FePSe_3$, collected with 633 nm excitation. It is immediately apparent looking at the two spectra that many of the peaks in $FePSe_3$ occur at lower frequencies compared to $FePS_3$. This can be attributed to the heavier Se atoms occupying the $P_2Se_6$ octahedra in $FePSe_3$, resulting in longer bond lengths and lower peak frequencies. Overall, 8 peaks can be seen in the Raman spectrum of $FePS_3$, and 5 peaks in the spectrum from $FePSe_3$ at room temperature. The number of observed peaks is lower than expected according to the symmetry considerations described above. This can be attributed to a combination of lower cross-sections and thermal broadening and merging of peaks with closely spaced frequencies at room temperature; indeed, the number of observed peaks at liquid helium temperatures is closer to the number of expected modes [113].

The most intense peaks occur around 378 $cm^{-1}$ and 215 $cm^{-1}$ in $FePS_3$ and $FePSe_3$, respectively ($A_g^6$ and $A_g^2$ for $FePS_3$ and $FePSe_3$, respectively, **Figure 2a**). These peaks are highly polarized ($A_g$ symmetry), and correspond to the symmetric out-of-plane valence vibrations (stretching) of the $PX_3$ units within the $P_2X_6$ octahedra [$\nu(PS_3)$], with the chalcogen and phosphorus atoms moving in opposite directions [107,113]. The corresponding atomic displacements for this mode are depicted schematically in **Figure 2b**. All $MPX_3$ materials exhibit this intense peak, and their frequencies are largely independent of the metal cation in the structure [17,111–113]. The next two intense modes in the Raman spectrum occur around 246 and 277 $cm^{-1}$ (158 and 168 $cm^{-1}$) in $FePS_3$ ($FePSe_3$). Of these two peaks, the higher frequency peak (277 $cm^{-1}$ in $FePS_3$ and 168 $cm^{-1}$ in $FePSe_3$) involves in-plane and out-of-plane twisting of the $P_2X_6$ octahedra. The symmetries for these two modes in $FePS_3$ and $FePSe_3$ are $A_g/B_g$ and $E_g$, respectively, **Figure 2c**). The lower frequency mode at 246 $cm^{-1}$ in $FePS_3$ labeled $A_g^4$ (158 $cm^{-1}$ in $FePSe_3$, labeled $A_g^1$) corresponds to out-of-plane vibrations of the chalcogen atoms (**Figure 2d**). The three lower frequency peaks below 230 $cm^{-1}$ in $FePS_3$ are mixed modes with $A_g$ and $B_g$ symmetry. Similarly, the two peaks below 150 $cm^{-1}$ in $FePSe_3$ possess $E_g$ symmetry ($E_g^1$ and $E_g^2$ in **Figure 2a**, at 73 and 113 $cm^{-1}$, respectively). These peaks correspond to deformation of $P_2X_6$ units [$\delta(P_2X_6)$] and in-plane vibrations of the metal ions. The lowest frequency modes (between 0 – 100 $cm^{-1}$) are dominated by extended range translation of the metal cations. These modes are described further in a following section in terms of their behavior below the magnetic ordering temperature in the $MPX_3$ compounds. Finally, in $FePS_3$, a few weak intensity peaks can also be observed at high frequencies, between 500 and 600 $cm^{-1}$ [113–115]. These peaks, which are more intense in the other $MPS_3$ materials [116], can be attributed to a combination of in-plane and out-of-plane stretching of the $P_2S_6$ units, with a large contribution from the P-P dimers [$\nu(PP)$].

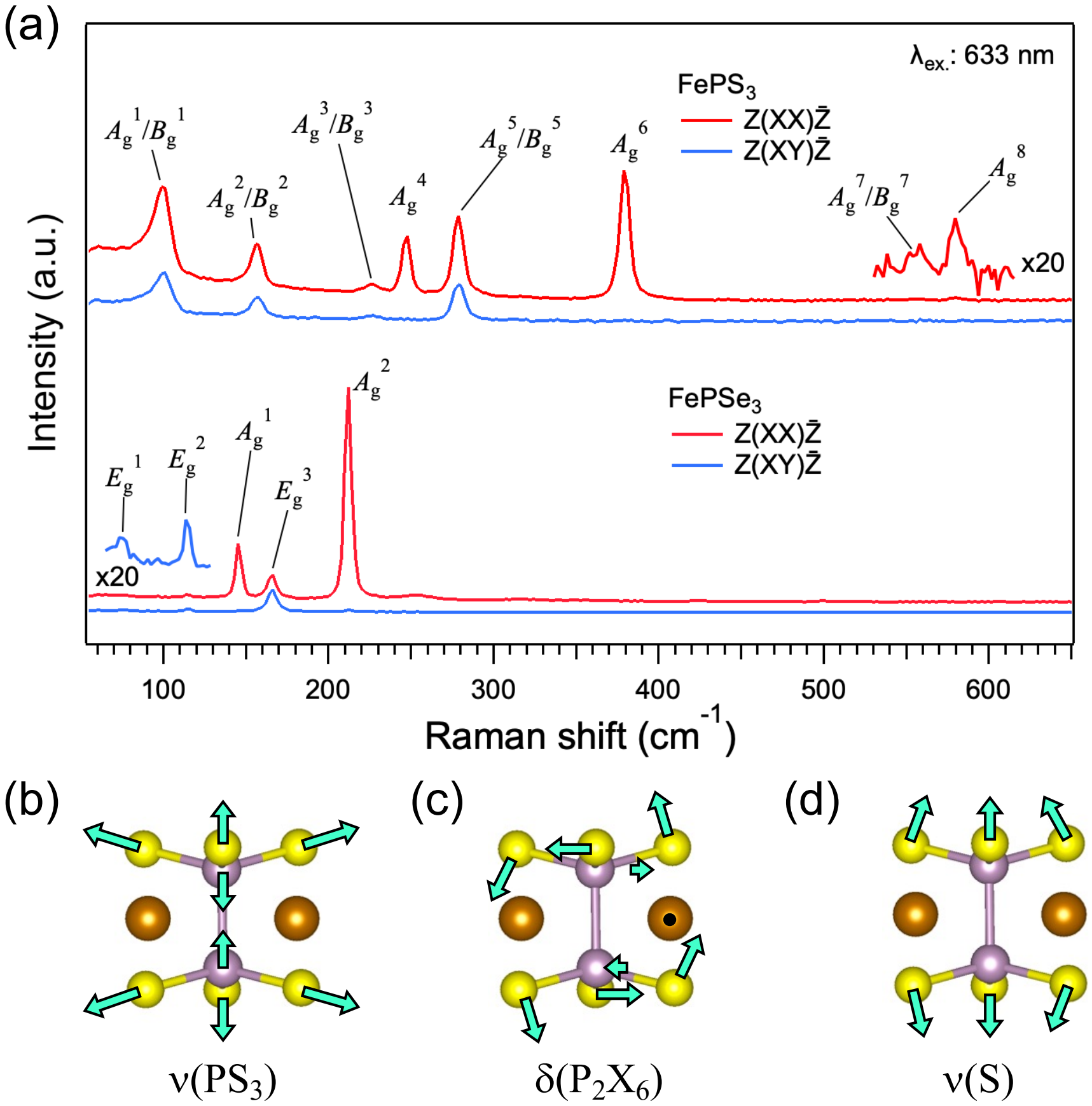

**Figure 2**. (a) Room temperature polarized Raman spectra (collected with 633 nm excitation) from bulk $FePS_3$ and $FePSe_3$ single crystals. The polarization configurations are given in the standard Porto notation. (b) – (d) Eigenvectors of the atomic displacements for three vibrational modes common to the sulfur- and selenium-based monometallic MCPs.

On the theoretical front, Bernasconi *et al.* [107] first studied the lattice dynamics of layered $MPX_3$ compounds by combining room temperature Raman and IR measurements with lattice dynamical calculations. The calculations used an axially symmetric short range force constant model based on two-body potentials, separating each interaction into a radial force constant and a tangential force constant that were fitted to the experimental data. Coulomb interactions were not included, because the available experimental data was insufficient. Eight classes of short-range interactions were included and interactions between different metallic planes were neglected. The initial parameter fitting was carried out using least squares, followed by manual refinement to reproduce trends across the transition metal series and between sulfides and selenides. Phonon dispersion curves were then calculated for $MnPS_3$, $FePS_3$, $NiPS_3$, $ZnPS_3$, and $FePSe_3$. Their calculated results indicated that high frequency Raman modes (i.e. those above roughly 300 $cm^{-1}$ in sulfides, and above roughly 200 $cm^{-1}$ in selenides) are nearly dispersion-less internal vibrations of the $P_2X_6$ group, dominated by P-X and P-P radial force constants. The Raman peak near 580 $cm^{-1}$ in the $MPS_3$ compounds was assigned mainly to P-P stretching, where in $FePSe_3$ the analogous mode occurs near 500 $cm^{-1}$. The intense Raman band near 380 $cm^{-1}$ in sulfides, or near 218 $cm^{-1}$ in $FePSe_3$, was assigned to internal $P_2X_6$ vibrations. Lower frequency Raman modes were found to involve significant metal and chalcogen motion. The Raman mode near 280 $cm^{-1}$ in the $MPX_3$ materials contains a metal cation contribution, but the frequency changes little for Mn, Fe, Ni, and Zn because metal mass effects are compensated by changes in the M-X force constants. The Raman mode near 250 $cm^{-1}$ was assigned to the relatively rigid motion of chalcogen planes which modulates the vDW gap. Modes below about 220 $cm^{-1}$ depended mainly on tangential force constants and involved bond bending character.

Hashemi *et al.* [111] reported a comprehensive computational investigation of monolayer $MPX_3$, in particular $MgPS_3$, $MgPSe_3$, $MnPS_3$, $MnPSe_3$, $FePS_3$, $FePSe_3$, $NiPS_3$, $NiPSe_3$, $ZnPS_3$, $ZnPSe_3$, $CdPS_3$, and $CdPSe_3$. Nonmagnetic and AFM systems were modeled using VASP with the PAW potential and the PBE functional, and computational details are listed in the publication. Phonon dispersions and dynamical stability were calculated with Phonopy using finite displacements. Phonon dispersions were calculated by finite displacements rather than DFPT because the flexural mode near $\Gamma$ was better described in that case. Raman polarizability tensors and elastic constants were calculated with DFPT. A PBE+U comparison for $FePS_3$ (U = 3.5 eV) on Fe *d* orbitals was also performed, but it did not improve the Raman features. Reasonable agreement was obtained between calculated Raman spectra and available bulk experimental spectra [111], as many Raman active modes are largely confined within individual layers. The calculated spectra indicated that selenides are shifted to lower wavenumber relative to sulfides, while the metal atom mainly affects low frequency modes. Low frequency $E_g$ modes involved rotation of the $P_2X_6$ cluster and metal in-plane motion, while intermediate modes involved $P_2X_6$ stretching and breathing, with the strongest Raman peak assigned to an $A_{1g}$ breathing mode of the $P_2X_6$ cluster.

DFT calculations for $MnPSe_3$ were undertaken by Xie *et al.* [110], using VASP and Phonopy, employing the finite displacement method. The PBE functional, including Grimme’s D3 correction for London dispersion, and a Hubbard correction for Mn *d* orbitals with U = 5 eV, were used. A rhombohedral structure was modeled (point group $D_{3d}$), assigning the Raman modes as $A_g$ and $E_g$. Computational phonon results were combined with group theory and angle resolved polarized Raman data. The calculated Raman-active frequencies agreed well with the observed Raman modes, and with previous computations, allowing systematic assignment of the measured peaks. The calculated phonon eigenvectors demonstrated that low frequency modes were mainly associated with Se motion, intermediate frequency modes with coupled Mn and Se motion, and high frequency modes with P motion. To separate thermal expansion effects from anharmonic phonon-phonon effects in the temperature dependent Raman shifts, the quasi-harmonic approximation was employed. The computed results indicated a small thermal expansion contribution to the observed Raman red-shifts, thus rationalizing the temperature-dependent red-shift by phonon anharmonicity. Phonon lifetimes were derived from fitted Raman linewidths, such that lifetimes for the Raman modes ranged between 0.69 and 1.4 ps at room temperature. The short lifetimes support the expectation of low lattice thermal conductivity in $MnPSe_3$.

$MnPS_3$ was also studied theoretically by Babuka *et al.* [116], using CASTEP with the LDA-D functional and a Hubbard correction for Mn of U = 2.5 eV, unlike what was used thereafter [110]. A monoclinic structure with point group $C2h$ was used, and Raman and phonons were derived by the finite displacement method. The calculated Raman frequencies were systematically slightly lower than the reported experimental spectra, but the excellent qualitative agreement enabled assignments. For example, the calculated $A_g$ and $B_g$ modes near 217-219 $cm^{-1}$ were assigned to the measured 223-229 $cm^{-1}$ peaks; calculated modes near 265.5 vs 272.8 - 274.8 $cm^{-1}$ in the experimental spectra; $A_g$ 371.7 calculated vs 383.5 $cm^{-1}$ observed; and high frequency $A_g$ and $B_g$ modes near 559-563 calculated vs 567.6-580.7 $cm^{-1}$ observed peaks. Low frequency modes were assigned primarily to Mn and layer motions, while the 450-600 $cm^{-1}$ high frequency modes were found to be due to internal $[P_2S_6]^{4-}$ vibrations, particularly P-S and P atom related motions.

Finally, it is worth briefly discussing the Raman spectra from some of the other monometallic $MPX_3$ materials. While $NiPS_3$ has similar structure and exhibits zigzag AFM order just like $FePS_3$ and $CoPS_3$, its Raman spectrum is more complex. Not only are all 8 expected Raman modes observed at room temperature, several second order features can be observed in the spectrum up to ~1200 $cm^{-1}$ [112]. Moreover, a broad spectral feature can be observed between 300 – 500 $cm^{-1}$, which is attributed to second order two-magnon scattering [117,118], and is described in greater detail in a following section. In the case of $In_{4/3}P_2X_6$ and $SnP_2X_6$, the ordered vacancies within the lattices results in a different space group ($P2/c$ or $R3$) compared to many of the other $MPX_3$ compounds and, consequently, differences in the observed Raman spectra. While, in general, the frequency ranges and groupings of the peaks are similar (for example, the sharp intense $A_g$ symmetry $PX_3$ stretching mode around 380 $cm^{-1}$ and 218 $cm^{-1}$ are still present in the Raman spectra of the corresponding sulfide and selenide, respectively) , there are more peaks visible in the Raman spectra of $In_{4/3}P_2X_6$ and $SnP_2X_6$ [119–122]. In fact, owing to the presence of both metal cations and ordered vacant sites, the Raman spectra more resemble those from bimetallic MCPs ($M_1M_2P_2X_6$), as described in the following section.

## Raman modes of bimetallic MCPs

Going from one metal cation to two cations makes the bimetallic MCPs ($M_1M_2P_2X_6$) structurally more diverse than the monometallic MCPs. However, these materials also share similar vibrational modes within the bimetallic MCP family as well as the monometallic MCPs. We start the description of the Raman modes of bimetallic MCPs with a prototypical material in this family, $AgInP_2S_6$, which belongs to the $P\bar{3}1c$ space group. The irreducible representation for this space group is given by $\Gamma = 4A_{1g} + 4A_{1u} + 6A_{2g} + 6A_{2u} + 10E_u + 10E_g$. The $A_{1g}$ and $E_g$ modes are Raman-active, giving 14 peaks that can be measured in the backscattered Raman spectrum. 11 of these peaks can be observed in the room temperature Raman spectrum (**Figure 3**) from bulk $AgInP_2S_6$. Similar to the Raman modes in the monometallic MCPs, the lowest-frequency peaks (< 50 $cm^{-1}$) and those between 50 and 150 $cm^{-1}$ correspond to cation and anion librations, respectively [121,123,124]. In the case of $AgInP_2S_6$, there are three in-plane modes ($E_g$ symmetry) below 150 $cm^{-1}$, which involve in-plane translation of Ag, In, P and S atoms. The peak at 183 $cm^{-1}$ corresponds to out-of-plane P-P and in-plane S atom vibrations [121,123,124]. The high intensity peak at 253 $cm^{-1}$ is similar to the corresponding peak around 250 $cm^{-1}$ found in all the monometallic $MPS_3$ compounds, and corresponds to out-of-plane vibrations of the S atoms (schematically depicted in **Figure 2d**) [121,123,124]. Likewise, the high intensity peak around 375 $cm^{-1}$ corresponds to the out-of-plane ($A_g$ symmetry) $PS_3$ stretching mode (**Figure 2b**) and the highest frequency modes around 560 $cm^{-1}$ correspond mainly to P-P vibrations. The Raman spectrum from $AgInP_2Se_6$ also mirrors that of the $MPSe_3$ compounds, where the highest intensity peak around 218 $cm^{-1}$ corresponds to $\nu(PS_3)$ vibrations ($A_g^3$ in **Figure 3**). The peaks around 150 $cm^{-1}$ correspond to deformations of the $P_2S_6$ octahedra, and the low frequency mode around 107 $cm^{-1}$ can be attributed to long range translations of the metal cations. Many of the peaks described above for $AgInP_2S_6$ and $AgInP_2Se_6$ can also be found in the Raman spectra from other bimetallic MCPs such as $AgScP_2S_6$ [125], $CuCrP_2S_6$ [9,126], $AgErP_2Se_6$ [47], and $AgBiP_2Se_6$ [127]. These materials are all isostructural, wherein the metal ions occupy alternating positions within the $P_2X_6$ octahedra (**Figure 1e**).

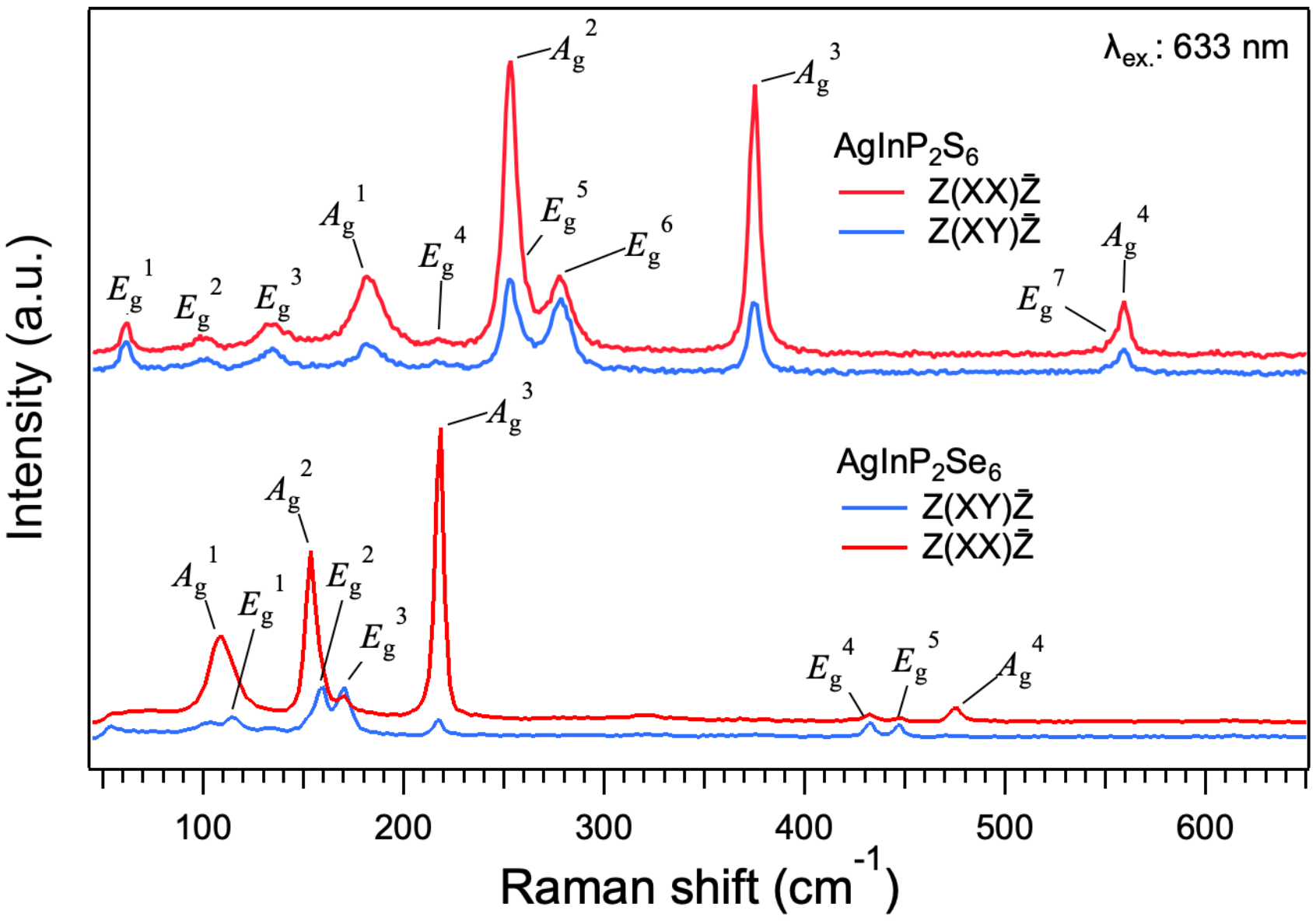

**Figure 3.** a) Room temperature polarized Raman spectra (collected with 633 nm excitation) from bulk $AgInP_2S_6$ and $AgInP_2Se_6$ single crystals. The polarization configurations are given in the standard Porto notation.

Babuka *et al.* [123] calculated the Raman spectrum of $AgInP_2S_6$, employing the CASTEP software package with the PBE-D dispersion corrected functional. Following detailed structural analyses starting from the experimental rhombohedral $P\bar{3}1c$ structure, the computed normal modes were linked to Raman activity through symmetry analysis and lattice dynamical calculations. In agreement with experimental observations, low frequency modes were assigned to interlayer shear, breathing and heavy cation displacements, while higher frequency modes involved internal P-S and P-P vibrations of the $P_2S_6$ units. Elastic property calculations complemented the analysis by quantifying the mechanical softness and anisotropy of the layered crystal. Electronic structure calculations showed that $AgInP_2S_6$ is an indirect gap semiconductor with a calculated band gap of approximately 1.07 eV, much smaller than the experimentally determined optical band gap of 2.95 eV [29]. This discrepancy was rationalized in terms of the functional used in the calculation. Further, group theory and irreducible representations were used to analyze allowed optical transitions, Davydov splitting, and the symmetry character of the electronic states. Phonon frequencies, phonon dispersion curves, and partial phonon densities of states using the optimized structure demonstrated agreement with observed Raman active modes, and the spectrum was decomposed into frequency regions, consistent with other works.

## $CuInP_2S_6$

The arrangement of metal ions is different in the case of $CuInP_2S_6$, where the $Cu^+$ ions are not located in the same plane as the $In^{3+}$ ions, *i.e.* in the center of the $P_2X_6$ octahedra, but are vertically offset within the layer along the layer stacking direction (*c* axis) to the center of the trigonal plane of chalcogen atoms bordering the van der Waals gap. This offset happens due to the differences in sizes between the $Cu^+$ and $In^{3+}$ ions, where the lattice undergoes a second-order Jahn-Teller-like distortion to accommodate both ions[128] and also results in a slightly downward displacement of the $In^{3+}$ ions from the octahedral center. At room temperature, the $Cu^+$ ions are therefore located at either the top or bottom of the octahedra, producing a ferrielectric polarization in $CuInP_2S_6$ as well as a high piezoelectric coefficient [129]. The $Cu^+$ ions are also highly mobile under external fields, generating a high ionic conductivity [130]. These properties have led to $CuInP_2S_6$ emerging as arguably the most studied material among MCPs [2,131]. Under ambient conditions (i.e. the ferrielectric phase), the $CuInP_2S_6$ crystal is monoclinic (space group *Cc*), with 4 formula units per unit cell. The irreducible representations of the optical modes are given by $\Gamma = 28A' + 29A''$, where both $A'$ and $A''$ are Raman and infrared active. However, not all of these modes are observable in the room temperature Raman spectrum, which exhibits 17 peaks, with most of the vibrational modes corresponding to the same peaks observed in the spectra from the other MCPs described above (namely, low-frequency cation vibrations, anion deformation modes and $PS_3$ and PP stretching modes). The biggest difference between the Raman spectrum of $CuInP_2S_6$ and other bimetallic MCPs such as $AgInP_2S_6$ is an additional moderate intensity peak in the $CuInP_2S_6$ Raman spectrum around 320 $cm^{-1}$. This peak is exclusively attributed to distortions of the $S_6$ cages occupied by the $Cu^+$ ions in the CIPS lattice [121]. Indeed, its intensity drops sharply as $CuInP_2S_6$ is heated to above its Curie temperature (~315 K) [132] as the thermal motion of the $Cu^+$ ions results in their equal occupancy on the top and bottom of the octahedra. Other than this peak at 320 $cm^{-1}$, the rest of the Raman spectrum of $CuInP_2S_6$ resembles those of the other bimetallic MCPs, accounting for differences in mode frequencies due to differences in bonding between the constituent metal ions and the $P_2S_6$ network.

The Raman spectrum of $CuInP_2S_6$ was recently calculated in the work of Rao *et al.* using DFT [121]. The calculations were carried out with VASP, using the PAW potential and the PBE functional, corrected with the D3 dispersion term. The starting ferroelectric $CuInP_2S_6$ structure was taken from the measured ferroelectric bulk structure, and Raman and infrared spectra were calculated at the PBE+D3 level using Phonopy and Phonopy-Spectroscopy. The Raman spectra were simulated by averaging the Raman activity tensor calculated for each Raman active phonon eigenmode at the zone center. The calculated Raman spectra agreed with prior calculations for $CuInP_2S_6$ [124], while improving on the previously reported single calculated $CuInP_2S_6$ peak near 311.9 $cm^{-1}$, that was now calculated to be split into two peaks at 316.1 and 294.5 $cm^{-1}$, consistent with the experimental spectra.

## $AgCrP_2S_6$ and $AgVP_2S_6$

The arrangement of metal ions is also different in two Ag-based MCPs – $AgCrP_2S_6$ and $AgVP_2S_6$. Here, rather than an alternating arrangement of metal ions (e.g., **Figure 1e**), the $Ag^+$ and $Cr^{3+}/V^{3+}$ ions are arranged as alternating zigzag chains within the lattice to alleviate the strain caused by the larger differences in size between the two cations [133]. This arrangement has two consequences: 1) The striped arrangement of the Ag and Cr atoms results in 1D AFM (spin $S = 3/2$) ordering (below $T_N \sim 20$ K) [14,15] in the case of $AgCrP_2S_6$, and as a Haldane-gap antiferromagnet ($S = 1$) with a non-magnetic singlet ground state at low temperatures in the case of $AgVP_2S_6$ [15] and, 2) the materials exfoliate into 1D wire/needle-like structures. This morphology leads to strong optical anisotropy, which can be seen in polarized Raman spectra from $AgCrP_2S_6$ as shown in **Figure 4a** and **4b**. Note that $AgCrP_2S_6$ belongs to the $P2/\mathrm{m}$ space group and its Raman spectrum is different from the other bimetallic MCPs. The irreducible representation for this space group is given by $\Gamma = 14A_g + 14A_u + 28B_g + 28B_u$. Thus, there are 42 measurable Raman-active modes ($A_g$ and $B_g$), of which at least 16 can be observed in the room temperature Raman spectrum from $AgCrP_2S_6$ [27,134–136]. As expected from the large difference in structure, the frequencies of these peaks in the zig-zag phase are quite different from those observed in the other bimetallic MCPs. However, the same vibrational modes can be seen in the Raman spectrum from $AgCrP_2S_6$. For example, the highest intensity peak 266 $cm^{-1}$ peak corresponds to out-of-plane vibrations ($A_g$ symmetry) of the $P_2S_6$ octahedra, similar to the high-intensity $\nu(PS_3)$ mode observed around 380 $cm^{-1}$ (210 $cm^{-1}$) in many of the sulfur (selenium) based MCPs [27,136]. The peak at 200 $cm^{-1}$ is similar to the $P_2S_6$ deformation modes observed in the other MCPs where the mode involves mainly out-of-plane vibrations of the S and P atoms, as well as in-plane vibrations of the Cr atoms in the lattice [27,136]. The two high frequency peaks at 510 and 655 $cm^{-1}$ correspond to out-of-plane vibrations of the P-P dimers, along with minor contributions from the S atoms [27,136]. Despite the stark differences in the cation arrangements from other MCP compounds, the similarities in vibrational modes are evidence that the common anion network shared by these MCP compounds is the dominant structural element shared among these diverse structures.

Computations also enabled the assignment of phonons in $AgCrP_2S_6$ and in interpreting the trends observed in the temperature-dependent Raman spectra [134]. DFT calculations employed VASP with the PAW potential, and the PBE functional corrected with D3. Phonon calculations were performed using the finite difference method as implemented in Phonopy. The computed phonon dispersion and phonon density of states clarified the origin of the Raman modes. The high frequency region, of about 500-650 $cm^{-1}$, was found to be dominated mainly by P and S vibrations because these atoms are lighter and form the internal $P_2S_6$ framework. The intermediate frequency region, of about 150 - 500 $cm^{-1}$, showed S and Cr contributions, with Cr related features around roughly 350, 300, and 200 $cm^{-1}$. The low frequency region, between 20 - 150 $cm^{-1}$ was indicated to be increasingly dominated by $A_g$ motion. This decomposition demonstrated that because the proposed quasi-antipolar and antipolar ordering is associated mainly with $A_g$ ion dynamics, low frequency $A_g$ dominated modes become the most sensitive probes of structural ordering.

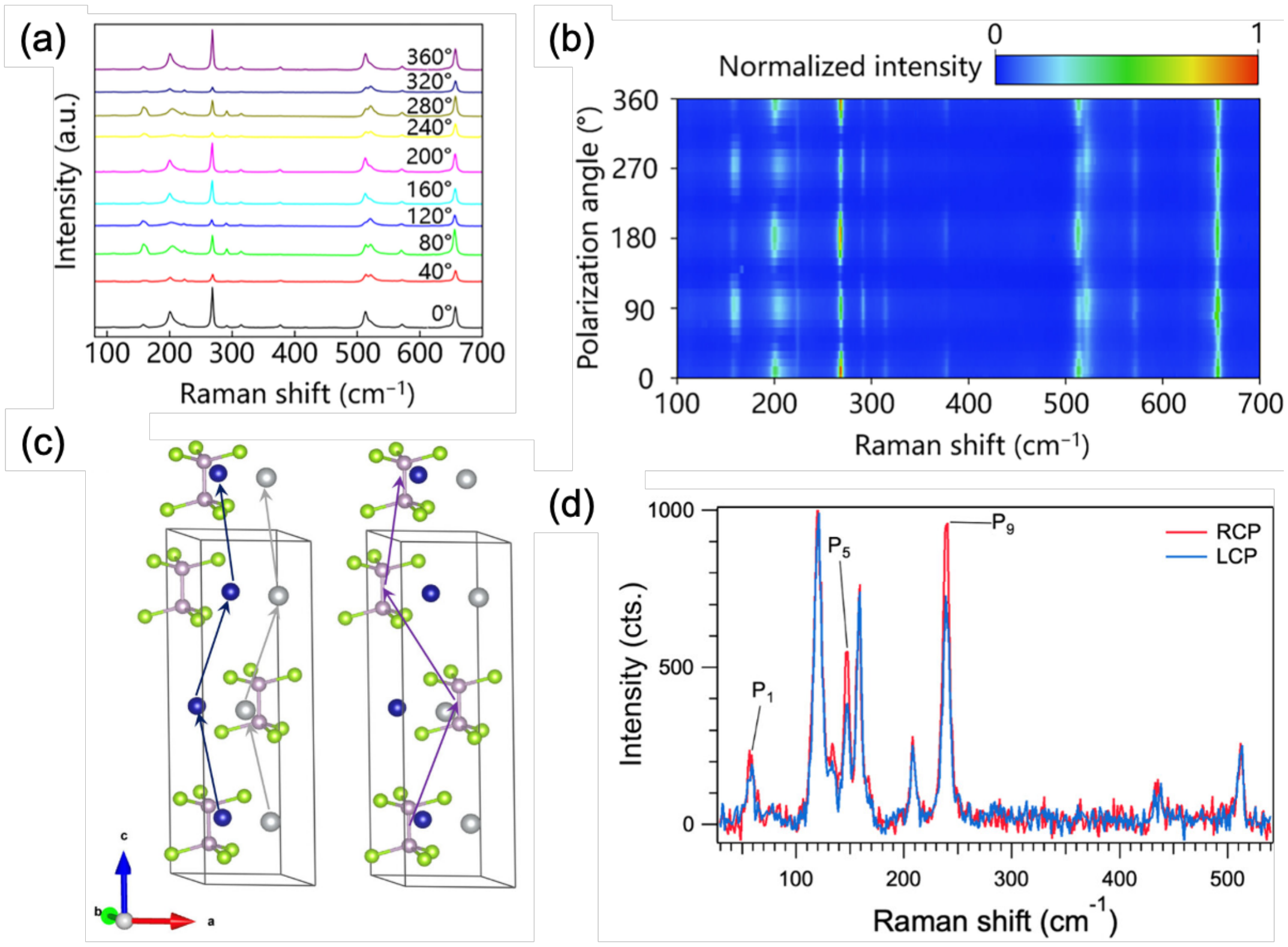

**Figure 4. (**a) Polarized Raman spectra from an exfoliated $AgCrP_2S_6$ flake [134] (b) 2D Raman intensity map as a function of polarization angle, corresponding to the spectra shown in (a). (c) Schematic showing 4 layers of $AgCrP_2Se_6$. The arrows indicate a helical arrangement of the $Ag^+$ and $Cr^{3+}$ ions and $P_2Se_6$ atom groups along the c axis. The Ag, Cr, P, and Se atoms are depicted in gray, blue, purple and green, respectively Copyright 2025, American Chemical Society. (d) Right-circularly and left-circularly polarized (RCP and LCP) Raman spectra from bulk $AgCrP_2Se_6$, collected with 785 nm (1.58 eV) excitation [137] Copyright 2025, American Chemical Society.

## $AgCrP_2Se_6$

In the case of $AgCrP_2Se_6$, the $Ag^+$ and $Cr^{3+}$ ions are arranged in alternating positions within the $P_2Se_6$ octahedra. Here, the $AgCrP_2Se_6$ layers are stacked in the ABC configuration, lending a helical arrangement to the metal ions along the layer stacking direction (shown schematically in **Figure 4c**).[137] $AgCrP_2Se_6$ belongs to the $P3_112$ space group, whose irreducible representation is given by $\Gamma = 15\,A_1 + 14A_2 + 2 \times 29E$ optical modes. Of the 90 zone center phonons, 87 phonons are optical and can be decomposed into 15 $A_1$, 14 $A_2$, and 29 doubly degenerate $E$ symmetry phonons. Only 11 of the 44 Raman-active modes can be seen in the room temperature Raman spectra. In support of the experimental observations, DFT calculations were performed with VASP using the PBE functional and Grimme’s D3 dispersion correction. The experimentally determined $AgCrP_2Se_6$ structure was used as the starting geometry. The SCAN functional was used, and a Hubbard correction to the Cr $d$ orbitals with U = 3 eV and J = 0 was applied. The Raman spectrum was calculated using the finite difference method with Phonopy and Phonopy-Spectroscopy. The calculated spectrum reproduced the 11 experimentally observed Raman peaks, enabling mode assignment.

Importantly, the ABC stacking has a dramatic effect on the Raman spectrum of $AgCrP_2Se_6$. $P3_112$ is a chiral space group and inorganic materials in this space group can exhibit structural chirality[138] as well as chiral phonons, which is an emerging topic in condensed matter physics.[139,140], Chiral phonons are lattice vibrations with pseudo-angular momentum (PAM),[139–141] and are sensitive to circularly polarized light. They can thus be excited and measured using circularly polarized excitation, where the AM transferred from circularly polarized light can be used to selectively excite subtle, but finite (typically a few $cm^{-1}$) splitting of doubly degenerate E symmetry modes at low wavevectors away from the Brillouin zone center [142].

As shown in **Figure 4d**, Raman spectra excited with right-circularly polarized and left-circularly polarized (RCP and LCP, respectively) excitation display a clear difference in intensities for 3 of the 11 observable Raman peaks from bulk $AgCrP_2Se_6$ crystals ($P_1$, $P_5$, and $P_9$ in **Figure 4d**, all with $E$ symmetry) [137]. $P_1$ corresponds primarily to helical vibrations of $Ag^+$ ions, while $P_5$ and $P_9$ correspond to helical vibrations of $Cr^{3+}$ ions, with P5 also involving in-plane Se motion. While the other peaks do not vary in intensity with RCP or LCP excitation, the intensities of $P_1$, $P_5$, and $P_9$ are higher in the RCP spectrum. The helical nature of these 3 vibrational modes was confirmed through DFT calculations, which showed the eigenvectors to follow the helical ABC arrangement of the atoms in the lattice. Additionally, spectra collected from exfoliated flakes (down to 11 nm-thick) showed a reduction in the intensity difference between the RCP and LCP spectra with decreasing thickness, highlighting the strong dependence of these phonon modes on interlayer stacking/coupling.

The PAM of these chiral phonons with a general wavevector $q$ was also estimated by analyzing their corresponding eigenvectors.[143] First, a basis set was introduced for right and left-handed circular modes in the $xy$-plane, such that $|R_j\rangle = \frac{1}{\sqrt{2}}|\cdots 1, i, 0 \cdots\rangle$ and $|L_j\rangle = \frac{1}{\sqrt{2}}|\cdots 1, -i, 0 \cdots\rangle$. The projection of the phonon eigenvector $|u\rangle$ to the basis is given by $\alpha_j^R = \langle u|R_j\rangle$ and $\alpha_j^L = \langle u|L_j\rangle$. The PAM for the $j^{th}$ atom of the phonon is given by $\left|\alpha_j^R\right|^2 - \left|\alpha_j^L\right|^2$ and for the crystal by $s_{ph} = \sum_{j=1}^{N}\left(\left|\alpha_j^R\right|^2 - \left|\alpha_j^L\right|^2\right)$, with N the number of atoms in the unit cell.[143] In $AgCrP_2Se_6$, the Raman phonons satisfy $C_3$ rotational symmetry, namely $C_3u(r) = e^{\left(-i\frac{2\pi}{3}l_{ph}\right)}u(r)$, with $u(r)$ a phonon eigenvector and $l_{ph}$ =0, ±1 the PAM for the phonon.[144,145] The calculated PAM values showed that chiral phonons are present at the Γ point as well as near high-symmetry points *K* ($^1/_3$, $^1/_3$, 0) and *H* ($^1/_3$, $^1/_3$, $^1/_2$)[137] of the Brillouin zone. Unfortunately, the splitting of the modes near the Γ point was very small (~0.1 $cm^{-1}$), precluding its observation at room temperature. Nonetheless, the appearance of PAM as well as differences in circularly polarized Raman intensities clearly show that these modes in $AgCrP_2Se_6$ are chiral and their origin can be attributed to the crystal structure through the $C_3$ screw symmetry along the stacking direction (**Figure 4c**).

## Phase transitions in MCPs

### Temperature-dependent studies

Temperature-dependent Raman spectroscopy is an important tool to study and understand changes in the lattice structures of bulk and exfoliated flakes of MCPs upon heating and cooling. Among the monometallic MCPs, many of which exhibit AFM order, the magnetic ordering is typically accompanied by measurable changes in the Raman spectrum since phonon modes are directly impacted through the coupling between the spins and the lattice (phonons). Likewise, the onset or changes in polar ordering in ferroelectrics also can be observed in the temperature-dependent Raman spectra. Thermodynamically, 2D materials can undergo first order (i.e. a discontinuous jump in polarization) or second order (i.e. a continuous change in polarization) FE or AFE transitions [146]. These transitions are typically caused by the displacive movements of ions in the lattice or through the freezing of disordered dipoles into an ordered state or a combination of both. In either case, the transitions are often driven by the freezing out of soft phonons or a structural instability that impacts lattice vibrations [147]. For this reason, Raman spectroscopy is very useful for investigating the magnetic and ferroelectric ordering in bulk MCPs and in exfoliated flakes at the 2D limit [146,148,149].

Some of the earliest temperature-dependent Raman studies on MCPs were performed in the mid- and late-1980’s on bulk single crystals. Studies on $FePS_3$ [114] showed large increases in intensities for several Raman modes below the Néel temperature ~116 K. This strong temperature-dependence of the Raman peak intensities can be attributed to spin-phonon coupling (SPC), which is a fundamental interaction where phonons modulate magnetic exchange interactions, crystal-field environments, or magnetic anisotropy in a material. It is a general term describing energy exchange between individual spins (or magnetic order) and the lattice. It can occur in weak or strong regimes and does not strictly require the creation of coherent, mixed waves. Suzuki and Kamimura [150] first formulated a model to explain SPC in magnetic metal-chalcogenide materials where the metals have full valence band and the $d$ electrons are highly localized around the metal ions as is the case for many of the metals in the MCPs. According to their model (shown schematically in **Figure 5a)**, the Raman scattering process first involves the (virtual) excitation of a $d$ electron in the magnetic M ion at the *i*-site ($M_i$) to the conduction band. This is followed by the transfer of a $d$ electron from the nearest neighbor ion at the *j*-site ($M_j$) to the i-site via the intermediate non-magnetic $(P_2S_6)^{4-}$ cluster. Finally, the excited $d$ electron relaxes and is accompanied by the emission of the scattered photon. The temperature-dependent intensity of the Raman scattered light is then given by the $I(T) = (n_0 + 1)I'(T)$, and $I'(T) \propto \left| R + M \frac{\langle S_0 \cdot S_1 \rangle}{S^2} \right|^2$. Here $R$ is the spin-independent part of the Raman tensor, $n_0$ is the Bose population factor, and $\langle S_0 \cdot S_1 \rangle / S^2$ is the reduced spin correlation function.

### *$FePS_3$ and $FePSe_3$*

In the case of $FePS_3$, dramatic changes are observed in the Raman spectrum when the temperature is lowered below $T_N$ ~118 K. The room temperature Raman peak around 100 $cm^{-1}$ (labeled $A_g^1/B_g^1$ in **Figure 1**) splits into 4 sharp peaks of which the lowest frequency peak around 90 $cm^{-1}$ increases dramatically in intensity below $T_N$ [151]. The increase in the number of peaks below the transition temperature can be understood in terms of zone-folding due to magnetic ordering [113,114,152]. Below $T_N$, bulk $FePS_3$ undergoes the so-called zigzag type AFM ordering where its spins are aligned along the out-of-plane direction (Ising type). For zig-zag AFM ordering, the in-plane unit cell doubles in size, and the in-plane first Brillouin zone is halved. As a result, the M point of the Brillouin zone folds onto the Γ point, and the zone-boundary phonons become Raman-active, increasing the number of observed Raman peaks below $T_N$ [151,153]. Calculations confirmed that this mode is a zone boundary (M point) phonon that only appears in the Raman spectrum of $FePS_3$ due to zone folding in the AFM phase. An additional peak ($A_g^2/B_g^2$ in **Figure 1**) around 150 $cm^{-1}$ in the room temperature spectrum also experiences an increase in intensity below $T_N$. Remarkably, these increases in peak intensities persist even in a monolayer, as shown in **Figure 5b**, which plots the normalized peak heights of the zone-folded low-frequency mode around 90 $cm^{-1}$ for exfoliated $FePS_3$ flakes with thicknesses ranging from 1 layer (1 L) to 51 nm (~64 L) [151]. Other than the appearance of new zone-folded peaks, the other Raman peaks in $FePS_3$ exhibit sharp increases in intensities and decreases in linewidths below $T_N$ [152,154,155]. Similar results have also been observed in $FePSe_3$ ($T_N$ ~ 108 K), where temperature-dependent Raman spectra from freshly cleaved single crystals revealed discontinuities in the frequencies, intensities and widths of several peaks [156]. In accordance with the empirical theory developed by Suzuki and Kamimura (**Figure 5a**), these discontinuities in $FePS_3$ and $FePSe_3$ can be attributed to an increase in SPC brought about by the AFM ordering below the transition temperatures.

In studying the phase transition in $FePS_3$, Panda *et al.* [157] found that the AFM phase strongly modifies the lattice response, where above $T_N$, the phonon spectra are comparatively weakly anisotropic, while below $T_N$, the low energy phonon spectrum becomes strongly polarization dependent, showing the AFM structure and direction dependent spin-lattice coupling. These experimental findings were supported by DFT phonon calculations performed with Quantum ESPRESSO using the PBE functional. PAW for Fe and ultrasoft pseudopotentials for P and S were used. Lattice parameters were taken from the Materials Project [158]. The calculations were used primarily for assigning phonon frequencies and symmetries. One optical polarization was assigned primarily to infrared-active $A_u$-like modes that correspond to dipole motion parallel to the crystallographic *b* axis and the other to $B_u$-like modes that involve motion in the *ac* plane. This behavior distinguishes $FePS_3$ from a corresponding nonmagnetic layered crystal. An excitation at 122 $cm^{-1}$ was identified as magnetic rather than phononic, appearing with nearly the same frequency and intensity in both polarizations. Interestingly, this excitation is observed in both IR and Raman spectroscopy, which might imply inversion symmetry breaking resulting in the mixing of odd and even modes, while it is important to note that inversion symmetry is preserved in $FePS_3$ at the AFM state. We note that in a computational study of monolayer $FePS_3$, Amirabbasi *et al.* [159] found that, to reproduce the experimental band gap of 1.23 eV, the authors used PBE + U ($U_{eff}$ = 2.22 eV), demonstrating the importance of the level of theory employed.

### *$NiPS_3$ and $CoPS_3$*

The behavior of $NiPS_3$ is different from that of $FePS_3$. With a slightly higher $T_N$ ~155 K, bulk $NiPS_3$ undergoes XXZ-type AFM ordering where its spins are aligned mostly within the *a-b* plane with a small component along the *c*-axis [24]. In the perfectly planar limit (i.e. truly 2D), this AFM ordering is referred to as XY-type, which, according to the Mermin-Wagner theorem [160], cannot exhibit true long-range magnetic order at finite temperatures due to thermal fluctuations. However, the 2D system can undergo a Berezinskii-Kosterlitz-Thouless (BKT) transition [161], exhibiting a quasi-long-range order below a critical temperature. Temperature-dependent polarized Raman spectroscopy on bulk and exfoliated $NiPS_3$ have shown a splitting of a phonon mode around 180 $cm^{-1}$ below $T_N$. Interestingly, the lower (higher) frequency peak can only be observed in cross- (co-)polarized configurations, indicating that the two modes possess different symmetries. Calculations confirmed the symmetries of the higher and lower frequency modes to be $A_g$ and $B_g$, respectively; the $A_g$ mode involves vibrations of the Ni atoms along zigzag chains while the $B_g$ mode involves vibrations of Ni atoms parallel to this direction. Due to the differences between the directions of vibrations and the spin alignment direction, the frequencies shift differently upon AFM ordering, resulting in the splitting of this peak. The frequency difference increases sharply below $T_N$, and is shown in **Figure 5c** [117]. Interestingly, as shown in **Figure 5c**, the peak splitting can be observed down to 2 layer-thick $NiPS_3$, while it disappears in the monolayer. This shows that AFM ordering is suppressed in monolayer $NiPS_3$. Moreover, the Néel temperature decreased from ~155 K for bulk $NiPS_3$ to ~130 K for 2L $NiPS_3$. A similar peak splitting of a mode around 150 $cm^{-1}$ was also observed in $CoPS_3$ [162]. Different from $NiPS_3$, this peak splitting was observed to persist down to monolayer $CoPS_3$ indicating persistence of XY-magnetism in monolayer $CoPS_3$. Moreover, this frequency difference increased sharply for 1L – 3L $CoPS_3$ below 100 K, lower than the transition temperature ($T_N$ ~ 118 K), suggesting this temperature to be the Kosterlitz-Thouless transition temperature that produces quasi-long-range ordering in $CoPS_3$.

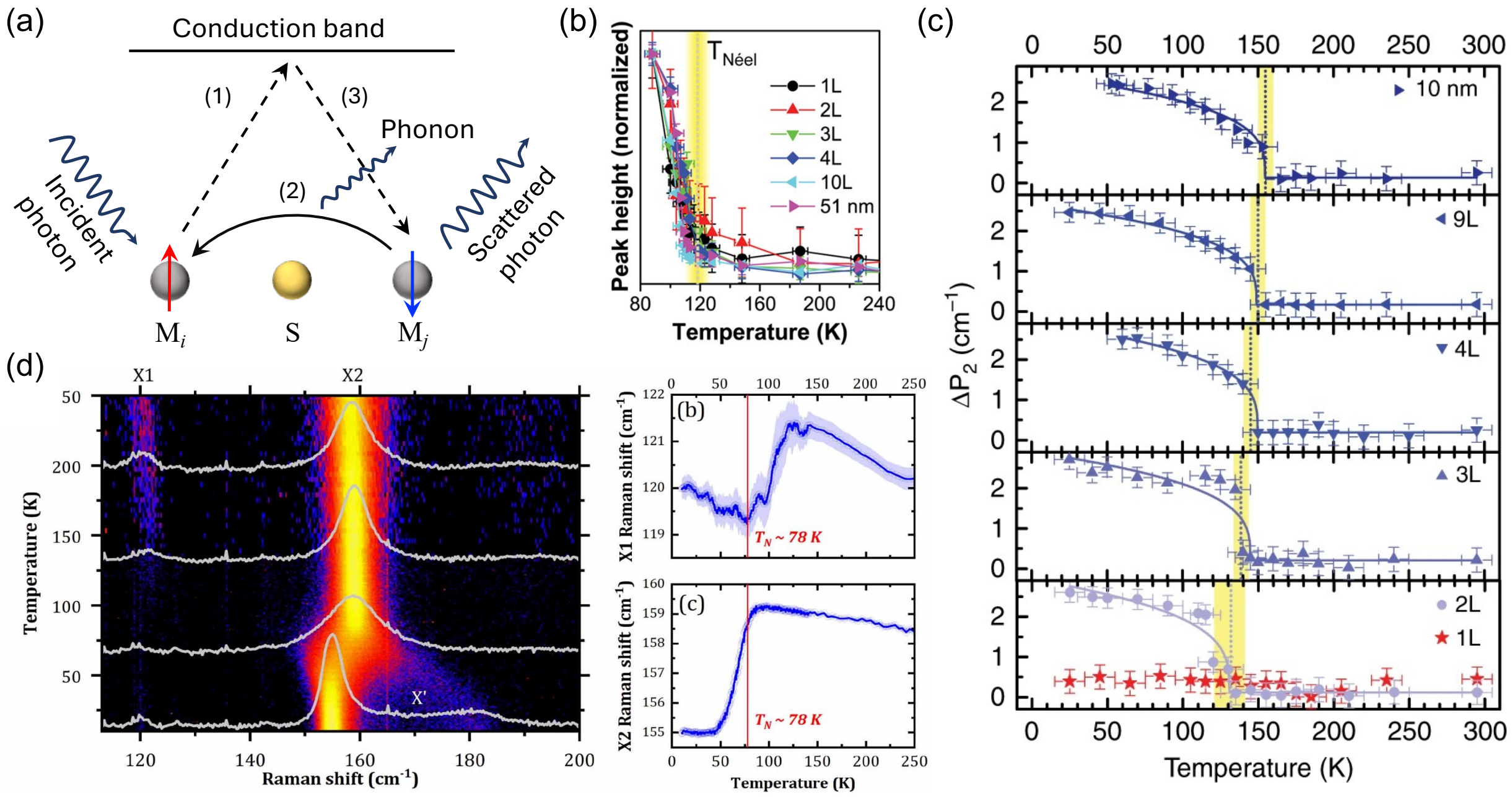

**Figure 5. (**a) Mechanism of spin-dependent Raman scattering based on the empirical model developed by Suzuki and Kamimura [163]. (b) Temperature dependence of the intensity of the zone-folded low frequency peak around 90 $cm^{-1}$ in $FePS_3$ as a function of flake thickness [151]. (c) Temperature dependence of magnetic-order-induced frequency difference $\Delta P_2$ for various thicknesses. The dashed vertical lines indicate the Néel temperature for each thickness [117]. (d) Left - False-color map along with a few characteristic spectra as a function of temperature, focused on the spectral region containing the two low frequency Mn-related Raman modes (labeled X1 and X2) which are sensitive to the magnetic order in $MnPS_3$ crystals [164]. Right – Temperature-dependent frequencies of the X1 and X2 peaks, as extracted from fitting the shapes of these peaks with Lorentzian functions. The frequencies of both peaks exhibit dramatic discontinuities around $T_N$ ~ 78 K.

### ***$MnPS_3$ and $MnPSe_3$***

Finally, we discuss the Heisenberg AFM ordered $MnPS_3$ ($T_N$ ~ 77 K) and $MnPSe_3$ ($T_N$ ~ 74 K). The most striking effect of temperature on the Raman spectrum of $MnPS_3$ is a significant broadening (from 4 to 12 $cm^{-1}$) of a peak around 155 $cm^{-1}$ [164–167]. This mode is attributed mainly to vibrations of the $Mn^{3+}$ ions in the $MnPS_3$ lattice and its broadening begins around 120 K, which is much higher than $T_N$. $MnPS_3$ is known to have an intermediate phase between $T_N$ and 120 K; this phase is characterized by short-range spin–spin correlations and a maximum in the magnetic susceptibility [24,168]. The intensity of this peak decreases between 120 and 80 K, followed by an enhancement below 80 K (**Figure 5d**). Additionally, its peak frequency red-shifts significantly below 80 K. These discontinuities in peak intensities and widths can be attributed to spin fluctuations between 120 and 80 K, and to an increase in SPC below $T_N$ [166]. In addition to the AFM transition, a prior study by Wildes *et al.* [168] also reported a XY-like magnetic behavior below 55 K. Consistent with this observation, the frequency the 155 $cm^{-1}$ peak has also been observed to level off around 55 K upon cooling further below $T_N$ [165]. The changes in the width and frequency of the 155 $cm^{-1}$ mode has also been observed in ultrathin $MnPS_3$ down to at least 3 layers [169]. The thickness-dependent Raman study also revealed a slight decrease in the transition temperature from ~78 K for bulk $MnPS_3$ to ~ 66 K for 3L. In the case of $MnPSe_3$, the intensities of all Raman peaks increase sharply below $T_N$ (70 K) owing to enhanced SPC [170,171]. With decreasing layer thickness, this behavior persists down to at least 5L-thick $MnPSe_3$ with a negligible change in its Néel temperature [170]. In addition to changes in peak intensities, the frequency of one mode in particular, a peak at 78 $cm^{-1}$ at room temperature and corresponding to vibrations of the $Mn^{3+}$ ions, exhibits a pronounced discontinuity. This behavior was also attributed to an increase in SPC below $T_N$ [170].

### ***Bimetallic MCPs***

With regard to bimetallic MCPs, there are fewer spectroscopy studies conducted on their phase transitions compared to the monometallic MCPs. Temperature-dependent spectra did reveal insights into the ferrielectric-paraelectric transition in $CuInP_2S_6$ [122,124,132]. As mentioned above, the $CuInP_2S_6$ crystal is monoclinic (space group $Cc$) at room temperature. This changes to the $C2/c$ space group in the paraelectric phase above the Curie temperature ($T_c$ ~315 K). The transition is of the first order and is driven predominantly by $Cu^+$ ion movement within the layer, where the $Cu^+$ ions go from occupying either the up and down positions within the $S_6$ octahedra to equal occupation, canceling the polarization. This change in the occupancy of the $Cu^+$ ions can be directly seen from the temperature-dependent Raman spectra. $CuInP_2S_6$ exhibits two low frequency bands centered around 35 and 70 $cm^{-1}$, corresponding to extended range translations of the $Cu^+$ and $In^{3+}$ ions, respectively [122]. Upon heating, the low-frequency $Cu^+$ vibrational peaks exhibit dramatic changes in relative intensities $T_C$ reflecting the significant changes within the $CuInP_2S_6$ lattice due to $Cu^+$ ion movement/redistribution (**Figure 6a**). On the other hand, the $In^{3+}$ vibrational modes exhibit the expected monotonic red-shift with heating due to lattice thermal expansion. The frequencies and widths of the $\nu(PS_3)$ and $\delta(P_2S_6)$ modes also exhibit discontinuities around $T_C$.[132] These trends are expected to persist with decreasing thickness in exfoliated flakes, whose Curie temperature does not differ significantly from the bulk value [7], although thickness- and temperature-dependent Raman studies across the FE phase transition have not been reported thus far. Temperature-dependent Raman studies conducted between room temperature and low temperatures (77 – 300 K) did reveal that the frequency dependence of the $\nu(PS)$ and $\nu(PP)$ modes were fit very poorly to thermal expansion, indicating that optical phonon decay is dominated by anharmonic phonon interactions. Modeling of the anharmonic decay of modes revealed the three-phonon process to be the dominant mechanism in $CuInP_2S_6$ [172].

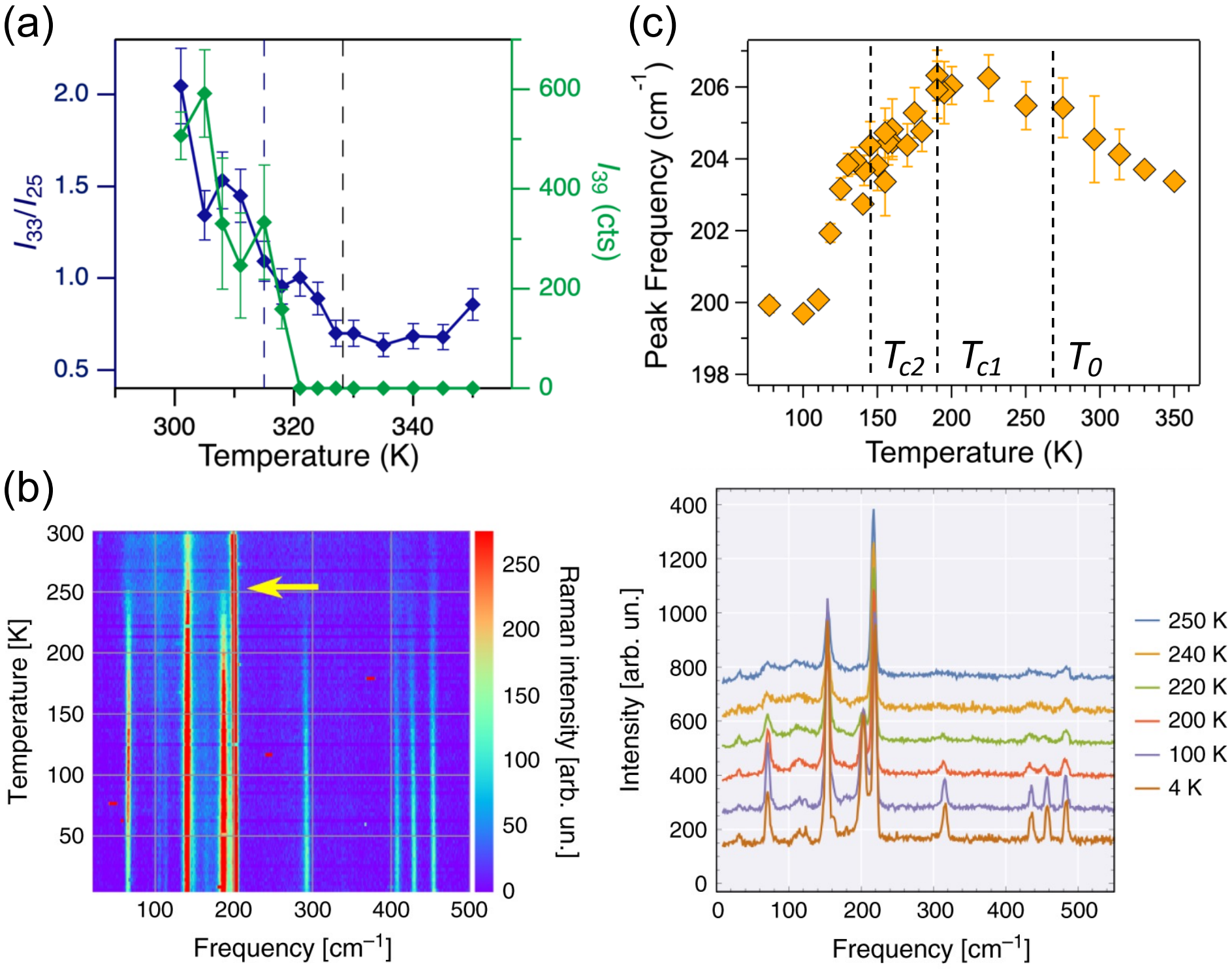

**Figure 6.** a) Intensity ratio of the copper vibrational modes ~33 and 25 $cm^{-1}$ ($I_{33}/I_{25}$, left axis) and the intensity of the 39 $cm^{-1}$ peak ($I_{39}$, right axis) against temperature in $CuInP_2S_6$.[132] b) Left - Heat map showing temperature-dependent Raman spectra from a $CuInP_2Se_6$ crystal.[173] The phase transition below ~250 K is shown by the yellow arrow. Right - Selected Raman spectra at several measured temperatures. c) Temperature-dependence of the peak frequency of the $PS_3$ rotational mode in $CuCrP_2S_6$.[9]

In the case of $CuInP_2Se_6$, Dziaugys *et al.* reported the possible coexistence of AFE and FE domains below its Curie temperature (220 – 230 K) [173]. This is easily revealed in temperature-dependent Raman studies, where a new peak around 203 $cm^{-1}$ appears in the Raman spectrum below $T_C$ and grows in intensity upon further cooling (arrow in **Figure 6b**) [173]. While detailed high resolution Raman spectral measurements across the phase transition are needed to fully understand the role of phonons in driving the AFE/FE transition in $CuInP_2Se_6$, the appearance of new peaks in the Raman spectrum is indicative of AFE ordering. In the AFE state, $Cu^+$ ions are can be ordered along alternating up/down positions within the $S_6$ octahedra with a layer, as well as between layers (c.f. Figure 5 in Ref [173]), while the $In^{3+}$ ions are located near the equatorial plane of each layer. In contrast, in the FE state, the $Cu^+$ and $In^{3+}$ ions are offset in opposite directions relative to the midplane of the layers, but the offsets of each are identical within each cation sublattice. As a result of this ordering, the unit cell for the AFE phase is double that of the FE phase (40 atoms per cell compared to 20 atoms per cell for the FE phase). This doubling of the unit cell results in more phonon modes for the AFE state compared to the FE state, and was confirmed with DFT calculations [173].

Next, we discuss temperature-dependent Raman studies in $CuCrP_2S_6$, which is the only known multi-ferroic material in the MCP family. At room temperature, the $Cu^+$ ions in the paraelectric state (symmetry *C*2/c) are ordered equally between the tops and bottoms ($Cu^{up}$ and $Cu^{down}$ sites, respectively) of the $S_6$ octahedra. Upon cooling, calorimetry, diffraction, and electric permittivity measurements on bulk $CuCrP_2S_6$ single crystals revealed multiple phase transitions [53,174], the first being a transition from paraelectric to a quasi-antipolar state at ~195 K ($T_{C1}$, symmetry *P*c). This phase is structurally complex and is described as incommensurate with an evolution of Cu occupancy coupled to breathing distortions of the trigonal S planes in which the Cu cations sit [10]. This is followed by a fully antipolar AFE state below 145 K, where the $Cu^+$ ions are confined to either the up or down position. Below 32 K, the spins in the $Cr^{3+}$ ions align within the layer (*ab*) plane (specifically parallel and antiparallel to the *b* direction [11] and are coupled antiferromagnetically between layers. The effect of these phase transitions can be seen clearly in the temperature dependence of the frequencies and widths of the 4 prominent Raman modes in $CuCrP_2S_6$ [9,175]. The $PS_3$ rotation and translation modes (~204 and 265 $cm^{-1}$, respectively, at room temperature) exhibit the expected blue-shift and narrowing upon cooling down to 195 K, where they level off between 195 and 145 K (**Figure 6c**). This is not the case for the two high frequency $PS_3$ stretching modes (~378 and 590 $cm^{-1}$ at room temperature), which exhibit a smooth blue-shift upon cooling from 300 – 145 K. The anomalous trends in the low frequency modes indicate the disruptions to the lattice brought about by the incommensurate quasi-antipolar ordering between 190 and 145 K. Interestingly, below the AFE transition temperature of 145 K, the frequencies of the $PS_3$ rotation and translation modes exhibit an anomalous decrease rather than increase as expected for cooling. This trend was also observed in temperature-dependent XRD data, suggestive of negative thermal expansion at low temperatures, and recently confirmed with high resolution neutron diffraction [10]. The temperature-dependent Raman peak frequencies and widths also show a subtle discontinuity around 270 K (labeled $T_0$ in **Figure 6c**), which, in conjunction with temperature-dependent XRD, indicates that the antipolar ordering begins at a much higher temperature in $CuCrP_2S_6$, culminating in the incommensurate $Cu^+$ ion site occupancy at 195 K, and then to a fully antipolar ordering at 145 K. The Raman studies thus provide deep insights into the structural lattice reconstruction that takes place with the displacement of the highly mobile $Cu^+$ ions in this material.

Finally, we briefly discuss $AgCrP_2Se_6$ and $AgCrP_2S_6$, both of which are structurally different compared to other bimetallic MCPs. As discussed above, $AgCrP_2Se_6$ exhibits several unique features in its Raman spectrum that are attributed to the helical ABC stacking between layers in this material [137]. Other than the AFM transition temperature around 40 K, temperature-dependent XRD and calorimetry data have revealed several discontinuities around 70 and 120 K [46], indicative of subtle movements within the lattice due to the movement of $Ag^+$ ions, and that would make $AgCrP_2Se_6$ a potential multiferroic material. These transitions can be observed in the temperature-dependent Raman spectra as dips in the frequencies and widths of several Raman peaks around 120 and 70 K [46]. A discontinuity is also observed in the Raman peaks and frequencies around the AFM ordering temperature ($T_N$ ~ 40 K). In the case of $AgCrP_2S_6$, temperature-dependent Raman spectra revealed the expected discontinuities in peak intensities around the AFM ordering temperature ~ 20 K [134]. Evidence for short range ordering was also seen in the spectra through anomalies in mode frequency, linewidth, and intensity around 90 K, 140 K, and 200 K. Furthermore, high frequency modes above 250 $cm^{-1}$ were observed to generally soften with increasing temperature, as expected from normal anharmonic phonon behavior [134]. In contrast, several low frequency modes showed anomalous hardening. Because the phonon DOS identified these low frequency modes as having $A_g$ symmetry, the computed results were consistent with the assignment of these anomalies to $A_g$ related lattice instability and possibly quasi-antipolar or antipolar ordering.

## Pressure-dependent studies

For 2D materials in general, pressure is an important thermodynamic variable that can be used to tune their properties by reducing the interlayer separation, which increases interlayer interactions and modifies the electronic density. In the case of MCPs, pressure can increase polar and magnetic interactions, enabling the realization of new physical phenomena as well as new material structures that are not accessible under ambient conditions. We note that, in this section, we mainly focus on pressure-induced compressive strain and its effect on the phonon modes and properties of the MCPs. A discussion on external (uniaxial and biaxial) and internal (through composition tuning) tensile strain is presented in a separate section below.

The main tool for high pressure studies is the diamond anvil cell (DAC), which is comprised of two diamonds with flat surfaces that are typically a few hundred microns in diameter (shown schematically in **Figure 7a**). Diamond is chemically inert, ultrahard, and is highly transparent over a wide wavelength range from the UV to the IR, making it ideal for high pressure optical studies. A gasket is placed between the two flat surfaces of the diamonds, creating a chamber within which the sample can be placed and compressed. The pressure is transmitted to the sample through a pressure transmitting medium (PTM), which can either be a soft solid (e.g. NaCl or BN), liquid (e.g. silicone oil or alcohols) or gases (typically noble gases such as Ne, He or Xe). The sample and the PTM are enclosed within a chamber formed by the finite thickness gasket (e.g. stainless steel, Re or Be-Cu), which gets compressed by the diamonds. This is often accomplished manually by turning screws to bring the diamonds closer together. By choosing the right sized diamonds, gasket thickness and PTM, it is possible to apply pressures as high as 400 GPa, the generally accepted limit of a DAC [176]. The applied pressure is measured by including a few crystals of ruby along with the sample inside the chamber. The pressure-induced fluorescence of ruby is well established to a wide range of pressures [177,178] and is the standard method for estimating the pressure.

DACs are compatible with a wide range of instruments and techniques such as optical and vibrational spectroscopy and XRD, and high pressure measurements can be performed under the influence of electrical and magnetic fields [179]. The effects of pressure on structure-property relationships in 2D materials including MCPs have been discussed in a few recent reviews. Here, we briefly review high pressure-induced phase transitions in 2D MCPs as revealed by Raman spectroscopy. The majority of high pressure research on MCPs discussed herein have been performed at room temperature, mainly due to practical reasons. However, it is possible to perform these measurements at variable temperatures by inserting the DAC inside a Physical Property Measurement System (PPMS), and we note these studies when applicable. A common theme across all high pressure studies on MCPs is the observation of one or more structural phase transitions at intermediate pressures (5 – 15 GPa). These transitions are typically caused by compression-induced sliding of layers, often resulting in a higher crystal symmetry. At higher pressures, a reversible semiconductor-to-metal transition (SMT), also referred to as an insulator-to-metal transition (IMT) typically occurs, and in some cases, superconductivity can emerge. An important point to note is that, for a given material, the reported critical or transition pressures vary considerably. This can partially be attributed to differences between the measurement techniques (e.g. spectroscopic or electrical/magnetic), differences between the DACs and how the pressure is applied (i.e. hydrostatic, quasi-hydrostatic or non-hydrostatic), and to differences between crystal quality. Wherever applicable, the ranges of these pressures and the high pressure phases have been listed in **Table 1**.

### ***$FePS_3$ and $FePSe_3$***

Similar to the preceding sections, we start with monometallic MCPs, where pressure-dependent studies on bulk $FePS_3$ crystals have revealed a transition from the monoclinic ambient pressure (LP) phase ($C2/m$ space group) to a pseudo-hexagonal intermediate phase (HP-I, $C2/m$) between 4-7 GPa, followed by a transition to a trigonal $P\bar{3}1m$ (HP-II) phase between 12-16 GPa [180–185]. It is important to note that these transitions in most materials are fully reversible, and that the LP phase is recovered upon decompression. The LP and HP-I phases of $FePS_3$ are semiconducting with AFM ordering, while $FePS_3$ undergoes an SMT with a spin crossover ($S = 2$ to $S = 0$) above 12 GPa [186]. The structural changes are also accompanied by a slight increase in $T_N$. As highlighted in **Figure 7b**, the effects of hydrostatic pressure on the Raman spectrum of $FePS_3$ are dramatic. Upon compression, all Raman peaks blue-shift in frequency, with most peaks exhibiting a linear shift with increasing pressure. Around the first transition to the HP-I phase (shown by the vertical dashed line at 6.9 GPa in **Figure 7b**), the Raman mode at 250 $cm^{-1}$ displays a steeper slope (faster blue-shift) and disappears above 6.9 GPa. The high pressure SMT transition is accompanied by a drastic reduction in the number of observed Raman modes, highlighting the metallic nature of the HP-II phase. Interestingly, a recent high pressure study [187] on ultrathin (trilayer) $FePS_3$ found a significant reduction of the SMT pressure from ~11 GPa to 1.5 GPa. This was attributed to strong structural anisotropy in few-layer flakes, which enhances the in-plane strain under applied pressure and lowers the barrier for the SMT. Microscopically, the HP-I phase is accompanied by a gradual sliding of layers, where, at some pressure, Fe atoms in one layer are located directly above Fe atoms of the adjacent layer. This sliding of layers depends on the layer thickness, with overall lower pressures required as the number of layers decreases. At higher pressures, the HP-II phase transition is accompanied by a sudden decrease in unit cell volume [180] and an increase in Fe-Fe intermetallic bonding, which delocalizes electrons and causes metallization. Upon decompression, the Raman spectrum of $FePS_3$ reverted back to its LP structure.

$FePSe_3$ has a similar crystal structure and magnetic ground state as $FePS_3$, and is expected to exhibit a comparable pressure-dependent behavior. However, owing to a larger hybridization effect and size of the Se ions, the SMT pressure (HP-I to HP-II) is lowered to between 8 to 10 GPa. This can be seen in **Figure 7c**, where several Raman peaks disappear above 9.7 GPa, indicating the onset of metallization in $FePSe_3$. Lastly, we note that high pressure studies have also shown evidence for superconductivity at low temperatures, with a starting $T_C$ ~ 2.5 K at 9.0 GPa and a maximum $T_c$ ~ 5.5 K around 30 GPa [186]; however, these experiments were conducted using high pressure electrical transport and magnetization studies rather than Raman spectroscopy. Nonetheless, insights can still be gained into the magnetic response of the material through the Raman spectra, notably by studying the quasielastic scattering (QES) continuum below 200 $cm^{-1}$. The QES is a broad and continuous background signal in the Raman spectrum centered at 0 $cm^{-1}$ (the laser energy). In magnetic systems, QES occurs due to fluctuations of the spin densities of the magnetic ions in the lattice, and is observable in the orbitally disordered paramagnetic state at temperatures well above $T_N$ [188]. The QES can be quantified through the reduced Raman intensity $\chi''(\omega)$, which is obtained by normalizing the experimentally measured spectral intensity by $[n(\omega,T)+1]$, where $n(\omega,T)$ is the Bose thermal factor $\left[1 - exp\left(\frac{\hbar\omega}{k_{\mathrm{B}}T}\right)\right]^{-1}$ [189]. **Figure 7d** plots $\chi''(\omega)$ for various pressures in $FePS_3$, clearly showing a steep decrease above 15.8 GPa. Similar results are also obtained for $FePSe_3$ [183].

### *$MnPS_3$ and $MnPSe_3$*

Similar to the case of $FePS_3$, high pressure studies revealed that $MnPS_3$ undergoes a transition from the $C2/m$ (LP) phase to a $P\bar{3}1m$ (HP-I) phase around 10 GPa, followed by a high pressure SMT around 30 GPa to a $C2/m$ (HP-II) phase. At the highest pressures, a spin crossover occurs from a high spin to low spin state (S = 5/2 to S = 1/2) [190]. Interestingly, the Néel temperature increases noticeably with a pressure coefficient of 6.7 K/GPa [191], rising to 240 K at 20 GPa [192]. Furthermore, the crystals undergo piezochromism, with vivid color changes (green → yellow → red → black) as the band gap decreases from ~2.64 eV under ambient conditions to ~2.15 eV at 11.5 GPa [193]. The intermediate HP-I phase occurs by a sliding of layers, and results in a merging of two Raman modes with $E$ and $A$ symmetry around 6.7 GPa and a single peak at higher pressures (> 9 GPa) [194]. Additional variations of relative peak intensities can be observed with increasing pressure [190], followed by severe broadening and almost complete disappearance of peaks above 30 GPa. At these high pressures, the unit cell volume collapses sharply by around 20%, increasing the bonding between the $Mn^{2+}$ ions. Similar results are also found for $MnPSe_3$ despite the different crystallinity (space group $R\bar{3}$) compared to $MnPS_3$; here the spin crossover occurs at a slightly lower pressure (~25 GPa) [190]. The Raman peaks of $MnPSe_3$ exhibit the expected blue-shifts upon compression, along with intensity differences and merging of peaks above 13 GPa and a disappearance of peaks above 25 GPa. The subtle changes in the Raman spectra of $MnPS_3$ and $MnPSe_3$ suggest the presence structural distortions that precede eventual spin crossover and phase transitions at high pressures.

### *$CoPS_3$*

$CoPS_3$ exhibits a structural transition from the ambient LP $C2/m$ phase to a $P\bar{3}$ (HP-I) phase around 7 GPa. The transition occurs by a 2.9% reduction in volume and a sharp decrease in electrical resistivity, inducing metallicity in the material [195]. Several concomitant changes can be observed in its Raman spectrum, beginning with the appearance of a new peak at a low pressure of 1.2 GPa, and an abrupt loss of peaks and the emergence of new peaks above 6.7 GPa. The appearance of the low-pressure peak can be attributed to the effects of layer sliding and preferential arrangement of layers, preceding the structural transition above 6.7 GPa. Above this pressure, the Raman peaks broaden severely and almost disappear with increasing pressures, supporting the appearance of metallicity and similar to what has been observed in other $MPS_3$s under pressure.

### $NiPS_3$

In the case of $NiPS_3$, early high pressure Raman studies did not reveal significant pressure-induced changes in the first order Raman modes other than the expected blue-shift (hardening) of modes under compression [196]. However, recent studies combining high pressure (up to 39 GPa) XRD, Raman and IR spectroscopy have revealed a number of phase transitions, the first of which occurs between 7-9 GPa [197,198]. Here, the $A_{1g}$ mode around 255 $cm^{-1}$ and an $E_g$ mode at 280 $cm^{-1}$ merge into a single peak [197]. In addition, a new peak emerges around 120 $cm^{-1}$ [198]. This first transition is subtle and may not result in a change in crystal symmetry, although a change in symmetry from $C2/m$ to $P\bar{3}m1$ has been proposed [198]. Regardless, the changes in the Raman and infrared spectra clearly indicate a pressure-induced reorganization of the $NiPS_3$ lattice preceding the next phase transition, which occurs above 15 GPa. At this pressure, $NiPS_3$ undergoes a SMT, which has been revealed in electrical and magnetic measurements [193,197,199], although no significant effects of the SMT were reported in the Raman spectra. One unique feature of pressure on $NiPS_3$ is its irreversibility. After decompression, the Raman spectrum revealed significantly blue-shifted Raman modes, indicating local bonding changes in the sample, and a persistence of strain after decompression [197]. However, the same study also found that compression increased the photocurrent by five orders of magnitude compared to that at ambient pressure. A higher photocurrent (two orders of magnitude) was retained after decompression and extended from the visible to the infrared wavelength range due to the irreversible compression-modified band structure. This highlights the use of pressure as an important tool to enhance material properties that are otherwise not available under ambient conditions.

### $ZnPS_3$ and $CdPS_3$

Finally, we remark briefly on high pressure studies on the non-magnetic $ZnPS_3$ and $CdPS_3$. Under non-hydrostatic compression, diamagnetic $ZnPS_3$ undergoes a transition from the ambient pressure $C2/m$ symmetry to a $P\bar{3}1m$ symmetry space group between 5 and 7 GPa [200,201]. This transition occurs from a prominent decrease in layer spacing as well as the P–Zn–P and P–S–P bond angles. The Raman spectra through this transition are characterized by discontinuities in the low-frequency peaks, the coalescence or merging of peaks, as well as the appearance of several new low intensity peaks [200].The merging of the two high frequency $E_g$ and $A_{1g}$ modes around 570 and 580 $cm^{-1}$, respectively can be attributed to a change in symmetry due to a sliding between layers [201]. This is similar to what has been observed in other MCPs such as $NiPS_3$ and $MnPS_3$, as discussed above. Upon further compression, the Raman peaks start decreasing in intensity above 25 GPa and all but one peak completely disappear above 36.8 GPa, signifying the onset of a SMT. The high pressure metallization was also confirmed by electrical conductivity measurements, which reveal a substantial increase between 35 – 40 GPa [201]. $CdPS_3$ also undergoes a monoclinic to trigonal ($C2/m$ to $R\bar{3}$) phase transition between 10 - 12 GPa [202–204], but the transition actually begins at much lower pressures (1.1 GPa) with the disappearance of some low frequency modes < 60 $cm^{-1}$ [202]. Around 10 GPa, two Raman peaks with frequencies around 200 $cm^{-1}$ merge into a single peak, culminating in the transition to the HP-I phase with $R\bar{3}$ symmetry. At even higher pressures, above 26 GPa, the crystal symmetry undergoes another transition to the $P\bar{3}1m$ space group [202]. Theoretical calculations have predicted an SMT above this pressure [203], but there has been no spectroscopic evidence for the SMT in terms of quenching or disappearance of peaks in the high pressure Raman spectra.

## ***Bimetallic MCPs***

Compared to the monometallic MCPs, there are relatively fewer high pressure studies on bimetallic MCPs. As expected, the first high pressure study [205] to be reported was on the most popular material in this class, $CuInP_2S_6$. High pressure Raman spectra collected from the room temperature ferrielectric phase ($Cc$ space group) showed significant changes above 5 GPa. These include the disappearance of several peaks in the low frequency range (between 100 – 200 $cm^{-1}$), a severe broadening of the $\delta(PS_3)$ mode around 210 $cm^{-1}$, and the appearance of new peaks [205–208]. The 2D heat map in **Figure 7e** plots the intensities of these peaks as a function of pressure. Collectively, these dramatic changes in the Raman spectrum indicate an increase in crystal symmetry, and attributed to a first order monoclinic to trigonal ($Cc$ to $P31c$) phase transition [205,206]. Moreover, as mentioned above, the peak at 320 $cm^{-1}$ is unique to $CuInP_2S_6$ among the bimetallic MCPs; this peak corresponds to $Cu^+$-S vibrations, and its disappearance above the Curie temperature makes it a signature of ferroelectricity in the material. As can be seen clearly in **Figure 7e**, this peak also disappears upon pressurization above 5 GPa, indicating a loss of ferroelectricity in $CuInP_2S_6$ across the monoclinic-trigonal transition above 5 GPa. However, a previous high pressure dielectric permeability study did find an increase in the $T_C$ from 315 K at atmospheric pressure to ~370 K at a low pressure of 0.25 GPa [209]. Another recent study reported an increase in polarization in $CuInP_2S_6$ single crystals by 50% when compressed up to 1.4 GPa [210]. These studies show that ferroelectricity is still retained under relatively mild compression (< 1.5 GPa), but that it disappears at higher pressures. The loss of ferroelectricity can be attributed to the highly mobile $Cu^+$ ions, which redistribute within the lattice on compression as the layers slide between each other and the crystal gains a new symmetry [211]. It should be noted that all the pressure studies performed on $CuInP_2S_6$ revealed a complete recovery of its Raman spectrum upon decompression, indicating that the pressure-induced structural changes and loss of ferroelectricity are fully reversible. Also apparent from **Figure 7e** is a significant change in linewidths of several peaks, notably an anomalous and unexpected sharpening of the high frequency out of plane $PS_3$ vibrational modes. These changes are also accompanied by a simultaneous increase in intensity suggesting the existence of a high pressure electronic transition around 12 GPa. Indeed, a high pressure optical spectroscopy study reported a steep increase in photocurrent above 12 GPa [37]. indicating the onset of metallization. The onset of metallization can also be seen through a decrease in band gap, which decreased from ~2.8 eV under ambient conditions to ~2 eV above 25 GPa [37]. Raman spectra showed large increases in peak intensities above 17 GPa,[206] ostensibly due to a resonance enhancement as the band gap decreases closer to the Raman laser excitation energy (1.96 eV/633 nm). The metallization continues to higher pressures when $CuInP_2S_6$ turns completely metallic above 63 GPa, evidenced by a complete disappearance of phonon modes in the reflectance spectrum [207]. A recent publication shows that further application of pressure begets superconductivity above this pressure, with a peak $T_c$ of ~15 K at 215 GPa [212].

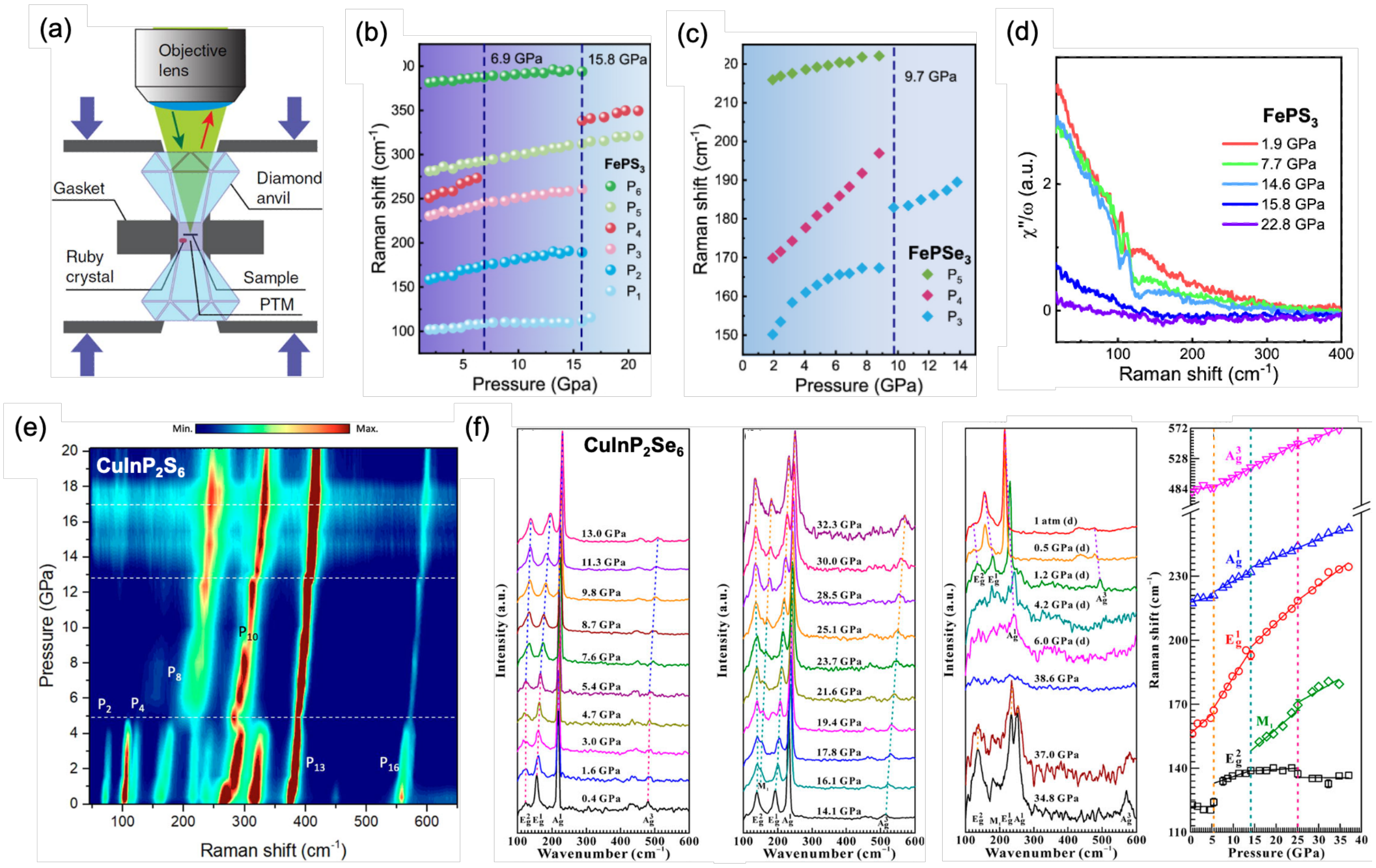

**Figure 7. (**a) Cross sectional schematic view of a DAC in which the sample is compressed hydrostatically when two opposite diamonds are pushed together, squeezing the gasket between them and compressing the PTM, which transmits the forces to the sample. Ruby crystals are included within the chamber and their fluorescence is used to estimate the applied pressure [213]. (b) Pressure dependence of the frequencies of the Raman modes of $FePS_3$. (c) Pressure dependence of the frequencies of the Raman modes of $FePSe_3$. (d) The reduced Raman intensity from $FePS_3$, plotted at various pressures [183]. (e) 2D heat map showing Raman peak frequencies in $CuInP_2S_6$ upon compression [206]. The three transitions around 5, 13, and 17 GPa are indicated as dashed horizontal lines. The color scale on top corresponds to peak intensities (counts) normalized to the diamond Raman peak. (f) Waterfall plots showing Raman spectra at various pressures from $CuInP_2Se_6$ [214]. The panel on the right shows the estimated peak frequencies as a function of pressure.

Similar results have been found for $CuInP_2Se_6$, where the first structural transition occurs around 5.4 GPa [214]. High pressure Raman spectra revealed discontinuities in the slope of peak frequencies vs. pressure. In addition, the low frequency $E_g$ peak around 100 $cm^{-1}$ increases in intensity sharply above 5.4 GPa. Around 15 GPa, a new peak emerges in the Raman spectrum around 150 $cm^{-1}$, and another inflection point in peak frequencies can be observed around 27 GPa. These trends are shown in **Figure 7f**, which plots Raman spectra from $CuInP_2Se_6$ at various pressures, as well as peak frequencies (obtained from fitting) as a function of pressure (last panel on the right). The new peak at 150 $cm^{-1}$, labeled $M_1$ in **Figure 7f** (second panel) was attributed to internal Se-P-Se vibrations within the $P_2Se_6$ frameworks. At the highest applied pressure (38.6 GPa), the Raman peaks completely disappeared, indicating metallization of $CuInP_2Se_6$. While the structure and crystal symmetry of the high pressure phases in $CuInP_2Se_6$ are now known, the discontinuities in Raman peak frequencies at 5.4 and 16 GPa are suggestive of layer sliding and $Cu^+$ ion redistribution, along with band structure renormalization rather than a new crystal structure. However, further studies are necessary to pinpoint the structure and symmetry of these high pressure phases in $CuInP_2Se_6$. Interestingly, the same study by Hong *et al.* [214] also measured Raman spectra from $CuInP_2Se_6$ at 3.3 GPa and elevated temperature, and found a FE transition around 823 K and 3.3 GPa, evidenced by the disappearance of a high frequency Raman peak around 440 $cm^{-1}$, and discontinuities in peak frequencies and widths. Another Cu-based MCP, $CuCrP_2S_6$ was found to exhibit very similar pressure-dependent behavior as $CuInP_2S_6$ and $CuInP_2Se_6$. Under hydrostatic compression, $CuCrP_2S_6$ experienced three successive phase transitions at 6.1, 15.7, and 30.2 GPa [215]. Similar to $CuInP_2Se_6$, Raman peak frequencies and widths underwent subtle discontinuities across these transition pressures. $CuCrP_2S_6$ was also found to undergo a FE transition at 0.4 GPa and 423 K. Considering that $CuCrP_2S_6$ is a multiferroic, it will be interesting to see if AFM ordering can also be brought about by pressure. Such a study has not been reported yet, and remains an open question to be answered.

Finally, high pressure (up to 51 GPa) studies on $AgInP_2S_6$ crystals did not reveal any distinct structural transitions under pressure [29]. However, Raman peak frequencies did display discontinuities around 13 and 24 GPa. Inflections were also found in the band gap at similar pressures. Interestingly, the lowest frequency peaks, corresponding to the vibrations of the $Ag^+$ and $In^{3+}$ ions, did not vary in frequency significantly over the entire pressure range studied, suggesting that the structure of $AgInP_2S_6$ is more stable than the related $CuInP_2S_6$, likely related to the higher stability of the $Ag^+$ ion in the lattice compared to the highly mobile $Cu^+$ ion. DFT calculations revealed a change in the S-P-S bond angles wherein it was found to weaken with increasing pressure up to 30 GPa, followed by a recovery at higher pressures. This trend of weakening of the S-P-S bond was also observed in the disappearance of the Raman peak around 250 $cm^{-1}$; this peak is related to deformations of the $P_2S_6$ framework.

## Emergent quantum phenomena

Because MCPs host a variety of functional electronic/ferroelectric/magnetic properties, they are ripe for studying and controlling quantum phenomena for new applications. These include interactions and coupling between quasiparticles such as electrons, excitons (electron-hole pairs) and magnons (spin waves) with lattice vibrations. Photogenerated carriers can interact strongly with the surrounding atoms in the crystalline lattice and can be controlled using external fields. As shown schematically in **Figure 8a,** phonons play a central role in the different interactions, such as electron-phonon coupling, exciton-phonon coupling, and magnon-phonon coupling. Raman spectroscopy is a crucial tool to understand these interactions.

### Electron-phonon coupling

We start with electron-phonon coupling (EPC), which is the interaction between moving charges (electrons and holes) and lattice vibrations (phonons). Their characteristic signature in the Raman spectrum appears in the form of a broadened asymmetric peak. This asymmetry occurs due to quantum interference between a discrete excitation (the phonon mode) and an electronic continuum and is called the Fano resonance [216]. The asymmetry can appear on either the high or low frequency side of the peak, and the intensity of the peak $[I(\omega)]$ is modeled with the well-known Breit-Wigner-Fano (BWF) lineshape according to the following relation: $I(\omega) = \frac{\left[1+\frac{2(\omega_0-\omega)}{q\Gamma}\right]^2}{\left[1+\frac{4(\omega_0-\omega)^2}{\Gamma^2}\right]}$, where $\omega_0$, $\Gamma$, and $q$ are the phonon mode frequency, peak width, and asymmetry parameter, respectively. The reciprocal of this last term, $1/q$ is the Fano parameter, which represents the degree of asymmetry and the strength of the EPC. When $1/q$ is equal to zero, the peak becomes symmetric with a Lorentzian lineshape (no EPC). The Fano parameter $1/q$ can be either negative or positive, and can manifest as a broad tail towards the low or high frequency side or a sharp negative dip in the peak, indicating either constructive or destructive interference between the phonon mode and the electronic continuum, which, in the case of MCPs, corresponds to the $d$ electrons of the metal ions.

In $NiPS_3$, the phonon peak around 180 $cm^{-1}$ exhibits an asymmetric lineshape at room temperature. As mentioned in the previous section on temperature-dependent studies, this peak is a composite mode and can be clearly resolved as two peaks below $T_N$, with the higher and lower frequency modes to be $A_g$ and $B_g$, respectively; the $A_g$ mode involves vibrations of the Ni atoms along zigzag chains while the $B_g$ mode involves vibrations of Ni atoms parallel to this direction. The frequency splitting between the two peaks increases sharply below $T_N$ [117]. The splitting is absent at room temperature, and the peak appears as a single asymmetric peak in the Raman spectrum, with a Fano parameter of around -0.13 [217]. Interestingly, the asymmetry of this peak is towards lower frequencies, and has been attributed to interference with a broad continuum background centered around 50 $cm^{-1}$, and labeled the charge transfer continuum (CTC) [217]. $NiPS_3$ is known to be a self-doped negative charge transfer insulator, where S atoms donate electrons to the $Ni^{2+}$ ions, and become p-doped as a result [218]. This doping can also be explained by the smaller unit cell (shorter Ni-S distances) of $NiPS_3$ among all the $MPS_3$ compounds [163]. The valence state of the $Ni^{2+}$ ions in $NiPS_3$ is therefore a linear superposition of the $d^8$, $d^9L$, and $d^{10}L^2$ electron orbitals, where L refers to a ligand hole [218]. The broad CTC was assigned by Pistawala *et al.* to the continuum of charge states formed by this orbital configuration [217], although the same research group subsequently ascribed the asymmetry of this peak to a coupling between this phonon mode and magnetic excitations in the lattice [219]. But regardless of the interpretation of the origin of the mode asymmetry, the Fano parameter of the 180 $cm^{-1}$ peak decreases below $T_N$ where the spins are aligned [217,219]. Interestingly, Raman measurements above room temperature showed that this asymmetry survives up to at least 600 K ($4T_N$), and that the temperature-dependence of the Fano parameter mirrors that of the magnetic susceptibility [219], lending credence to the link between the 180 $cm^{-1}$ phonon mode and the electronic degrees of freedom in the $NiPS_3$ lattice.

A peak in the Raman spectrum of $AgCrP_2S_6$ was also observed to exhibit a Fano lineshape [134]. This peak around 460 $cm^{-1}$ is broad with a weak intensity at room temperature. Upon cooling, its intensity increases and develops a distinctly asymmetric Fano lineshape below the AFM ordering temperature ($T_N$ ~ 20 K). The appearance of asymmetry only at low temperatures was interpreted as coupling between a discrete phonon and magnetic fluctuations that indicate spin phonon coupling in the Cr sublattice. Lastly, we turn back to $AgCrP_2Se_6$, which was found to exhibit distinct excitation-energy-dependent intensities for several peaks [137]. the four peaks that exhibit the strongest excitation energy-dependent intensities correspond to Se atom vibrations. The striking excitation energy-dependent intensities can be attributed to the smaller unit cell compared to other MCPs [46], which causes charge transfer between the Se atoms and $Cr^{3+}$ ions, and thus strong EPC for the modes involving Se atoms.

## Exciton-phonon coupling

Exciton-phonon coupling (ExPC) describes the fundamental interaction between an exciton (an electron-hole pair) and the vibrating atomic lattice of a material (phonons). This interaction dictates optoelectronic properties, governing processes like energy relaxation, charge transport, emission spectra (e.g., luminescence), and quantum decoherence. Under resonant excitation (i.e. when the excitation laser energy is equal to an electronic transition), a number of interesting phenomena can be observed in the resonance Raman spectra. When the incident laser energy matches an excitonic transition, the intensity of certain phonon modes can increase by orders of magnitude via the Fröhlich (long range) interaction or deformation potential (short range interactions). ExPC can also cause Fano asymmetry in Raman peaks, as well as multi-phonon replicas in the resonance Raman or photoluminescence (PL) spectra, where the spectrum (often at low temperatures) appears with a rippled lineshape. The emission band can be deconvoluted into several equi-energy spaced peaks, with the energy matching an optical phonon mode. Such phonon replicas were observed in $NiPS_3$, which exhibits a sharp excitonic emission around 1.478 eV at temperatures much below $T_N$. The origin of the low-temperature emission peak in $NiPS_3$ has been highly debated in the literature; it has been assigned to either a delocalized and coherent Zhang-Rice exciton[220] or a Hund’s exciton[221], or to a localized spin-flip PL process[222–224]. A similar spin-flip exciton at 2.64 eV (measured at 5 K) has also been observed in $MnPS_3$.[224] But regardless of the origin of this excitonic emission, low temperature PL studies on $NiPS_3$ have reported phonon replicas on the high energy side of this exciton peak. Hwangbo *et al.* [225] reported linear dichroism spectra collected at 5 K from $NiPS_3$ and exhibiting over ten oscillation features between 1.5 – 1.8 eV with a period of about 28 meV (**Figure 8b**). These oscillations were independent of sample thickness, and a comparison with the Raman spectrum of $NiPS_3$ revealed the period of the oscillation to match that of an $A_{1g}$ phonon mode at 31.3 meV (253 $cm^{-1}$). The appearance of the phonon replicas was therefore attributed by Hwango *et al.* to a strong modulation of the ligand-to-metal (S – Ni) charge-transfer energy by exciton–lattice interactions. In another study, Ergeçen *et al.* [226] also reported similar phonon replicas, but attributed their appearance to a coupling between the *d-d* orbital transitions and the same $A_{1g}$ phonon in $NiPS_3$.

Exciton-phonon interactions in some solids can be strong enough to cause local distortions in the lattice surrounding them. Photogenerated electrons and holes can thus get trapped at these sites, resulting in the so-called self-trapped excitons (STEs) [227], which are particularly common in metal halide perovskites, rare gas, and organic molecular crystals [227,228]. Owing to the strong interaction between the exciton and the lattice (phonons), STEs gain a polaronic character and generally exhibit broad emission, longer lifetimes and large Stokes shifts. A standard method for characterizing the strength of the ExPC (and EPC) is the Huang-Rhys factor, which can be quantified by analyzing the linewidth (full width at half maximum intensity, or FWHM) of the temperature-dependent PL spectra. The data can be fit to the following function: $\mathrm{FWHM} = 2.3\sqrt{S}\hbar\omega\sqrt{coth\left(\frac{\hbar\omega}{2\mathrm{k}_B T}\right)}$, where $\omega$ is the energy of the phonon mode that couples strongly to the PL, $k_B$ is the Boltzmann constant, and $S$ is the Huang–Rhys factor that characterizes the ExPC/EPC strength.[229] Although there is no absolute functional relation between the existence of STE and the value of $S$, STEs are more likely to form and exist with larger $S$ values in the so-called strong coupling regime, where $S \gg 1$ [230]. Recent studies [231] have also found evidence for STEs in 2D MCPs such as $SnP_2S_6$, $In_{4/3}P_2S_6$ and $CuInP_2S_6$, and we briefly review progress in this area. We note that, while these studies primarily focus on PL rather than Raman spectroscopy, STEs can be influenced heavily by lattice defects, which are measurable with Raman spectroscopy and are the topic of the following section. Furthermore, the Huang-Rhys relation yields the energy of the (optical) phonon mode that couples strongly to the exciton, and provides insights into the nature of ExPC in the material.

As mentioned above, both $SnP_2S_6$ and $In_{4/3}P_2S_6$ have unique structures among MCPs, wherein the $Sn^{4+}$ ions in $SnP_2S_6$ occupy half of the metal sites, with the other half vacant. In contrast, the $In^{3+}$ ions in $In_{4/3}P_2S_6$ occupy 4/3 of the metal sites with the other 2/3 sites vacant. The vacancy sites are ordered within the layers, producing a superstructure with a tripled $c$ lattice constant. The ordered vacancies also result in differences in the Sn-S, Sn-P, and Sn-Sn bond lengths, leading to structurally distorted $[SnS_6]^{8-}$ and $[P_2S_6]^{4-}$ octahedra. The STEs in $SnP_2S_6$ were found to exhibit a broad PL peak centered at 680 nm with a large Stokes shift between 0.6 – 0.7 eV (red-shifted from the indirect band gap of $SnP_2S_6$ ~ 2.1 eV) and emission lifetimes around 2 ns [232]. Fitting of the temperature-dependent PL linewidth produced a large Huang–Rhys factor of ~18.3 and a phonon energy ~23.5 meV. This corresponds to an optical phonon mode around 189 $cm^{-1}$, which is close to the experimentally observed $\delta$(S-P-S) Raman mode around 173 $cm^{-1}$ in bulk $SnP_2S_6$ [122]. In the case of $In_{4/3}P_2S_6$, Wang *et al.* [23] reported an STE emission occurred around 2.1 eV (590 nm), with a similar Stokes shift as $SnP_2S_6$ (~0.7 eV, shifted from the band gap ~2.7 eV). Fitting of the temperature-dependent PL linewidth revealed a $S$ ~7.3 and a phonon energy of 34 meV (274 $cm^{-1}$). The Raman spectrum of $In_{4/3}P_2S_6$ displays several peaks between 250 – 300 $cm^{-1}$ [233], suggesting that one of these modes couples strongly to the STE in $In_{4/3}P_2S_6$. Interestingly, Wang *et al.* also performed a detailed polarization analysis of the STE emission and the Raman modes, and found a strong correlation between the highly polarized emission and the polarization of the Raman modes.

STEs were also recently observed in $CuInP_2S_6$, which does not possess the ordered vacancy structures like in $SnP_2S_6$ and $In_{4/3}P_2S_6$. However, Yan *et al.* [231] synthesized Cu-deficient $CuInP_2S_6$ ($Cu_{0.75}InP_2S_6$ and $Cu_{0.5}InP_2S_6$), which exhibit STE emission around 600 nm (~2.1 eV) with a large Stokes shift of ~0.8 eV and an emission lifetime of around 6.3 ns. The STE was observed to independent of thickness (between 120 – 270 nm). The Huang-Rhys factor was estimated from the temperature-dependent PL linewidth to be ~8.54, with a phonon energy of 21.6 meV (174 $cm^{-1}$). Again, this phonon energy matches the energy of the $P_2S_6$ bending vibrations [122]. And similar to the case of $In_{4/3}P_2S_6$, the STE emission was found to be highly polarized. Taken together, the high Huang-Rhys factors (7.3 – 18.3) in $SnP_2S_6$, $In_{4/3}P_2S_6$ and $CuInP_2S_6$ indicate strong coupling between excitons and optical phonons, leading to broad STE emission. This is directly a consequence of lattice distortions brought about by either ordered (in the case of $SnP_2S_6$ and $In_{4/3}P_2S_6$) or disordered vacancies (in $CuInP_2S_6$).

## Magnons and Magnon-phonon coupling

Magnons are quasiparticles representing collective spin excitations (spin waves) in magnetic materials. Because the magnetic interaction between spins depends heavily on the atomic bonds between each metal ion and the surrounding ligands (super-exchange coupling), atomic vibrations physically alter these bonds, which can result in magnon-phonon coupling. This coupling is especially robust in 2D materials due to their reduced dimensionality, which induces strong magneto-elastic coupling. Since magnons carry spin angular momentum (SAM) without moving actual electrical charges, they generate zero Joule heating. Leveraging magnon-phonon coupling thus allows the use of phonons (by way of acoustic waves) to generate or manipulate spin currents (magnons) for high-speed and low-power 2D spintronics and quantum magnonic devices. Furthermore, the strong magneto-elastic coupling also enables strong hybridization between magnons and phonons, which can be measured using magneto-Raman spectroscopy (i.e., Raman spectroscopy under magnetic fields).

Magnons can be observed in the Raman spectrum both as first and second order (one- and two-magnon, respectively) features. These magnetic excitations are accessible to Raman spectroscopy due to the spin-orbit coupling effect. The one-magnon Raman is attributed to a vertical excitation ($q \approx 0$) of the Brillouin Zone center magnon. In the case of AFM ordering, two-magnon scattering occurs by the excitation of two magnons with equal and opposite momenta in the two (up and down) magnetic sublattices in the material, typically at the Brillouin-Zone-edge due to the higher density of states [234]. The two-magnon peak can be more intense than the one-magnon peak, and importantly, can be observed even in the paramagnetic state (i.e. at temperatures much higher than $T_N$) due to the survival of short-range ordering. In magnetic MCPs, one of the first reports of a magnon was by Sekine *et al.*[189], who reported a new feature around 122 $cm^{-1}$ that appeared in the Raman spectrum of $FePS_3$ at very low temperatures (< 60 K, shown by the arrows in **Figure 8c**). This peak was different from the other new peaks that appear due to the zone-folded AFM ordering (as described above) and its appearance in the Raman spectrum coincided with the suppression of the QES peak. These factors allowed Sekine *et al.* to attribute the 122 $cm^{-1}$ peak to one-magnon scattering. In the case of $MnPSe_3$, Makimura *et al.*[171] also reported a new peak around 133 $cm^{-1}$ upon cooling single crystals below 47 K. This peak was attributed to one-magnon scattering. However, the one-magnon peak is expected to split under an applied external magnetic field whereas the two-magnon peak does not split.[234] Indeed, in a recent study, Mai *et al.*[235] showed that this peak in $MnPSe_3$ did not split under the influence of a magnetic field, hence they attributed this feature to two-magnon scattering. Another recent study reported zone center one-magnons in $MnPSe_3$ around 14 $cm^{-1}$ [236], corroborating the magnon dispersion reported by Mai *et al.* [235]. A two-magnon peak was also observed around 180 $cm^{-1}$ in $MnPS_3$, appearing at temperatures well below $T_N$ [164,166]. The one-magnon peak at roughly half the frequency (~ 90 $cm^{-1}$) was not visible in the Raman spectrum, although its existence was verified in inelastic neutron scattering measurements [237]. In $NiPS_3$, the magnon energies are very low, with two first order magnons measured at low temperatures (3.8 K), appearing at 11 $cm^{-1}$ and 42 $cm^{-1}$ [238]. Of these two peaks, the lower frequency magnon was observed by Na *et al.* [238] to be the most intense, visible even in bilayer $NiPS_3$. Interestingly, the polarization behavior of these two magnons was found to be opposite to each other and assigned to the differences in the spin exchange scattering paths - the path along the zigzag direction in the honeycomb lattice (same spins) dominates for the 11 $cm^{-1}$ magnon, while the path along the armchair direction (opposite spins) dominates the 42 $cm^{-1}$ magnon. Finally, among the bimetallic MCPs, two first order magnons at 13 and 84 GHz have been identified in $CuCrP_2S_6$ using electron spin resonance [239]. These energies are too low to be measured using Raman spectroscopy ($< 3$ $cm^{-1}$), but can be potentially investigated with Brillouin light scattering spectroscopy.

In contrast to the typically weak intensity one-magnon modes, the two-magnon peak is easily visible even in the room temperature Raman spectrum. In $NiPS_3$ the two-magnon mode appears as a weak, broad peak around 400 $cm^{-1}$ [117,196]. It remains broad at low temperatures (10 K) although its intensity increases significantly and blue-shifts to around 550 $cm^{-1}$. Raman spectroscopy measurements have shown two optical phonon modes to couple to this two-magnon continuum. The first is an out-of-plane mode around 253 $cm^{-1}$ involving vibrations of the S atoms in the $S_6$ octahedra. As can be seen in **Figure 8d**, this peak in $NiPS_3$ exhibits an asymmetry on its high frequency side with a Fano parameter around 0.12 at room temperature. The high frequency asymmetry can be attributed to a destructive interference between this vibrational mode and the two-magnon continuum. The same peak can also be observed in other monometallic $MPS_3$ compounds ($FePS_3$, $CoPS_3$ and $MnPS_3$) with frequencies between 230 and 260 $cm^{-1}$, and a Fano lineshape with varying degrees of asymmetry. Temperature-dependent Raman studies by Rao *et al.* [163] showed that the Fano parameter decreases sharply across $T_N$, indicating that the interference between the electronic continua (disordered spins) in the paramagnetic state reduces once AFM ordering is achieved in the lattice. This study also showed that, at room temperature, $NiPS_3$ exhibits the highest Fano parameter and $MnPS_3$ the lowest. The variations in the Fano parameters were attributed to $NiPS_3$ having the smallest unit cell among these $MPS_3$ materials, *i.e.* it has the shortest distance between the metal ion and S atoms. The closer proximity of the $Ni^{2+}$ ion to its surrounding S atoms thus enables the most efficient Raman scattering process as described schematically in **Figure 5a**, and results in the highest spin/magnon-phonon coupling in $NiPS_3$. The second phonon mode in $NiPS_3$ that couples with the two-magnon continuum is an in-plane ($E_g$ symmetry) phonon mode at 550 $cm^{-1}$. At low temperatures, the frequency of this mode overlaps with the center of the two-magnon peak and exhibits a pronounced asymmetric Fano lineshape owing to strong coupling with the two-magnon continuum. Interestingly, the Fano parameter of the 550 $cm^{-1}$ mode was found to increase below $T_N$ [117], opposite to the behavior of the Fano parameter for the 253 $cm^{-1}$ mode .

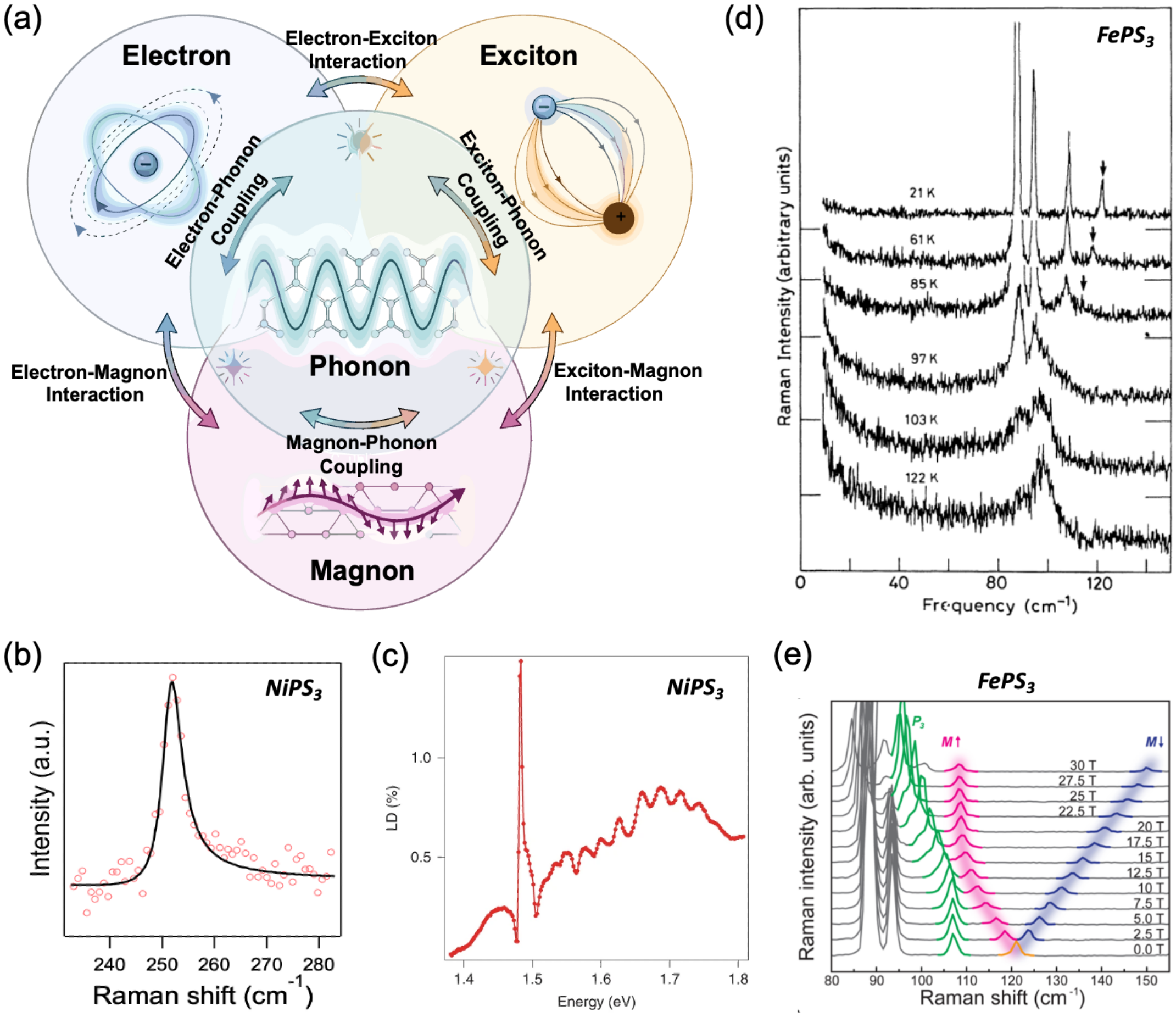

**Figure 8.** a) Scheme showing the various interactions and intersections between phonons, electrons, excitons and magnons. b) Asymmetric lineshape of an out-of-plane ν(S) vibrational mode in $NiPS_3$. The fit to the Fano lineshape is overlaid on the experimental data points.[163] c) Linear dichroism spectrum from $NiPS_3$ at 5 K. The phonon replicas due to exciton-phonon coupling are visible in the spectrum between 1.5 – 1.8 eV. [225] d) Temperature-dependent

Raman spectra at low temperatures in $FePS_3$. Arrows indicate the one-magnon Raman peaks.[189] e) Raman spectra from $FePS_3$ under magnetic fields from 0 to 30 T. Zeeman splitting of the $M$ branch identifies it as magnon mode. The two branches are denoted as $M_{\uparrow}$ (red) and $M_{\downarrow}$ (blue).

Other than observed coupling between magnons and phonons through Fano lineshapes, another characteristic signature of magnons in the Raman spectrum is magnon-phonon hybridization, which is a strong coupling wherein they merge into a new, single hybrid quasiparticle. In this case, the energies of the phonons and magnons match such that when the uncoupled magnon and phonon dispersion curves cross or come close, the hybridization causes an avoided crossing behavior where the energy bands of the magnon and phonon repel each other rather than intersecting. In the case of the magnetic $MPX_3$s, most of which exhibit AFM ordering, the application of an out-of-plane magnetic field induces Zeeman splitting in the AFM magnons [234]. This splits the magnon mode into two branches where one shifts up in energy, and the other shifts down. As a shifting magnon branch approaches the static frequency of a nearby optical phonon, they should theoretically cross paths. However, they repel each other in the presence of magnon-phonon coupling. Instead of crossing, the modes form an upper and lower magnon-polaron band. The minimum energy gap between these two repelling curves at the resonance point is the coupling strength. This phenomenon was shown beautifully by Liu *et al.* [240], who conducted a low temperature Raman scattering study on $FePS_3$ under magnetic fields with strengths up to 30 T. As mentioned above, a magnon peak around 122 $cm^{-1}$ appears in the low temperature Raman spectrum. This peak splits under the applied magnetic field, as can be seen in the waterfall plot in **Figure 8e**. The two magnon branches in **Figure 8e** are labeled $M_{\uparrow}$ and $M_{\downarrow}$, indicating their splitting with opposite spins ($S_z \pm 1$). While $M_{\downarrow}$ blue-shifts linearly with increasing field, $M_{\uparrow}$ stops red-shifting as its energy (frequency) approaches the phonon mode labeled $P_3$ in Figure 8a. Instead, $P_3$ starts red-shifting due to a repulsive interaction with $M_{\uparrow}$. The field-driven avoided (or anti) crossing of $M_{\uparrow}$ and the phonon mode $P_3$ with a 6.1 $cm^{-1}$ energy gap indicates coupling between the magnon and phonon mode in $FePS_3$. Pawbake *et al.* [241] reported the pressure-dependence of these magnons in $FePS_3$. They measured Raman spectra from a bulk $FePS_3$ crystal inside a DAC under compression and at low temperatures. The effect of pressure by itself on the magnon frequency was minimal. However, as expected, the phonon modes blue-shifted under pressure. Under an applied magnetic field and high pressure (up to 8.7 GPa), this resulted in the second magnon branch ($M_{\downarrow}$) coupling with the blue-shifted $P_3$ phonon mode and exhibiting an avoided crossing.

Similar avoided crossing behavior has also been observed in other monometallic MCPs. Interestingly, Luo *et al.* [242] reported magnon-phonon coupling even in a monolayer of $FePSe_3$. Temperature-dependent Raman spectroscopy showed abruptly enhanced intensities for peaks near 70 $cm^{-1}$ and 115 $cm^{-1}$ (both corresponding to $E_g$ symmetry). This occurred around 98 K, indicating that the Néel temperature in monolayer $FePSe_3$ is lower than in the bulk crystal (~110 K). At much lower temperatures, the peak at 115 $cm^{-1}$ evolves into at least 4 distinguishable peaks of which the lowest and highest frequency peaks exhibit the expected magnetic field-dependent red and blue-shifting of frequencies characteristic of magnons. The other two peaks increase in intensity with increasing magnetic field strength and were attributed to hybridized magnons and phonons (also known as magnon-polarons). In a different study, Cui *et al.* [243] observed that coupling in the same magnon-polarons in $FePSe_3$ imparted PAM to the phonons and lifted the degeneracy of the $E_g$ symmetry modes, thus making them chiral phonons. Their presence was confirmed using circularly polarized Raman measurements. In $MnPSe_3$, temperature-dependent Raman scattering revealed an avoided crossing-like behavior for a two-magnon peak around 130 $cm^{-1}$ that hybridized with two Raman-active $E_g$ symmetry phonons [235]. Similar to the other MCPs, this behavior was clearest at temperatures lower than $T_N$. The two-magnon peak is a second-order effect involving two magnons, often with equal and opposite momenta, and created at a defect or by exchange interactions in the crystal lattice. The peak is typically broad and asymmetric, reflecting a large density of magnon states across the Brillouin zone. In $CoPS_3$, two zone center magnons have been observed at low temperatures, with frequencies at zero field appearing around 107 and 187 $cm^{-1}$ in the Raman spectrum [106,244]. These magnons couple strongly to a pair of around 116 and 153 $cm^{-1}$. Interestingly, low-temperature Raman spectra from $CoPS_3$ also revealed dramatic changes below 80 K, including the appearance of new modes due to zone folding [106]. The higher frequency mode among these two, at 153 $cm^{-1}$ forms a doublet wherein one component of the doublet hybridizes with the lower frequency magnon, while the other couples to the higher frequency magnon. This phonon doublet, nearly degenerate in the uncoupled case, becomes distinctly split as a result of the hybridization with magnon modes [244].

Finally, we briefly discuss recent research that reports on the coupling between excitons, magnons and phonons [245]. An early study by Gnatchenko *et al.* [246] reported new features in the low temperature absorption spectrum in $MnPS_3$ - a sharp excitonic absorption at 21223.5 $cm^{-1}$ (471.2 nm) and a broader band at 21328 $cm^{-1}$ (468.9 nm). The sharp feature at 21223.5 $cm^{-1}$ was attributed to excitonic absorption and the feature at 21328 $cm^{-1}$ was attributed to exciton-magnon absorption due to the difference between the two bands (104 $cm^{-1}$) being close to the one-magnon energy (90 $cm^{-1}$) as measured in neutron scattering [237]. A weaker broader peak at 80 $cm^{-1}$ away from the main excitonic peak was also observed and tentatively attributed to exciton-phonon absorption.

# Composition tuning, strain and defects

## Substitutional doping

Considering the many ionic elements and chalcogens that can be constituents of MCPs, it is possible to substitutionally dope/alloy these elemental constituents and thereby tune the properties of the resulting material. The elemental substitution has a direct impact on the phonon modes of the materials, which can be straightforwardly studied with Raman spectroscopy. First, we discuss substitutional alloying between magnetic and non-magnetic ions. An early study [118] explored the effects of Zn substitution in $FePS_3$ and $NiPS_3$. Raman spectra from a single composition, $Fe_{0.8}Zn_{0.2}PS_3$, showed similar spectra as $FePS_3$; new peaks appeared below $T_N$ due to zone folding, but overall, the peaks appeared broader in $Fe_{0.8}Zn_{0.2}PS_3$ compared to $FePS_3$. Higher concentrations of Zn substitution were explored for $Ni_xZn_{1-x}PS_3$ (x = 0, 0.2, 0.4, 0.6 and 1). As expected, for the highest concentrations of either Zn or Ni, the Raman spectra started resembling those of the pure phase end members ($NiPS_3$ and $ZnPS_3$). The $Ni_xZn_{1-x}PS_3$ system was revisited recently by Pistawala *et al.* [217], who found that the Fano asymmetry in the 180 $cm^{-1}$ in-plane vibrational mode increased with Zn alloying (**Figure 9a**). This is unexpected because $Zn^{2+}$ ions have fully occupied $d$ orbitals ($d^{10}$). However, because $NiPS_3$ is a negative charge transfer insulator, by adding $Zn^{2+}$ ions in place of $Ni^{2+}$ ions, the bridging S atoms have less $Ni^{2+}$ ions to transfer the same amount of charge as in pure $NiPS_3$, effectively increasing the charge transfer from the S atoms to the $Ni^{2+}$ ions and thereby the EPC (Fano asymmetry). The two-magnon peak intensity was found to decrease with increasing Zn concentration, as did the $T_N$ (for example, $T_N$ was ~ 118 K for x = 0.86 or 14% Zn compared to 155 K for the pure-phase material) [219].

$Mn_xZn_{1-x}PS_3$ alloys were investigated theoretically by Oliva *et al.* [247], where DFT lattice dynamical calculations enabled assigning Raman peaks, distinguish first-order, second-order, disorder-activated, and zone-folded phonon features, and explain how AFM ordering or alloying changes the Raman spectrum. DFT calculations were performed using VASP with the PAW potential, the PBEsol functional was employed, and for the calculations of materials containing Mn DFT + U ($U_{eff}$ = 5 eV) was used. Phonon dispersions were computed with Phonopy using the finite displacement method. In addition to calculations on $ZnPS_3$ and $MnPS_3$ that were discussed and compared to previous work, $Mn_{0.50}Zn_{0.50}PS_3$ was modeled by three structural arrangements rather than by a random alloy, specifically $C2$, $P2/m$, and $P2/c$ relative to the $C2/m$. Lowering the symmetry increased the number of $\Gamma$ point phonons and activated additional modes. For the $C2$ structure, the folding from symmetry reduction produced 27 Raman active optical modes and 3 acoustic modes. The $P2/c$ and $P2/m$ structures resulted in 60 and 58 modes, respectively, including acoustic modes. AFM ordering was systematically more favorable, and the $P2/c$ arrangement was the most stable among the considered structures. The $P2/m$ ferromagnetic case was least favorable, about 67 meV per 20 atoms above the $P2/c$ antiferromagnetic structure. Notably, both AFM order and alloy-induced symmetry reduction were shown to introduce zone-folded phonons into the Raman spectrum, thus explaining weak features that would otherwise be difficult to assign.

In contrast to Zn, substitutions with $Cu^+$ ions result more dramatic changes in the $MPS_3$ lattice. The Raman spectra of Cu-substituted $CrPS_3$ and $MnPs_3$ ($Cr_{0.5}Cu_{0.5}PS_3$ and $Mn_{0.87}Cu_{0.26}PS_3$) were studied at various temperatures between 15 – 350 K [248–250]. The temperature-dependent Raman spectra suggested that the $Cu^+$ ion motion was different at low (15 K) and high temperatures (300 K). Analysis of the intensities of the Raman modes in $Mn_{0.87}Cu_{0.26}PS_3$ showed a non-linear coupling between two low frequency modes around 45 and 60 $cm^{-1}$ with a $PS_3$ rotational mode around 250 $cm^{-1}$, where the intensities of the high frequency modes decreased above 200 K while the low frequency modes became more intense [248]. These differences were attributed to the high ionic conductivity of the $Cu^+$ ions. Similarly, several peaks as well as apparent splitting of peak frequencies in the region of the $PS_3$ deformations (250 – 350 $cm^{-1}$) were observed in the low temperature Raman spectrum of $Cr_{0.5}Cu_{0.5}PS_3$ [249]. New Raman peaks between 35 – 75 $cm^{-1}$ also appeared and were attributed to $Cu^+$-S vibrations [250]. A comparison between these spectra and that of $In_{4/3}P_2S_6$ suggested a similar arrangement of $Cu^+$ ions and ordered vacancies. This prompted the authors to describe $Cr_{0.5}Cu_{0.5}PS_3$ by the formula $Cr_{0.5}(Cu_2)_{0.5}\square_{0.25}PS_3$, with $\square$ representing a vacant lattice site. The same authors also measured Raman spectra from $Ag^+$-substituted $CrPS_3$ and $MnPS_3$. In contrast to the spectra observed in the $Cu^+$-containing materials, the Raman spectra from $Cr_{0.5}Ag_{0.5}PS_3$ and $Mn_{0.5}AgPS_3$ showed that the $Ag^+$ ions are firmly trapped inside ($AgS_6$) octahedra [249]. This can be attributed to the larger size of the $Ag^+$ ions compared to $Cu^+$, resulting in a lower $Ag^+$ ionic conductivity. Nevertheless, even in these materials new peaks were observed. Bands attributed to ν(P-S) modes are observed between 360 – 380 $cm^{-1}$ and between 500 – 650 $cm^{-1}$, as well as new low frequency modes in the Raman spectrum from $Cr_{0.5}Ag_{0.5}PS_3$, and $Mn_{0.5}AgPS_3$ [248,249].

Alloying through chalcogen (anion) substitutions brings about some really interesting changes. By using atomic-resolution annular dark-field scanning transmission electron microscopy and image simulation, Cheng *et al.* [251] revealed transition of crystal symmetry from $C2/m$ to $R\bar{3}$ when the Se content is greater than 50% in the 3*d* $MPS_3$s ($FePS_3$, $MnPS_3$ and $NiPS_3$). In contrast, Se substitution in $CdPS_3$ results in mixed $C2/m$ and $R\bar{3}$ symmetry domains at intermediate Se concentrations, and a pure $R\bar{3}$ symmetry in $CdPSe_3$. DFT calculations revealed that the interlayer coupling under different S/Se ratios has a crucial impact on the selective formation of either the $R\bar{3}$ or $C2/m$ structure. Considering the difference in size between the S and Se atoms and the resulting changes in bond lengths and angles in the sulfides versus the selenides, chalcogen substitution also has a strong impact on the phonon modes of these materials. Kumar *et al.* [252,253] investigated low-energy magnetic excitations, PL emission and Raman spectra in Se-substituted $NiPS_3$ ($NiPS_{3-x}Se_x$). They found that the Se substitution also results in a sharp quenching of the spin-flip exciton with very small substitutions (up to 9% Se), while the two-magnon scattering remained robust against Se substitution, as did the $T_N$ [253]. They also found a systematic weakening of the QES and phonon anomalies with increasing Se concentration ($x$=0.03, 0.06, 0.09). On the other hand, the Raman modes associated with the $Ni^{2+}$ (around 130 and 170 $cm^{-1}$) ions exhibited anomalous softening or hardening below $T_N$ [252], suggesting the possibility of tuning SPC even through anion substitution.

Next, we discuss co-substitutions between the metal ions in the $MPX_3$ compounds. Li *et al.* [254] studied the electronic structure of $Fe_{1-x}Ni_xPS_3$ alloys, and found that strong localization of the $Fe^{2+}$ and $Ni^{2+}$ ions led to a simultaneous Mott-Hubbard and negative charge insulator states. Below $T_N$ in the ordered state, the magnetization along different crystallographic directions was in agreement with an Ising anisotropy for $0 \leq x \leq 0.9$ and only pure phase $NiPS_3$ exhibits XXZ-type AFM ordering [255]. The Raman spectra from these alloys exhibited peaks observed in both $FePS_3$ and $NiPS_3$, with frequencies of the $P_2S_6$ deformation modes around 250 $cm^{-1}$ varying smoothly with increasing Fe or Ni concentration [256]. Some peaks exhibited splitting of frequencies, notably two modes around 150 and 180 $cm^{-1}$. This was attributed to correlation splitting, where the interaction within a layer becomes stronger than the interlayer interaction due to preferential contraction in the (*a-b*) plane compared to the *c*-axis in Ni-rich $Fe_{1-x}Ni_xPS_3$ ($Ni^{2+}$ is heavier than $Fe^{2+}$, hence the intralayer contraction with the introduction of $Ni^{2+}$). Thus, going from $FePS_3$ to $NiPS_3$, degenerate phonon modes will split (especially for $x > 0.5$) and take on a layer-like symmetry ($D_{3d}$) compared to the $C_{2h}$ symmetry phonon modes in $FePS_3$. The alloying between Fe and Ni also affects quasiparticle excitations strongly in the resulting alloys. Lee *et al.* [257] studied the concentration dependence of the two-magnon peak intensity $Ni_{1-x}Fe_xPS_3$ alloys, which revealed that the short-range spin correlations diminished slowly with increasing high-spin $Fe^{2+}$ concentration, in sharp contrast to the rapid switch from XXZ to Ising AFM order for $x_{Fe} > 0.1$. **Figure 9b** illustrates the change in the Raman spectra going from pure phase $NiPS_3$ to $Ni_{0.7}Fe_{0.3}PS_3$; the top panel shows the red-shift of the two-magnon peak with increasing Fe, and the bottom panel shows the decrease in the $T_N$ via the evolution of the two-magnon intensity. This study by Lee *et al.* also revealed a second temperature lower than $T_N$ (labeled $T^*$ in **Figure 9b**), at which the two-magnon peak turned into a QES response. Similar evolution of the two-magnon peak was also observed by Trinh *et al.* [258], who reported a slow suppression of the two-magnon peak intensity with increasing $Fe^{2+}$ concentration in $Ni_{1-x}Fe_xPS_3$. In contrast, both the spin-flip emission and two-magnon peak were suppressed at Mn concentrations higher than 0.3 in $Ni_{1-x}Mn_xPS_3$ alloys. Interestingly, the frequency of the two-magnon peak red-shifted more starkly in $Ni_{1-x}Fe_xPS_3$ compared to $Ni_{1-x}Mn_xPS_3$ with increasing $Fe^{2+}$ and $Mn^{2+}$ (possibly due to the difference in ionic radii). A similar sharp suppression of the two-magnon peak was observed with Cr substitution in NiPS3, suggesting that Cr substitution induces a disturbance to the magnetic anisotropy and short-range correlation approximately at the same degree as Mn substitution [8,259].

Co has been substituted into $FePS_3$ [260] and $MnPS_3$ [261], and analysis of the alloys showed a uniform the distribution of $Co^{2+}$ ions in the bulk crystals. This was evidenced by a smooth change in peak frequencies with increasing $Co^{2+}$ concentration in both alloys. Moreover, the alloying also affects peak intensities, especially for modes directly related to cation vibrations [260,261]. Interestingly, exfoliated flakes of $Fe_{2-x}Co_xP_2S_6$ deviate significantly from the expected average stoichiometry, and the distribution of $Fe^{2+}$ and $Co^{2+}$ ions in few-layer $Fe_{2-x}Co_xP_2S_6$ is not perfectly homogeneous [262]. Furthermore, exfoliated $Ni_{1-x}Co_xPS_3$ flakes were found to exhibit ferromagnetism, with low magnetic fields required to modulate this FM state. Theoretical calculations suggested that sulfur vacancies disrupted the super-exchange interactions between $Ni^{2+}$ ions, resulting in defect-mediated ferromagnetism [263].

Finally, we comment on high entropy alloys (ideally greater than 5 metal constituents) based on the magnetic $MPX_3$ compounds. Ying *et al.* [264] successfully synthesized $(MnFeCoNi)PS_3$ which begat an apparent $T_N$ of 70 K. Up to 10 Raman modes between 50 and 650 $cm^{-1}$ can be seen in the Raman spectrum (**Figure 9c**); these peaks sharpen through the transition temperature down to 9 K. Interestingly, the lowest frequency peak around 100 $cm^{-1}$ (labeled $P_1$ in **Figure 9c**), which can be attributed to extended range metal ion vibrations, remained sharp even above $T_N$, and it broadened only by 1 $cm^{-1}$ going above the transition temperature. In contrast, the same peak in pure phase $FePS_3$ broadens by almost an order of magnitude through its transition ~120 K. While a detailed analysis of all the Raman modes of $(MnFeCoNi)PS_3$ over a broad temperature range was not performed, Ying *et al.* [264] proposed a tentative explanation that both long-range order and short-range order coexist, and that the magnetic behavior of the whole alloy may be dictated by the individual alloyed metals (Mn, Fe, Co and Ni) across a broader temperature range corresponding to the range of magnetic transition temperatures for the individual metals (going from the lowest temperature of 78 K for Mn to 155 K for Ni). More complex alloys were reported recently by Que *et al.* [265], who successfully produced an MCP with 9 elements ($Ni_aFe_bMn_cIn_dCo_eZn_fPS_gSe_{3-g}$, with a-f varying between 0.82 and 7.94 atomic %). Depending on the composition, several new modes can be observed in the Raman spectra from these alloys, although this paper did not discuss the spectra or the origin of these new modes in great detail.

Elemental substitutions have also been attempted in the bimetallic MCPs, although not as many reports exist as the monometallic MCPs. Vysochanskii *et al.* [266] studied the Raman spectra of $Sn_2P_2(Se_xS_{1-x})_6$, which exhibits several new peaks in the intermediate compositions (e.g. $x = 0.3$); these peaks originate from intermixed $P_2Se_6$ and $P_2S_6$ networks, thus a complex phonon mode structure (**Figure 9d**). With increasing Se, higher frequency peaks between 300 – 360 $cm^{-1}$ diminished in intensity, while the lower frequency peaks between 230 – 300 $cm^{-1}$ increased in intensity. This was attributed to the increase in intensity of modes involving the heavier Se atoms, hence the lower frequencies. The same group also investigated the effect of Se substitution in $CuInP_2S_6$ [267]. Raman spectra of $CuInP_2(Se_xS_{1-x})_6$ with $0 \leq x \leq 0.25$ showed that a small amount of Se substitution (x = 0.02) lowered the $T_C$ from 315 K to 300 K. The substitution led to the appearance of a new peak around 346 $cm^{-1}$ in the Raman spectrum and is due to $PS_2Se$ - $PS_3$ vibrations [266]. Within the frequency range of the anion deformation modes (200 – 300 $cm^{-1}$), no new peaks were observed as in $Sn_2P_2(Se_xS_{1-x})_6$. Rather, the $CuInP_2S_6$ modes broadened and weakened in intensity with increasing Se substitution. The Se substitution also had a big impact on the low frequency modes related to the $Cu^+$ and $In^{3+}$ ion vibrations. With increasing Se amount, the low-frequency librational modes red-shifted significantly. Based on the analysis of this Raman data, Vysochanskii *et al.* [267] hypothesized a disappearance of polar ordering between Se concentrations of 0.3 and 0.7, replaced by a dipole glass-like state. A similar suppression of $T_C$ to 288 K and a dipole glass behavior was also observed for $Cu_{0.9}Ag_{0.1}P_2S_6$, although the effect of Ag on the Raman spectrum of $CuInP_2S_6$ was not discussed in this work [268].

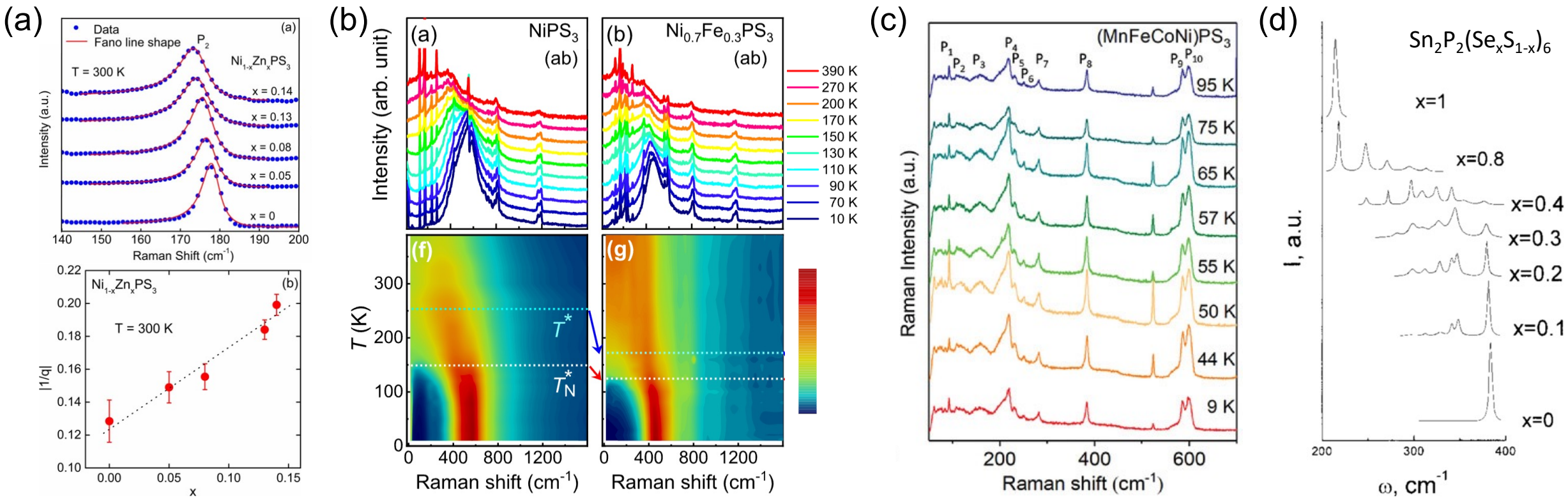

**Figure 9**. (a) Top - The Raman mode $P_2$ in $Ni_{1-x}Zn_xPS_3$ at 300 K for x = 0, 0.05, 0.08, 0.13, and 0.14. Bottom - The variation of the Fano parameter as a function of x [217]. (b) Top - Temperature-dependent Raman spectra from $Ni_{1-x}Fe_xPS_3$ for x = 0.5. Bottom - Contour plot of the two-magnon scattering intensity. The horizontal dotted lines denote the Néel temperature $T_N$ and short-range ordering temperatures $T^*$ [257]. (c) Temperature dependence of Raman spectra of $(MnFeCoNi)PS_3$ with a $T_N$ ~70 K [264]. (d) Raman spectra collected at 77 K from $Sn_2P_2(Se_xS_{1-x})_6$ solid solutions, showing the variation in the P-P bond vibrations with increasing Se substitution from bottom to top [266].

## Strain

Lattice strain, applied externally or internally, is an effective way to manipulate lattice constants, bond angles, and atomic positions, reshaping the internal structure of a material at the atomic scale. These localized lattice distortions result in changes to the physical properties and electronics band structure of the material, profoundly affecting and expanding the applications space. The effects of strain on the magnetic and electronic properties of MCPs and related 2D materials have been discussed previously [269–271] although the reports on the effect of external strain on the Raman modes of MCPs are scarce. Raman spectroscopy is an ideal tool to measure and quantify strain on atomic bonds through red and blue-shifted peak frequencies, as well as strain-induced broadening of peaks. The peak blue-shifts and red-shifts are typically attributed to compressive and tensile strain, respectively [272]. Compressive strains cause bond shortening, and with the force constant remaining the same, this results in a shift of the vibrational modes to higher frequencies. The blue-shift of Raman peak frequencies under hydrostatic compression on MCPs was discussed in detail above. Conversely, bond lengthening by tensile strain results in a lowering of vibrational mode frequencies. Hashemi *et al.* [111] theoretically explored the application of 0 – 4% biaxial tensile strain on $CdPS_3$ and $CdPSe_3$, where increasing strain lead to a linear softening of the Raman mode frequencies. Prominent $E_{4g}$ and $A_{1g}$ modes red-shifted by 1 to 4 $cm^{-1}$ per % strain (**Figure 10a**), making them useful as strain markers. One exception is an out-of-plane P motion in $CdPSe_3$ that can harden because in-plane tensile strain reduces layer thickness and strengthens the P-P bond. Calculations of elastic constants showed that the Young’s moduli of $MPX_3$ monolayers are about half that of $MoS_2$ and about one-fourth that of graphene. Selenides are softer than corresponding sulfides, and $NiPS_3$ is among the stiffer $MPX_3$ compounds, owing to its shorter M-S bonds [163].

In addition to external strain, internal strain can have a significant effect on the vibrational modes of MCPs. In particular, when $CuInP_2S_6$ is synthesized with Cu deficiencies ($Cu_{1-x}In_{1+x/3}P_2S_6$), its lattice undergoes a segregation into $CuInP_2S_6$ and $In_{4/3}P_2S_6$ domains that form self-assembled heterostructures within the same single crystal. The $In_{4/3}P_2S_6$ domains have a smaller layer thickness and area per $P_2S_6$ subunit, which induce a compressive strain on the neighboring $CuInP_2S_6$ domains and increases the $T_C$ [273]. Rao *et al.* [121] recently reported the effect of this segregation on the Raman spectra of the $CuInP_2S_6$-$In_{4/3}P_2S_6$ heterostructures. Firstly, with decreasing Cu content, distinct peaks corresponding to the $In_{4/3}P_2S_6$ domains were observed. The peaks around 100, 320, and 560 $cm^{-1}$ decreased in intensity with a loss of Cu, thus indicating that these peaks correspond to vibrational modes involving $Cu^+$ ions. Likewise, the peaks around 125, 137, 300, and 580 $cm^{-1}$ increased in intensity with decreasing Cu content, which indicated that these peaks correspond to modes involving the $In^{3+}$ ions within the IPS phase. Secondly, the data revealed red and blue-shifted Raman and IR peak frequencies that were correlated to lattice strains arising from the segregation of the material into $CuInP_2S_6$ and $In_{4/3}P_2S_6$ domains. Many of the Raman peaks in the $CuInP_2S_6$ and $In_{4/3}P_2S_6$ domains exhibited an apparent inflection (i.e., sharp red-shifts or blue-shifts) between a Cu/In ratio of 0.3–0.5 (**Figures 10b** and **10c**). The authors hypothesized that, depending on the Cu/In ratio, the shrinking (growing) $CuInP_2S_6$ ($In_{4/3}P_2S_6$) domains exert equal amounts of in-plane and out-of-plane strains on each other, thus causing the observed inflection, with a maximum strain in $Cu_{0.4}In_{1.2}P_2S_6$ (Cu/In ratio of 0.33). Additionally, thickness-dependent blue-shifts of Raman peak frequencies were observed in exfoliated flakes of $CuInP_2S_6$[274]. The blue-shift was significantly higher for thicknesses below 50 nm, which was attributed to substrate-induced compressive strain. Based on the frequency shift of the Raman modes, the estimated strain was around 1.5%. These effects were reversed after thermal annealing. Finally, Tang *et al.*[275] applied up to 1.1% uniaxial strain onto $CuInP_2S_6$ flakes exfoliated and transferred to thin polydimethylsiloxane (PDMS) substrates. The greatest shift in the Raman modes was observed for the $SP_3$ deformation mode around 260 $cm^{-1}$, which red-shifted by a few $cm^{-1}$ at the highest applied strain (1.1%).

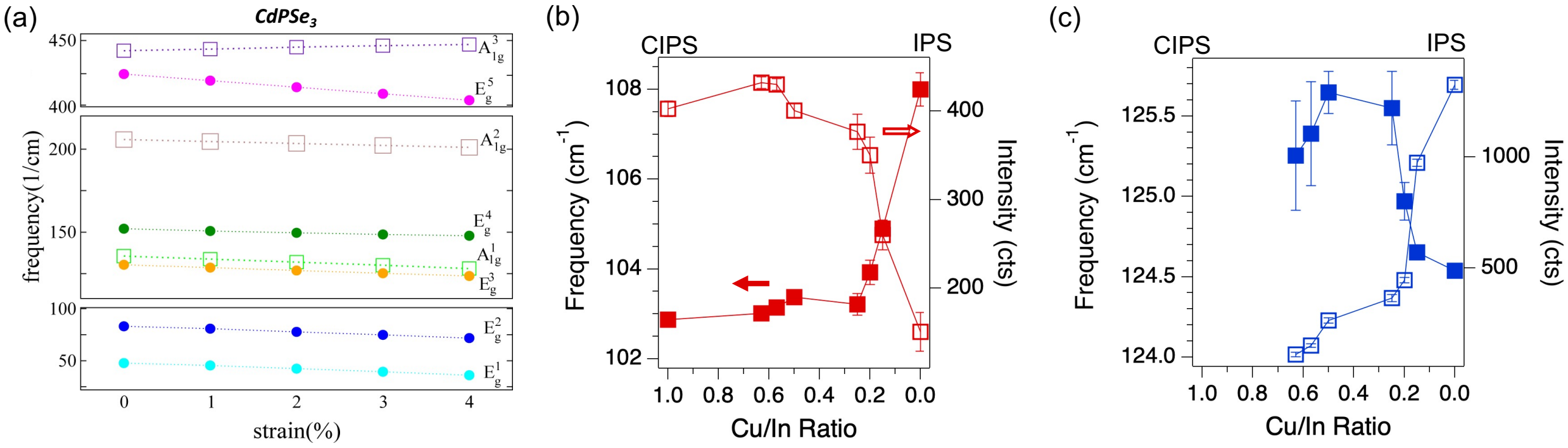

**Figure 10**. (a) Theoretically calculated effect of biaxial strain on Raman peak frequencies in $CdPSe_3$ [111]. Composition-dependent Raman peak frequencies (filled data points, left axis) and intensities (empty data points, right axis) of the (b) $CuInP_2S_6$ and (c) $In_{4/3}P_2S_6$ domains as a function of Cu/In ratio in $CuInP_2S_6$-$In_{4/3}P_2S_6$ heterostructures [121].

## Defects

Lattice defects are common in 2D materials, the most common being chalcogen vacancies. DFT studies have revealed formation energies for S and Se vacancies in $MnPX_3$, $NiPX_3$ and $CrPX_3$ to be between 1.2 and 1.6 eV [276], with lower values for Se compared to S vacancies. These energies are low among 2D materials like TMDs and indicate a high likelihood of forming chalcogen vacancies. The vacancies can be produced during synthesis, but they are more likely to form during the mechanical or chemical exfoliation process. Moreover, these vacancies can be created deterministically through electron [277,278] or ion-beam [279] irradiation to enable new functionalities. Defect engineering is therefore a very attractive way to manipulate the properties of 2D materials for applications such as sensing and catalysis [280].

The effect of defects on the electronic and magnetic properties of MCPs has been discussed in a few reviews [270,276,281]. However, there are not many reports on their effects on phonon modes of MCPs. Xu *et al.* [282] irradiated exfoliated flakes of $FePS_3$ with a $Ga^+$ ion beam, and observed a weakening of an out-of-plane Raman mode ($A_g^4$, see **Figure 2a**) with increasing $Ga^+$ ion exposure. Zhang *et al.* exposed exfoliated $NiPS_3$ nanosheets to an argon plasma; the subsequent Raman spectrum showed red-shifted Raman modes, which the authors attributed to lattice expansion due to the formation of atomic vacancies. Selhorst *et al.* [274] reported the appearance of a new weak intensity peak at ~395 $cm^{-1}$ in exfoliated flakes of $CuInP_2S_6$ (**Figure 11a**). This peak appeared at thicknesses below 50 nm and got stronger with decreasing thickness. DFT calculations revealed this peak to correspond to oxidized S vacancies. The same study also reported an asymmetry in the $PS_3$ stretching mode at 375 $cm^{-1}$ (**Figure 11b**), with a peak at lower frequency appearing and increasing in intensity with decreasing thickness. This lower-frequency sub-peak was attributed to increasing contribution from surface phonons, becoming prominent in flakes below 50 nm thickness. A similar peak was also reported in exfoliated flakes of $Sn_2P_2S_6$ [283]. In the case of selenides, the effect of defect formation can be seen more readily by the appearance of Raman peaks corresponding to amorphous Se and small clusters [284,285]. These are characterized by Raman peaks between 220 – 300 $cm^{-1}$; they can be sharp for small crystalline clusters which can be formed on the surface through precipitation and crystallization upon exposure to a laser or electron/ion beam source. Finally, we note that a broad PL emission band around 2 eV has been reported in several sulfur-based bimetallic MCPs [31,125,233,286,287]. Some of these studies resolve two peaks, with a major peak centered at 2.1 and a weaker low energy peak appearing around 1.96 eV as part of a broad low energy tail, The emission energy is lower than the band gap of the MCPs, and has been attributed to S vacancies. Evidence for this was obtained by Mukherjee *et al.*[125], who thermally annealed $AgScP_2S_6$ flakes and observed a 2.5x increase in the defect emission.

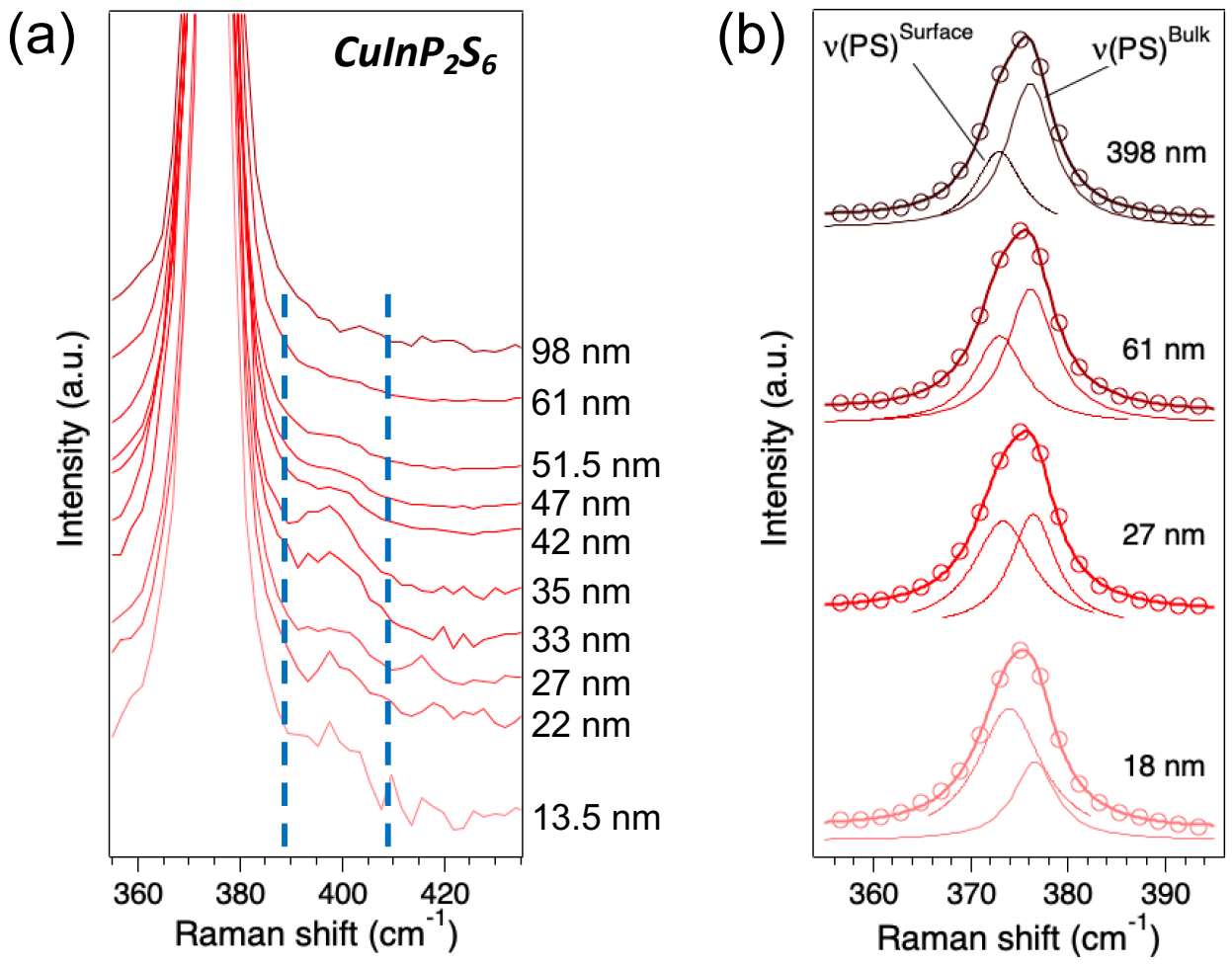

**Figure 11.** (a) Waterfall plot zoomed in around the high-frequency tail of the 375 $cm^{-1}$ peak. At lower thicknesses, a new peak at 395 $cm^{-1}$ appears, which is attributed to S-vacancy defects on the basal plane of $CuInP_2S_6$ [274]. (b) Waterfall plot showing the 375 $cm^{-1}$ vibrational mode in $CuInP_2S_6$ from mechanically exfoliated flakes with four different thicknesses. The peaks display a slight asymmetry that can be seen clearly by the deconvolution into two peaks. The lower and higher frequency peaks are attributed to surface and bulk phonons, respectively [274].

# Conclusions and Outlook

We have presented a review of Raman spectroscopy studies on MCPs (monometallic and bimetallic), an emerging class of 2D materials wherein each layer consists of a hexagonal arrangement of bipyramidal $P_2X_6$ octahedra with P-P dimers and metal ions within the octahedral sites. This atomic structure enables a range of crystal symmetries and structures, electronic band gaps and correlated electronic and magnetic functionalities. Many of these properties can be directly probed using optical and vibrational spectroscopy. MCPs exhibit numerous Raman-active modes between 150 – 600 $cm^{-1}$, many of which are common between the compounds and originating from bending, stretching and deformations of the $P_2X_6$ octahedra. Below 150 $cm^{-1}$, the Raman modes are influenced by long-range librations of the metal ions in the octahedra. Also appearing in the low frequency region are one- and two-magnon scattering peaks (in the magnetic MCPs); these couple to various optical phonon modes as observed clearly in temperature-dependent as well and magnetic-field-dependent Raman measurements. Evidence for EPC and SPC can be seen in asymmetric Fano peak lineshapes, and ExPC results in the appearance of (optical) phonon replicas in the emission spectrum. The wide variety of possible structures (**Figure 1**) and ions that can be incorporated (and substitute) into these lattices indicates the potential for discovery of new MCPs, as well as the possibilities for engineering new materials through doping and alloying. These approaches can enable new functionalities or greatly improve existing material functionalities. The structural changes brought about by alloying directly affect the vibrational properties of the MCPs and can be readily investigated using Raman spectroscopy.

## Prospects for Device Integration and *in situ* studies

*In situ* Raman spectroscopy provides the unique value of real-time monitoring of phenomena as they happen under actual working conditions. In the case of devices based on 2D MCPs, in situ Raman spectra can directly probe lattice dynamics, EPC/SPC/ExPC with a high spatial resolution (down to few 100 nm for a microscope setup with a high numerical aperture objective lens) during device operation. Hence, these quantities can be measured as a function of gate voltage and carrier densities where carrier injection perturbs the dielectric screening, modifies bond stiffness, and results in systematic shifts in the Raman peak frequencies and widths. The implementation of *in situ* Raman spectroscopy can also be easier than measuring devices in a scanning probe or electron microscope. Several devices can be mapped at the same time within a Raman microscope, enabling enable the comparison of these quantities at edges (for example, closer to the contacts) versus the centers of the channels. Measurement of the Stokes and anti-Stokes intensity ratios of certain peaks (for example, the 380 $cm^{-1}$ peak in the $MPS_3$ or the 218 $cm^{-1}$ peak in the $MPSe_3$ compounds) allows the estimation of the temperature of the material, and can reveal local channel temperatures under high current biases without the need for physical temperature probes. Moreover, as discussed above, peak shifts due to strain can also be directly measured under device operation. This kind of metrology has been employed with great success to simultaneously map temperature and stress in in silicon-based devices[288]. Lastly, by monitoring peak widths *in situ*, as well as the appearance of defect modes (as discussed above), it is possible to estimate device quality and material degradation under real working (i.e. operando) conditions. This information is invaluable for device reliability testing, reducing the time required for ex situ (post-mortem) failure analysis and speeding up the device development process.

In addition to monitoring device performance *in situ*, it may also be possible to directly measure ferroelectric and magnetic behavior during device operation. For example, the low-frequency Raman modes below 50 $cm^{-1}$ in ferroelectric $CuInP_2S_6$ arise from extended long-range vibrations of the $Cu^+$ and $In^{3+}$ ions. As discussed above and in Ref. [132], the intensities of these modes vary significantly across $T_C$. Thus, it might be possible to see similar changes in the intensities of these peaks during ferroelectric device switching. Similarly, it may also be possible to directly monitor magnon or two-magnon peaks under the effect of electromagnetic fields in Hall measurements. These measurements require specialized instrumentation where optical access to the device is necessary to collect spectral data. Consequently, the measurements may not work for all device geometries; for example, a thick top gate or metal electrodes might obscure Raman signals from the active channels. These practical challenges notwithstanding, *in situ* and operando Raman spectroscopy [289–293] are vital tools for understanding and improving device performance and present distinct advantages over other *in situ* characterization techniques such as scanning probe microscopy (SPM) and electron microscopy (EM). One advantage over SPM and EM is the relative ease of implementation of Raman spectroscopy and the much shorter timescales and larger length scales afforded by 2D mapping. Another advantage, particularly over EM, is the ability to measure Raman spectra from wide band gap materials (many of the sulfur-based MCPs have wide gaps) under resonance and non-resonance conditions by choosing an appropriate excitation energy.

Beyond single materials, the possibilities for fabricating multi-layered heterostructures through exfoliation and stacking [294,295] enables the potential to combine the properties of two dissimilar MCPs through interface coupling. Previous studies on 2D TMDs have shown the appearance of new low frequency layer breathing modes in heterostructures between various 2D materials ($MoS_2/WSe_2$, $MoSe_2/MoS_2$, $WS_2/hBN$) [296–298]. These modes appear due to resonant coupling of one of the between electronic transistions in the materials. In turn, this change in electronic states may affect the PL intensity from the monolayers composing the heterostructure. Note that these effects have only been observed in heterobilayers, i.e., heterostructures formed between two dissimilar monolayers. Such studies have yet to be performed on bilayer MCP heterostructures, so it would be interesting to see how the aforementioned low-frequency cation vibrational modes may interact through magnetoelectric coupling between FE/AFE and FM/AFM materials. Such a coupling allows for the energy-efficient manipulation of the memory state (e.g. electrically controlled magnetic memory), as well as ushering in new paradigms such as in-memory computation. First principles calculations have shown that a $CuCrP_2S_6$/$CuInP_2S_6$ heterobilayer results in four polarization states that are all FM ground states with type II band alignment [299]. Such a coupling has been realized experimentally in recent measurements on $CuInP_2S_6$/$Fe_3GeTe_2$ [300] and $CuCrP_2S_6$/$Fe_3GeTe_2$ [301] heterostructures, which revealed the magnetoelectric coupling between the constituents in the form of non-volatile multi-state memory in tunnel junction devices, although these studies did not report coupling-induced phonon modes. Furthermore, the experimental studies employed multi-layered heterostructures rather than heterobilayers. But considering the strength of the out of plane polarization in the FE/AFE MCPs and the various spin orderings observed in the AFM materials, it might indeed be possible to measure magnetoelectric coupling effects in MCP heterostructures even with few/multi-layered flakes forming the heterostructures. For example, scanning probe studies have shown that, by applying a bias to the probe tip, $Cu^+$ ions in $CuInP_2S_6$ can migrate through the lattice along the stacking direction, i.e., between layers [302]. This is possible because of the high conductivity of $Cu^+$ ions in $CuInP_2S_6$ (the same is also observed in $CuInP_2Se_6$ [303]), which can be manipulated by the spins (via the application of a magnetic field) of an AFM MCP in a heterostructure. In this scenario, the low-frequency cation vibrational modes can be especially useful indicators to study the dynamics of $Cu^+$ ion diffusion due to magnetoelectric coupling. Concurrently, the Fano lineshapes of the Raman peaks or the magnon peaks in the spectra from the AFM MCPs can reveal complementary information about the magnetic material. Future optical and vibrational spectroscopy studies in the presence of external electric or magnetic fields on such heterostructures may therefore provide crucial information about the mechanism and how to manipulate the magnetoelectric coupling effect, between magnons, phonons and excitons in these heterostructures.

## Advances in Computations

Finally, in the age of machine learning, the generation of large datasets of computed spectra have recently emerged. The computational Raman database (https://ramandb.oulu.fi/) containing 5099 compounds was introduced using a VASP and Phonopy workflow in which structures were linked to the Materials Project. Phonon mode frequencies were derived from Phonopy and Raman tensors were then obtained from finite differences of the dielectric response. A database of computed Raman spectra for 161 inorganic compounds was also derived using the CRYSTAL code, the PBE0 hybrid functional, localized Gaussian basis sets, and coupled-perturbed KS Raman tensors [304]. Further, Raman spectra for 3504 2D materials were reported using all-electron DFPT in the FHI-aims code with structures derived from 2DMatPedia [305]. In another example of a library for 2D materials, it was demonstrated that calculated

Raman fingerprints can support experimental assignment when many structurally related compounds have similar compositions but different vibrational signatures [306]. Calculated Raman spectra for 55 inorganic compounds in a Materials Project-related workflow [307] demonstrated the feasibility of using automated first principles calculations to evaluate Raman spectra across diverse materials. More recent automated Raman workflows broadened the capability from the use of a single exchange-correlation DFT functional towards workflows that can compare spectra across functionals [308]. These studies show progress in development of Raman datasets, which could potentially leverage machine learning to include more complex calculations such as PAM, EPC, ExPC and magnon dispersions to greatly expand our toolset for characterizing new MCPs and their heterostructures.

## Acknowledgements

The authors gratefully acknowledge funding from the U.S. Air Force Office of Scientific Research LRIR grant no. RX26COR010.

# References

[1] K. S. Novoselov, A. Mishchenko, A. Carvalho, A. Castro Neto, *Science* **2016**, *353*, aac9439.

[2] M. A. Susner, M. Chyasnavichyus, M. A. McGuire, P. Ganesh, P. Maksymovych, *Adv. Mater.* **2017**, *29*, 1602852.

[3] R. Brec, *Solid State Ion.* **1986**, *22*, 3.

[4] G. Le Flem, R. Brec, G. Ouvard, A. Louisy, P. Segransan, *J. Phys. Chem. Solids* **1982**, *43*, 455.

[5] B. Huang, G. Clark, E. Navarro-Moratalla, D. R. Klein, R. Cheng, K. L. Seyler, D. Zhong, E. Schmidgall, M. A. McGuire, D. H. Cobden, W. Yao, D. Xiao, P. Jarillo-Herrero, X. Xu, *Nature* **2017**, *546*, 270.

[6] F. Wang, T. A. Shifa, P. Yu, P. He, Y. Liu, F. Wang, Z. Wang, X. Zhan, X. Lou, F. Xia, *Adv. Funct. Mater.* **2018**, *28*, 1802151.

[7] F. Liu, L. You, K. L. Seyler, X. Li, P. Yu, J. Lin, X. Wang, J. Zhou, H. Wang, H. He, S. T. Pantelides, W. Zhou, P. Sharma, X. Xu, P. M. Ajayan, J. Wang, Z. Liu, *Nat. Commun.* **2016**, *7*, 12357.

[8] R. Basnet, J. Hu, *Nanoscale* **2024**, *16*, 15851.

[9] M. A. Susner, R. Rao, A. T. Pelton, M. V. McLeod, B. Maruyama, *Phys. Rev. Mater.* **2020**, *4*, 104003.

[10] J. Guo, Y. Cheng, M. A. Susner, R. P. Siebenaller, Z. Morgan, F. Ye, *Adv. Sci.* **2026**, *13*, e24227.

[11] J. Guo, R. P. Siebenaller, M. A. Susner, J. Yan, Z. Morgan, F. Ye, *Phys. Rev. B* **2026**, *114*, 014401.

[12] B. E. Taylor, J. Steger, A. Wold, *J. Solid State Chem.* **1973**, *7*, 461.

[13] W. Klingen, R. Ott, H. Hahn, *Z. Anorg. Allg. Chem.* **1973**, *396*, 271.

[14] H. Mutka, C. Payen, P. Molinié, *Europhys. Lett.* **1993**, *21*, 623.

[15] C. Payen, H. Mutka, J. L. Soubeyroux, P. Molinié, P. Colombet, *J. Magn. Magn. Mater.* **1992**, *104–107*, 797.

[16] M. Bouaziz, L. Schue, N. F. Andriambelaza, N. Alyabyeva, J.-C. Girard, P. Dudin, F. Cadiz, J. Avila, Y. Dappe, C. Gonzalez, J. Chaste, F. Oehler, C. Giorgetti, F. Sirotti, A. Ouerghi, *Phys. Rev. B* **2025**, *112*, 245423.

[17] K. Du, X. Wang, Y. Liu, P. Hu, M. I. B. Utama, C. K. Gan, Q. Xiong, C. Kloc, *ACS Nano* **2016**, *10*, 1738.

[18] C. Calareso, V. Grasso, L. Silipigni, *J. Appl. Phys.* **1997**, *82*, 6228.

[19] Y. Jin, Y. Jin, K. Li, M. Yan, Y. Guo, Y. Zhou, A. Preobrajenski, Y. Dedkov, E. Voloshina, *J. Phys. Chem. Lett.* **2022**, *13*, 10486.

[20] Y. Guo, G. Cai, J. Zhou, J. Yang, E. Voloshina, Y. Dedkov, *ChemPhysChem* **2024**, *25*, e202400039.

[21] C. Calareso, V. Grasso, F. Neri, L. Silipigni, *J. Phys. Condens. Matter* **1997**, *9*, 4791.

[22] R. Brec, D. M. Schleich, G. Ouvrard, A. Louisy, J. Rouxel, *Inorg. Chem.* **1979**, *18*, 1814.

[23] S. Wang, J. Zhou, Z. Zhou, Y. Hu, Q. Li, J. Xue, Z. Feng, Q. Yan, Z. Luo, R. Feng, Y. Weng, J. Yao, S. Ju, L. Fang, L. You, *Adv. Funct. Mater.* **2024**, *34*.

[24] P. A. Joy, S. Vasudevan, *Phys. Rev. B* **1992**, *46*, 5425.

[25] J. He, S. H. Lee, F. Naccarato, G. Brunin, R. Zu, Y. Wang, L. Miao, H. Wang, N. Alem, G. Hautier, G.-M. Rignanese, Z. Mao, V. Gopalan, *ACS Photonics* **2022**, *9*, 1724.

[26] M. A. Gave, D. Bilc, S. D. Mahanti, J. D. Breshears, M. G. Kanatzidis, *Inorg. Chem.* **2005**, *44*, 5293.

[27] O. Volochanskyi, S. Juergensen, V. Valeš, K. Surbhi, M. Mergl, K. Mosina, Z. Sofer, J. Honolka, P. Kusch, M. Kalbáč, *Adv. Funct. Mater.* **2026**, *36*, e27639.

[28] Z. Ouili, A. Leblanc, P. Colombet, *J. Solid State Chem.* **1987**, *66*, 86.

[29] J. Zhen, Q. Huang, S. Wan, H. Dong, L. Zhang, B. Chen, *J. Phys. Chem. C* **2022**, *126*, 7711.

[30] M. Y. Noor, R. Siebenaller, W. Liu, Z. Zhai, C. Kuz, S. Zhang, M. U. Kahaly, G. Nagy, A. Mushtaq, R. Rao, E. Rowe, B. S. Conner, B. Lv, M. A. Susner, E. Chowdhury, *Highly Efficient Second/Third Harmonic Generation in van der Waals Layered Material $AgScP_2S_6$ with Anisotropic Polarization and Temperature Dependence*, arXiv, **2026.**

[31] A. Mushtaq, M. Y. Noor, R. Siebenaller, E. DeAngelis, A. Fisher, L. Clink, J. Twardowski, G. K. Salman, R. C. Myers, E. Rowe, B. S. Conner, M. A. Susner, E. Chowdhury, *J. Phys. Chem. Lett.* **2023**, *14*, 3527.

[32] M. Chen, L. Qi, L. Zhou, M. A. Iqbal, S. Dai, X. Wu, Z. Li, R. Zhang, H. Wang, B. Fan, L. Xiang, H. Cai, X. Kong, Y.-J. Zeng, *Adv. Opt. Mater.* **2025**, *13*, e01644.

[33] L. Zhu, D. Wei, Y. Zhou, H. Jiang, Q. Yin, M. Zeng, Y. Zheng, K. Ren, Q. Zhao, *J. Chem. Phys.* **2025**, *163*, 194703.

[34] R.-R. Ma, D.-D. Xu, Q.-L. Zhong, C.-R. Zhong, R. Huang, P.-H. Xiang, N. Zhong, C.-G. Duan, *Adv. Mater. Interfaces* **2022**, *9*, 2101769.

[35] V. Maisonneuve, C. Payen, V. B. Cajipe, *J. Solid State Chem.* **1995**, *116*, 208.

[36] V. Maisonneuve, M. Evain, C. Payen, V. B. Cajipe, P. Molinié, *J. Alloys Compd.* **1995**, *218*, 157.

[37] S. Fang, Q. Dong, Z. Li, H. Tian, T. Liu, R. Li, X. Jing, L. Yue, C. Li, R. Liu, Q. Li, B. Liu, *J. Phys. Chem. C* **2023**, *127*, 8383.

[38] I. P. Studenyak, V. V. Mitrovcij, G. S. Kovacs, M. I. Gurzan, O. A. Mykajlo, Y. M. Vysochanskii, V. B. Cajipe, *Phys. Status Solidi B* **2003**, *236*, 678.

[39] F. M. Oliveira, J. Paštika, I. Plutnarová, V. Mazánek, K. Strutyński, M. Melle-Franco, Z. Sofer, R. Gusmão, *Small Methods* **2023**, *7*, 2201358.

[40] H. Zhao, Y. Yan, X. Song, Z. Ma, T. Tian, Y. Jiang, X. Li, C. Xia, J. Li, *Nanoscale* **2021**, *13*, 3757.

[41] C. Li, T. Liu, Z. Wang, X. Cao, C. Zhu, D. Li, *J. Colloid Interface Sci.* **2025**, *700*, 138494.

[42] H. Sun, L. Qiu, Y. Han, E. Yi, J. Li, M. Huo, C. Huang, H. Liu, M. Li, W. Wang, D.-X. Yao, B. A. Frandsen, B. Shen, Y. Hou, M. Wang, *Mater. Today Phys.* **2023**, *36*, 101188.

[43] P. Dong, H. Sun, C. Wu, P. Li, *Acta Mater.* **2026**, *309*, 122064.

[44] V. K. Sangwan, D. G. Chica, T.-C. Chu, M. Cheng, M. A. Quintero, S. Hao, C. E. Mead, H. Choi, R. Zu, J. Sheoran, J. He, Y. Liu, E. Qian, C. C. Laing, M.-A. Kang, V. Gopalan, C. Wolverton, V. P. Dravid, L. J. Lauhon, M. C. Hersam, M. G. Kanatzidis, *Sci. Adv.* **2024**, *10*, eado8272.

[45] R. Su, Y. Li, C. Chen, Y. Yuan, H. Guo, *Chin. Phys. B* **2025**, *34*, 066205.

[46] M. A. Susner, B. S. Conner, E. Rowe, R. Siebenaller, A. Giordano, M. V. McLeod, C. R. Ebbing, T. J. Bullard, R. Selhorst, T. J. Haugan, J. Jiang, R. Pachter, R. Rao, *J. Phys. Chem. C* **2024**, *128*, 4265.

[47] R. Rao, E. Rowe, R. Siebenaller, J. T. Goldstein, A. Alfieri, B. Choi, R. Selhorst, A. N. Giordano, J. Jiang, C. E. Stevens, T. T. Mai, T. C. Back, R. Pachter, J. R. Hendrickson, D. Jariwala, M. A. Susner, *Matter* **2025**, *8*, 101929.

[48] C. Zhang, W. Ji, P. Li, C. Zhang, P.-J. Wang, *Chem. Phys. Lett.* **2021**, *780*, 138933.

[49] T. V. Vu, A. A. Lavrentyev, B. V. Gabrelian, D. D. Vo, V. I. Sabov, M. Yu. Sabov, I. E. Barchiy, M. Piasecki, O. Y. Khyzhun, *Chem. Phys.* **2020**, *536*, 110813.

[50] A. Pfitzner, S. Seidlmayer, *Z. Anorg. Allg. Chem.* **2009**, *635*, 704.

[51] Y. Peng, X. Cheng, P. Gu, F. Wang, J. Yang, M. Xue, W. Yang, C. Wang, S. Liu, K. Watanabe, T. Taniguchi, Y. Ye, J. Yang, *Adv. Funct. Mater.* **2020**, *30*, 1910036.

[52] R. Pfeiff, R. Kniep, *Z. Naturforschung B* **1993**, *48*, 1270.

[53] X. Bourdon, V. Maisonneuve, V. B. Cajipe, C. Payen, J. E. Fischer, *J. Alloys Compd.* **1999**, *283*, 122.

[54] F. Sun, H. Xu, W. Hong, Z. Sun, W. Liu, *Adv. Funct. Mater.* **2024**, *34*, 2313776.

[55] G. Placzek, In *Handbuch der Radiologie*, Akademische Verlagsgesellschaft, Leipzig, **1934**, pp. 207–374.

[56] M. Born, M. Bradburn, *Proc. R. Soc. Lond. Ser. Math. Phys. Sci.* **1947**, *188*, 161.

[57] R. Loudon, **1964**, *13*, 423.

[58] W. Fateley, N. T. McDevitt, F. F. Bentley, *Appl. Spectrosc.* **1971**, *25*, 155.

[59] D. L. Rousseau, R. P. Bauman, S. P. S. Porto, *J. Raman Spectrosc.* **1981**, *10*, 253.

[60] A. S. Barker, R. Loudon, *Rev. Mod. Phys.* **1972**, *44*, 18.

[61] D. Porezag, M. R. Pederson, *Phys. Rev. B* **1996**, *54*, 7830.

[62] M. R. Pederson, K. A. Jackson, *Phys. Rev. B* **1990**, *41*, 7453.

[63] M. Lazzeri, F. Mauri, *Phys. Rev. B* **2003**, *68*, 161101.

[64] M. Lazzeri, F. Mauri, *Phys. Rev. Lett.* **2003**, *90*, 036401.

[65] P. DeCicco, F. Johnson, *Proc. R. Soc. Lond. Math. Phys. Sci.* **1969**, *310*, 111.

[66] R. M. Pick, M. H. Cohen, R. M. Martin, *Phys. Rev. B* **1970**, *1*, 910.

[67] S. Baroni, S. De Gironcoli, A. Dal Corso, P. Giannozzi, *Rev. Mod. Phys.* **2001**, *73*, 515.

[68] W. Kohn, L. J. Sham, *Phys. Rev.* **1965**, *140*, A1133.

[69] P. Hohenberg, W. Kohn, *Phys. Rev.* **1964**, *136*, B864.

[70] S. Baroni, P. Giannozzi, A. Testa, *Phys. Rev. Lett.* **1987**, *58*, 1861.

[71] X. Gonze, *Phys. Rev. A* **1995**, *52*, 1096.

[72] M. Veithen, X. Gonze, P. Ghosez, *Phys. Rev. B—Condensed Matter Mater. Phys.* **2005**, *71*, 125107.

[73] A. Hashemi, A. V. Krasheninnikov, M. Puska, H.-P. Komsa, *Phys. Rev. Mater.* **2019**, *3*, 023806.

[74] Y. Gillet, M. Giantomassi, X. Gonze, *Phys. Rev. B—Condensed Matter Mater. Phys.* **2013**, *88*, 094305.

[75] Y. Gillet, S. Kontur, M. Giantomassi, C. Draxl, X. Gonze, *Sci. Rep.* **2017**, *7*, 7344.

[76] S. Reichardt, L. Wirtz, *Phys. Rev. B* **2019**, *99*, 174312.

[77] S. Reichardt, L. Wirtz, *Sci. Adv.* **2020**, *6*, eabb5915.

[78] P. Giannozzi, S. Baroni, N. Bonini, M. Calandra, R. Car, C. Cavazzoni, D. Ceresoli, G. L. Chiarotti, M. Cococcioni, I. Dabo, *J. Phys. Condens. Matter* **2009**, *21*, 395502.

[79] P. Giannozzi, O. Andreussi, T. Brumme, O. Bunau, M. Buongiorno Nardelli, M. Calandra, R. Car, C. Cavazzoni, D. Ceresoli, M. Cococcioni, N. Colonna, I. Carnimeo, A. Dal Corso, S. de Gironcoli, P. Delugas, R. A. DiStasio, A. Ferretti, A. Floris, G. Fratesi, G. Fugallo, R. Gebauer, U. Gerstmann, F. Giustino, T. Gorni, J. Jia, M. Kawamura, H.-Y. Ko, A. Kokalj, E. Küçükbenli, et al., *J. Phys. Condens. Matter* **2017**, *29*, 465901.

[80] P. Giannozzi, O. Baseggio, P. Bonfà, D. Brunato, R. Car, I. Carnimeo, C. Cavazzoni, S. de Gironcoli, P. Delugas, F. Ferrari Ruffino, A. Ferretti, N. Marzari, I. Timrov, A. Urru, S. Baroni, *J. Chem. Phys.* **2020**, *152*, 154105.

[81] H. Lee, S. Poncé, K. Bushick, S. Hajinazar, J. Lafuente-Bartolome, J. Leveillee, C. Lian, J.-M. Lihm, F. Macheda, H. Mori, H. Paudyal, W. H. Sio, S. Tiwari, M. Zacharias, X. Zhang, N. Bonini, E. Kioupakis, E. R. Margine, F. Giustino, *Npj Comput. Mater.* **2023**, *9*, 156.

[82] J. Huang, R. Liu, Y. Zhang, N. Tuan Hung, H. Guo, R. Saito, T. Yang, *Comput. Phys. Commun.* **2025**, 110005.

[83] J. P. Perdew, K. Burke, M. Ernzerhof, *Phys. Rev. Lett.* **1996**, *77*, 3865.

[84] J. P. Perdew, A. Ruzsinszky, G. I. Csonka, O. A. Vydrov, G. E. Scuseria, L. A. Constantin, X. Zhou, K. Burke, *Phys. Rev. Lett.* **2008**, *100*, 136406.

[85] J. Sun, A. Ruzsinszky, J. P. Perdew, *Phys. Rev. Lett.* **2015**, *115*, 036402.

[86] C. Adamo, V. Barone, *J. Chem. Phys.* **1999**, *110*, 6158.

[87] J. Heyd, G. E. Scuseria, M. Ernzerhof, *J. Chem. Phys.* **2003**, *118*, 8207.

[88] D. M. Ceperley, B. J. Alder, *Phys. Rev. Lett.* **1980**, *45*, 566.

[89] S. Grimme, J. Antony, S. Ehrlich, H. Krieg, *J. Chem. Phys.* **2010**, *132*, 154104.

[90] G. Kresse, J. Furthmuller, *Phys Rev B* **1996**, *54*, 11169.

[91] G. Kresse, J. Furthmüller, *Comput. Mater. Sci.* **1996**, *6*, 15.

[92] G. Kresse, D. Joubert, *Phys. Rev. B* **1999**, *59*, 1758.

[93] A. Togo, I. Tanaka, *Scr. Mater.* **2015**, *108*, 1.

[94] M. Bagheri, H.-P. Komsa, *Sci. Data* **2023**, *10*, 80.

[95] J. M. Skelton, L. A. Burton, A. J. Jackson, F. Oba, S. C. Parker, A. Walsh, *Phys. Chem. Chem. Phys.* **2017**, *19*, 12452.

[96] X. Gonze, B. Amadon, P.-M. Anglade, J.-M. Beuken, F. Bottin, P. Boulanger, F. Bruneval, D. Caliste, R. Caracas, M. Côté, T. Deutsch, L. Genovese, Ph. Ghosez, M. Giantomassi, S. Goedecker, D. R. Hamann, P. Hermet, F. Jollet, G. Jomard, S. Leroux, M. Mancini, S. Mazevet, M. J. T. Oliveira, G. Onida, Y. Pouillon, T. Rangel, G.-M. Rignanese, D. Sangalli, R. Shaltaf, et al., *Comput. Phys. Commun.* **2009**, *180*, 2582.

[97] A. H. Romero, D. C. Allan, B. Amadon, G. Antonius, T. Applencourt, L. Baguet, J. Bieder, F. Bottin, J. Bouchet, E. Bousquet, *J. Chem. Phys.* **2020**, *152*.

[98] R. Dovesi, R. Orlando, A. Erba, C. M. Zicovich-Wilson, B. Civalleri, S. Casassa, L. Maschio, M. Ferrabone, M. De La Pierre, P. D’Arco, Y. Noël, M. Causà, M. Rérat, B. Kirtman, *Int. J. Quantum Chem.* **2014**, *114*, 1287.

[99] A. Erba, J. K. Desmarais, S. Casassa, B. Civalleri, L. Donà, I. J. Bush, B. Searle, L. Maschio, L. Edith-Daga, A. Cossard, C. Ribaldone, E. Ascrizzi, N. L. Marana, J.-P. Flament, B. Kirtman, *J. Chem. Theory Comput.* **2023**, *19*, 6891.

[100] L. Maschio, B. Kirtman, M. Rérat, R. Orlando, R. Dovesi, *J. Chem. Phys.* **2013**, *139*, 164102.

[101] R. He, H. Wang, F. Liu, S. Liu, H. Liu, Z. Zhong, *Phys. Rev. B* **2023**, *108*, 024305.

[102] T. Li, Y. Wu, G. Yu, S. Li, Y. Ren, Y. Liu, J. Liu, H. Feng, Y. Deng, M. Chen, *Nat. Commun.* **2024**, *15*, 2653.

[103] S. Li, J. Yuan, T. Ouyang, A. Pan, M. Chen, *Phys. Rev. B* **2026**, *113*, 125417.

[104] T. Adel, M. F. Munoz, T. T. Mai, C. E. Wilson-Stokes, R. Torsi, K. M. Linne von Berg, A. Thieffry, J. R. Simpson, A. R. Hight Walker, *J. Raman Spectrosc.* **2026**, *57*, 919.

[105] Z. Sun, G. Ye, C. Zhou, M. Huang, N. Huang, X. Xu, Q. Li, G. Zheng, Z. Ye, C. Nnokwe, L. Li, H. Deng, L. Yang, D. Mandrus, Z. Y. Meng, K. Sun, C. R. Du, R. He, L. Zhao, *Nat. Phys.* **2024**, *20*, 1764.

[106] T. T. Mai, A. McCreary, K. F. Garrity, R. L. Dally, S. Shah, B. C. Chakoumakos, M. N. A. Taj, J. W. Lynn, M. A. McGuire, B. S. Conner, M. Zebarjadi, J. L. Musfeldt, A. R. Hight Walker, R. Rao, M. A. Susner, *Phys. Rev. B* **2025**, *112*, 214435.

[107] M. Bernasconi, G. L. Marra, G. Benedek, L. Miglio, M. Jouanne, C. Julien, M. Scagliotti, M. Balkanski, *Phys. Rev. B* **1988**, *38*, 12089.

[108] D. Wright, Z. Ebrahim Nataj, E. Guzman, J. Polster, M. Bouman, F. Kargar, A. A. Balandin, *Appl. Phys. Lett.* **2024**, *124*, 161903.

[109] C. Sourisseau, J. P. Forgerit, Y. Mathey, *J. Solid State Chem.* **1983**, *49*, 134.

[110] Q. Xie, Y. Chen, S. Zeng, L. Chen, W. Wang, L. Ma, G. Cheng, *J. Phys. Chem. C* **2024**, *128*, 16062.

[111] A. Hashemi, H.-P. Komsa, M. Puska, A. V. Krasheninnikov, *J. Phys. Chem. C* **2017**, *121*, 27207.

[112] C.-T. Kuo, M. Neumann, K. Balamurugan, H. J. Park, S. Kang, H. W. Shiu, J. H. Kang, B. H. Hong, M. Han, T. W. Noh, J.-G. Park, *Sci. Rep.* **2016**, *6*, 20904.

[113] M. Scagliotti, M. Jouanne, M. Balkanski, G. Ouvrard, G. Benedek, *Phys. Rev. B* **1987**, *35*, 7097.

[114] M. Scagliotti, M. Jouanne, M. Balkanski, G. Ouvrard, *Solid State Commun.* **1985**, *54*, 291.

[115] A. McCreary, J. R. Simpson, T. T. Mai, R. D. McMichael, J. E. Douglas, N. Butch, C. Dennis, R. Valdés Aguilar, A. R. Hight Walker, *Phys. Rev. B* **2020**, *101*, 064416.

[116] T. Babuka, M. Makowska-Janusik, A. V. Peschanskii, K. E. Glukhov, S. L. Gnatchenko, Yu. M. Vysochanskii, *Comput. Mater. Sci.* **2020**, *177*, 109592.

[117] K. Kim, S. Y. Lim, J.-U. Lee, S. Lee, T. Y. Kim, K. Park, G. S. Jeon, C.-H. Park, J.-G. Park, H. Cheong, *Nat. Commun.* **2019**, *10*, 345.

[118] M. Balkanski, M. Jouanne, G. Ouvrard, M. Scagliotti, *J. Phys. C Solid State Phys.* **1987**, *20*, 4397.

[119] N. Li, M. Dai, Q. Wang, S. Ma, Y. Sun, B. Chen, R. Duan, Z. Wang, A. V. Trukhanov, C. Li, Z. Liu, X. Luo, X. Zhao, *Adv. Mater.* **2026**, *38*, e23655.

[120] C.-Y. Zhu, Z. Zhang, J.-K. Qin, Z. Wang, C. Wang, P. Miao, Y. Liu, P.-Y. Huang, Y. Zhang, K. Xu, L. Zhen, Y. Chai, C.-Y. Xu, *Nat. Commun.* **2023**, *14*, 2521.

[121] R. Rao, R. Selhorst, J. Jiang, B. S. Conner, R. Siebenaller, E. Rowe, A. N. Giordano, R. Pachter, M. A. Susner, *Chem. Mater.* **2023**.

[122] Yu. M. Vysochanskii, V. A. Stephanovich, A. A. Molnar, V. B. Cajipe, X. Bourdon, *Phys. Rev. B* **1998**, *58*, 9119.

[123] T. Babuka, K. Glukhov, Y. Vysochanskii, M. Makowska-Janusik, *RSC Adv.* **2018**, *8*, 6965.

[124] S. N. Neal, S. Singh, X. Fang, C. Won, F. Huang, S.-W. Cheong, K. M. Rabe, D. Vanderbilt, J. L. Musfeldt, *Phys. Rev. B* **2022**, *105*, 075151.

[125] A. Mukherjee, D. Wlodarczyk, A. K. Somakumar, P. Sybilski, R. Siebenaller, R. Rao, M. A. Susner, A. Suchocki, S. V. Boriskina, *Adv. Opt. Mater.* **2024**, *12*, 2400481.

[126] J. Tang, B. J. Lawrie, M. Cheng, Y.-C. Wu, H. Zhao, D. Kong, R. Lu, C.-H. Yao, Z. Gai, A.-P. Li, M. Li, X. Ling, *J. Phys. Chem. Lett.* **2025**, *16*, 4336.

[127] W. He, D. Wu, L. Kong, P. Yu, G. Yang, *Adv. Mater.* **2024**, *36*, 2312541.

[128] V. Maisonneuve, V. B. Cajipe, A. Simon, R. Von Der Muhll, J. Ravez, *Phys. Rev. B* **1997**, *56*, 10860.

[129] L. You, Y. Zhang, S. Zhou, A. Chaturvedi, S. A. Morris, F. Liu, L. Chang, D. Ichinose, H. Funakubo, W. Hu, T. Wu, Z. Liu, S. Dong, J. Wang, *Sci. Adv.* **2019**, *5*, eaav3780.

[130] D. Zhang, Z.-D. Luo, Y. Yao, P. Schoenherr, C. Sha, Y. Pan, P. Sharma, M. Alexe, J. Seidel, *Nano Lett.* **2021**, *21*, 995.

[131] S. Zhou, L. You, H. Zhou, Y. Pu, Z. Gui, J. Wang, *Front. Phys.* **2020**, *16*, 13301.

[132] R. Rao, R. Selhorst, B. S. Conner, M. A. Susner, *Phys. Rev. Mater.* **2022**, *6*, 045001.

[133] E. Park, J. P. Philbin, H. Chi, J. J. Sanchez, C. Occhialini, G. Varnavides, J. B. Curtis, Z. Song, J. Klein, J. D. Thomsen, M.-G. Han, A. C. Foucher, K. Mosina, D. Kumawat, N. Gonzalez-Yepez, Y. Zhu, Z. Sofer, R. Comin, J. S. Moodera, P. Narang, F. M. Ross, *Adv. Mater.* **2024**, *36*, 2401534.

[134] C. B. Auti, A. G. Chakkar, S. Semwal, S. Selter, Y. Shemerliuk, B. Büchner, S. Aswartham, K. Pal, P. Kumar, *J. Mater. Chem. C* **2026**, *14*, 3504.

[135] J. Xu, L. Li, N. Wang, X. Chang, R.-C. Xiao, X. Hu, H. Zhu, G. Wu, B. Li, X. Yang, Z. Sheng, *Adv. Funct. Mater.* **2026**, *36*, e18545.

[136] Y. Sun, R. Zhang, J. Tan, S. Zeng, S. Li, Q. Wei, Z.-Y. Zhang, S. Zhao, X. Zou, B. Liu, H.-M. Cheng, *Sci. Adv.* **2025**, *11*, eadr3105.

[137] R. Rao, J. Jiang, R. Pachter, T. T. Mai, V. Mohaugen, M. F. Muñoz, R. Siebenaller, E. Rowe, R. Selhorst, A. N. Giordano, A. R. Hight Walker, M. A. Susner, *ACS Nano* **2025**, *19*, 26377.

[138] E. Bousquet, M. Fava, Z. Romestan, F. Gómez-Ortiz, E. E. McCabe, A. H. Romero, *J Phys Condens Matter* **2025**, *37*, 163004.

[139] T. Wang, H. Sun, X. Li, L. Zhang, *Nano Lett.* **2024**, *24*, 4311.

[140] D. M. Juraschek, R. M. Geilhufe, H. Zhu, M. Basini, P. Baum, A. Baydin, S. Chaudhary, M. Fechner, B. Flebus, G. Grissonnanche, *Nat. Phys.* **2025**, *21*, 1532.

[141] S. Streib, *Phys. Rev. B* **2021**, *103*, L100409.

[142] Y. Tatsumi, T. Kaneko, R. Saito, *Phys. Rev. B* **2018**, *97*, 195444.

[143] S. Basak, A. Ptok, *Crystals* **2022**, *12*, 436.

[144] H. Zhu, J. Yi, M.-Y. Li, J. Xiao, L. Zhang, C.-W. Yang, R. A. Kaindl, L.-J. Li, Y. Wang, X. Zhang, *Science* **2018**, *359*, 579.

[145] L. Zhang, *Phys. Rev. Lett.* **2015**, *115*.

[146] W. Han, J. Wei, H. Wang, S. P. Lau, T. H. Ly, J. Zhao, *2D Mater.* **2025**, *12*, 032002.

[147] M. A. Husanu, D. G. Popescu, *Adv. Phys. Res.* **2025**, *4*, e00107.

[148] J.-G. Park, K.-X. Zhang, H. Cheong, J. H. Kim, C. A. Belvin, D. Hsieh, H. Ning, N. Gedik, *Rev. Mod. Phys.* **2026**, *98*, 025003.

[149] K. S. Burch, D. Mandrus, J.-G. Park, *Nature* **2018**, *563*, 47.

[150] N. Suzuki, H. Kamimura, *Solid State Commun.* **1972**, *11*, 1603.

[151] J.-U. Lee, S. Lee, J. H. Ryoo, S. Kang, T. Y. Kim, P. Kim, C.-H. Park, J.-G. Park, H. Cheong, *Nano Lett.* **2016**, *16*, 7433.

[152] M. Balkanski, M. Jouanne, M. Scagliotti, *Pure Appl. Chem.* **1987**, *59*, 1247.

[153] X. Wang, K. Du, Y. Y. Fredrik Liu, P. Hu, J. Zhang, Q. Zhang, M. H. S. Owen, X. Lu, C. K. Gan, P. Sengupta, C. Kloc, Q. Xiong, *2D Mater.* **2016**, *3*, 031009.

[154] S. Yan, C. Wang, Q. Xie, L. Chen, W. Wang, X. Ai, *Solid State Commun.* **2022**, *348–349*, 114764.

[155] A. Ghosh, M. Palit, S. Maity, V. Dwij, S. Rana, S. Datta, *Phys. Rev. B* **2021**, *103*, 064431.

[156] Q. Xie, S. Hu, C. Hu, Q. Sheng, L. Chen, J. Zheng, W. Wang, L. Ma, G. Cheng, *Appl. Phys. Lett.* **2023**, *122*, 161901.

[157] K. Panda, I. Kapon, D. Dumcenco, D. van der Marel, A. B. Kuzmenko, N. Bachar, *Phys. Rev. B* **2026**, *113*, 235124.

[158] A. Jain, S. P. Ong, G. Hautier, W. Chen, W. D. Richards, S. Dacek, S. Cholia, D. Gunter, D. Skinner, G. Ceder, K. A. Persson, *APL Mater.* **2013**, *1*, 011002.

[159] M. Amirabbasi, P. Kratzer, *Phys. Rev. B* **2023**, *107*, 024401.

[160] N. D. Mermin, H. Wagner, *Phys. Rev. Lett.* **1966**, *17*, 1133.

[161] J. M. Kosterlitz, D. J. Thouless, *J. Phys. C Solid State Phys.* **1973**, *6*, 1181.

[162] Q. Liu, L. Wang, Y. Fu, X. Zhang, L. Huang, H. Su, J. Lin, X. Chen, D. Yu, X. Cui, J.-W. Mei, J.-F. Dai, *Phys. Rev. B* **2021**, *103*, 235411.

[163] R. Rao, R. Selhorst, R. Siebenaller, A. N. Giordano, B. S. Conner, E. Rowe, M. A. Susner, *Adv. Phys. Res.* **2024**, *3*, 2300153.

[164] D. Vaclavkova, A. Delhomme, C. Faugeras, M. Potemski, A. Bogucki, J. Suffczyński, P. Kossacki, A. R. Wildes, B. Grémaud, A. Saúl, *2D Mater.* **2020**, *7*, 035030.

[165] Y.-J. Sun, Q.-H. Tan, X.-L. Liu, Y.-F. Gao, J. Zhang, *J. Phys. Chem. Lett.* **2019**, *10*, 3087.

[166] K. Kim, S. Y. Lim, J. Kim, J.-U. Lee, S. Lee, P. Kim, K. Park, S. Son, C.-H. Park, J.-G. Park, H. Cheong, *2D Mater.* **2019**, *6*, 041001.

[167] A. V. Peschanskii, T. Ya. Babuka, K. E. Glukhov, M. Makowska-Janusik, S. L. Gnatchenko, Yu. M. Vysochanskii, *Low Temp. Phys.* **2019**, *45*, 1082.

[168] A. R. Wildes, S. J. Kennedy, T. J. Hicks, *J. Phys. Condens. Matter* **1994**, *6*, L335.

[169] S. Y. Lim, K. Kim, S. Lee, J.-G. Park, H. Cheong, *Curr. Appl. Phys.* **2021**, *21*, 1.

[170] P. Liu, Z. Xu, H. Huang, J. Li, C. Feng, M. Huang, M. Zhu, Z. Wang, Z. Zhang, D. Hou, Y. Lu, B. Xiang, *J. Alloys Compd.* **2020**, *828*, 154432.

[171] C. Makimura, T. Sekine, Y. Tanokura, K. Kurosawa, *J. Phys. Condens. Matter* **1993**, *5*, 623.

[172] R. Rao, M. A. Susner, *Mater. Today Commun.* **2023**, *35*, 105840.

[173] A. Dziaugys, K. Kelley, J. A. Brehm, L. Tao, A. Puretzky, T. Feng, A. O’Hara, S. Neumayer, M. Chyasnavichyus, E. A. Eliseev, J. Banys, Y. Vysochanskii, F. Ye, B. C. Chakoumakos, M. A. Susner, M. A. McGuire, S. V. Kalinin, P. Ganesh, N. Balke, S. T. Pantelides, A. N. Morozovska, P. Maksymovych, *Nat. Commun.* **2020**, *11*, 3623.

[174] V. B. Cajipe, J. Ravez, V. Maisonneuve, A. Simon, C. Payen, R. Von Der Muhll, J. E. Fischer, *Ferroelectrics* **1996**, *185*, 135.

[175] Q. Huang, X. Ma, S. Pei, N. Zhang, H. Chen, C. Wei, J. Chen, J. Dai, C. Liu, M. Huang, G. Li, *Appl. Phys. Lett.* **2025**, *127*, 202901.

[176] B. Li, C. Ji, W. Yang, J. Wang, K. Yang, R. Xu, W. Liu, Z. Cai, J. Chen, H. Mao, *Proc. Natl. Acad. Sci.* **2018**, *115*, 1713.

[177] A. D. Chijioke, W. Nellis, A. Soldatov, I. F. Silvera, *J. Appl. Phys.* **2005**, *98*.

[178] H. K. Mao, J. Xu, P. M. Bell, *J. Geophys. Res. Solid Earth* **1986**, *91*, 4673.

[179] A. Jayaraman, *Rev. Mod. Phys.* **1983**, *55*, 65.

[180] C. R. S. Haines, M. J. Coak, A. R. Wildes, G. I. Lampronti, C. Liu, P. Nahai-Williamson, H. Hamidov, D. Daisenberger, S. S. Saxena, *Phys. Rev. Lett.* **2018**, *121*, 266801.

[181] M. J. Coak, D. M. Jarvis, H. Hamidov, A. R. Wildes, J. A. M. Paddison, C. Liu, C. R. S. Haines, N. T. Dang, S. E. Kichanov, B. N. Savenko, S. Lee, M. Kratochvílová, S. Klotz, T. C. Hansen, D. P. Kozlenko, J.-G. Park, S. S. Saxena, *Phys. Rev. X* **2021**, *11*, 011024.

[182] S. Das, S. Chaturvedi, D. Tripathy, S. Grover, R. Singh, D. V. S. Muthu, S. Sampath, U. V. Waghmare, A. K. Sood, *J. Phys. Chem. Solids* **2022**, *164*, 110607.

[183] Q. Huang, S. Pei, B. Li, H. Cheng, G. Li, M. Huang, *J. Phys. Chem. C* **2024**, *128*, 177.

[184] H. Zeng, T. Ye, P. Cheng, D. Yao, J. Ding, *Chin. Phys. B* **2022**, *31*, 056109.

[185] Y. Zheng, X. Jiang, X. Xue, J. Dai, Y. Feng, *Phys. Rev. B* **2019**, *100*, 174102.

[186] Y. Wang, J. Ying, Z. Zhou, J. Sun, T. Wen, Y. Zhou, N. Li, Q. Zhang, F. Han, Y. Xiao, P. Chow, W. Yang, V. V. Struzhkin, Y. Zhao, H. Mao, *Nat. Commun.* **2018**, *9*, 1914.

[187] B. Mallick, M. Palit, R. Jana, S. Das, A. Ghosh, J. Sunil, S. Maity, B. Das, T. Kundu, C. Narayana, *Phys. Rev. B* **2024**, *109*, 235417.

[188] P. Lemmens, G. Güntherodt, C. Gros, *Phys. Rep.* **2003**, *375*, 1.

[189] T. Sekine, M. Jouanne, C. Julien, M. Balkanski, *Phys. Rev. B* **1990**, *42*, 8382.

[190] Y. Wang, Z. Zhou, T. Wen, Y. Zhou, N. Li, F. Han, Y. Xiao, P. Chow, J. Sun, M. Pravica, A. L. Cornelius, W. Yang, Y. Zhao, *J. Am. Chem. Soc.* **2016**, *138*, 15751.

[191] D. Kozlenko, O. Lis, N. Dang, M. Coak, J.-G. Park, E. Lukin, S. Kichanov, N. Golosova, I. Y. Zel, B. Savenko, *Phys. Rev. Mater.* **2024**, *8*, 024402.

[192] H. Zhao, Z. Li, X. Wang, X. Sun, Z. Xu, D. Mai, C. Zhong, Y. Zhang, H. Wang, R. Dai, Z. Wang, Z. Qiao, Z. Zhang, *Phys. Rev. B* **2026**, *113*, 214454.

[193] N. C. Harms, H.-S. Kim, A. J. Clune, K. A. Smith, K. R. O’Neal, A. V. Haglund, D. G. Mandrus, Z. Liu, K. Haule, D. Vanderbilt, J. L. Musfeldt, *Npj Quantum Mater.* **2020**, *5*, 1.

[194] Y. Yan, D. Feng, J. Zhu, Q. Zhou, F. Tian, F. Li, D. Chao, *J. Phys. Chem. C* **2023**, *127*, 17186.

[195] T. Matsuoka, R. Rao, M. A. Susner, B. S. Conner, D. Zhang, D. Mandrus, *Phys. Rev. B* **2023**, *107*, 165125.

[196] S. Rosenblum, R. Merlin, *Phys. Rev. B* **1999**, *59*, 6317.

[197] S. Fang, Q. Li, Z. Li, Q. Dong, X. Jing, C. Li, H. Li, B. Liu, R. Liu, B. Liu, *Mater. Res. Lett.* **2023**, *11*, 134.

[198] N. C. Harms, T. Matsuoka, S. Samanta, A. J. Clune, K. A. Smith, A. V. Haglund, E. Feng, H. Cao, J. S. Smith, D. G. Mandrus, H.-S. Kim, Z. Liu, J. L. Musfeldt, *Npj 2D Mater. Appl.* **2022**, *6*, 40.

[199] X. Ma, Y. Wang, Y. Yin, B. Yue, J. Dai, J. Cheng, J. Ji, F. Jin, F. Hong, J.-T. Wang, Q. Zhang, X. Yu, *Sci. China Phys. Mech. Astron.* **2021**, *64*, 297011.

[200] A. Mukherjee, V. J. Santamaría-García, D. Wlodarczyk, A. K. Somakumar, P. Sybilski, R. Siebenaller, E. Rowe, S. Narayanan, M. A. Susner, L. M. Lozano-Sanchez, A. Suchocki, J. L. Palma, S. V. Boriskina, *Adv. Electron. Mater.* **2025**, *11*, 2500093.

[201] X. Zhang, L. Dai, H. Hu, J. Zhu, M. Hong, Z. Xu, J. Shao, Z. Mi, M. Yang, S. Xie, H. Luo, Y. Gao, T. Wang, M. Ren, H. Cheng, *ACS Omega* **2026**, *11*, 33191.

[202] M. Niu, H. Cheng, X. Li, J. Yu, X. Yang, Y. Gao, R. Liu, Y. Cao, K. He, X. Xie, Q. Shen, M. Lu, L. Wang, T. Yin, J. Yan, *Appl. Phys. Lett.* **2022**, *120*, 233104.

[203] Y. Li, Y. Liu, Y. Liu, Q. Zhang, N. Su, X. Liu, J. Sun, N. Xiao, H. Liu, Y. Li, *J. Mater. Sci.* **2023**, *58*, 16144.

[204] S. Shah, S. Choi, K. A. Smith, Y. Gu, B. Taylor, M. Cothrine, D. Mandrus, Z. Liu, H.-S. Kim, J. L. Musfeldt, *APL Mater.* **2025**, *13*, 071127.

[205] A. Grzechnik, V. B. Cajipe, C. Payen, P. F. McMillan, *Solid State Commun.* **1998**, *108*, 43.

[206] R. Rao, B. S. Conner, J. Jiang, R. Pachter, M. A. Susner, *J. Chem. Phys.* **2023**, *159*, 224706.

[207] S. Shah, P. Mohammadi, B. G. Singidas, K. A. Smith, Y. Gu, L. J. Langston, B. Taylor, R. P. Siebenaller, M. A. Susner, R. Rao, S.-W. Cheong, H. Kadobayashi, R. V. Sarmago, Z. Liu, T. Matsuoka, S. Singh, J. L. Musfeldt, *Npj 2D Mater. Appl.* **2026**, *10*, 40.

[208] K. Bu, T. Fu, Z. Du, X. Feng, D. Wang, Z. Li, S. Guo, Z. Sun, H. Luo, G. Liu, Y. Ding, T. Zhai, Q. Li, X. Lü, *Chem. Mater.* **2023**, *35*, 242.

[209] P. Guranich, V. Shusta, E. Gerzanich, A. Slivka, I. Kuritsa, O. Gomonnai, *J. Phys. Conf. Ser.* **2007**, *79*, 012009.

[210] X. Yao, Y. Bai, C. Jin, X. Zhang, Q. Zheng, Z. Xu, L. Chen, S. Wang, Y. Liu, J. Wang, J. Zhu, *Nat. Commun.* **2023**, *14*, 4301.

[211] Z. Zhou, J.-J. Zhang, G. F. Turner, S. A. Moggach, Y. Lekina, S. Morris, S. Wang, Y. Hu, Q. Li, J. Xue, Z. Feng, Q. Yan, Y. Weng, B. Xu, Y. Fang, Z. X. Shen, L. Fang, S. Dong, L. You, *Appl. Phys. Rev.* **2024**, *11*, 011414.

[212] Y. Zhang, B. Lei, Y. Li, Y. Li, Q. Liu, R. Wu, X. Cao, R. Xi, F. Jiang, Q. Zhuang, H. Hong, Z. Liu, J. Ying, X. Chen, *J. Am. Chem. Soc.* **2026**, *148*, 28965.

[213] L. G. P. Martins, M. J. S. Matos, A. R. Paschoal, P. T. C. Freire, N. F. Andrade, A. L. Aguiar, J. Kong, B. R. A. Neves, A. B. de Oliveira, M. S. C. Mazzoni, A. G. S. Filho, L. G. Cançado, *Nat. Commun.* **2017**, *8*, 96.

[214] M. Hong, L. Dai, H. Hu, C. Li, K. Liu, *J. Chem. Phys.* **2025**, *162*, 104501.

[215] M. Hong, L. Dai, H. Hu, C. Li, *Phys. Rev. B* **2024**, *110*, 144103.

[216] U. Fano, *Phys. Rev.* **1961**, *124*, 1866.

[217] N. Pistawala, A. Kumar, D. Negi, D. Rout, L. Harnagea, S. Saha, S. Singh, *2D Mater.* **2024**, *11*, 025035.

[218] S. Y. Kim, T. Y. Kim, L. J. Sandilands, S. Sinn, M.-C. Lee, J. Son, S. Lee, K.-Y. Choi, W. Kim, B.-G. Park, C. Jeon, H.-D. Kim, C.-H. Park, J.-G. Park, S. J. Moon, T. W. Noh, *Phys. Rev. Lett.* **2018**, *120*, 136402.

[219] D. Negi, S. Badola, S. Paul, N. Pistawala, L. Harnagea, S. Saha, *Phys. Rev. B* **2024**, *110*, 094434.

[220] S. Kang, K. Kim, B. H. Kim, J. Kim, K. I. Sim, J.-U. Lee, S. Lee, K. Park, S. Yun, T. Kim, *Nature* **2020**, *583*, 785.

[221] W. He, Y. Shen, K. Wohlfeld, J. Sears, J. Li, J. Pelliciari, M. Walicki, S. Johnston, E. Baldini, V. Bisogni, M. Mitrano, M. P. M. Dean, *Nat. Commun.* **2024**, *15*, 3496.

[222] L. Schué, N. Pistawala, H. Elnaggar, Y. Klein, C. Bellin, J. Biscaras, F. Sirotti, Y. Lassailly, F. Cadiz, L. Harnagea, A. Shukla, *Phys. Rev. Lett.* **2026**, *136*, 236401.

[223] D. Jana, P. Kapuscinski, I. Mohelsky, D. Vaclavkova, I. Breslavetz, M. Orlita, C. Faugeras, M. Potemski, *Phys. Rev. B* **2023**, *108*, 115149.

[224] D. Jana, S. Acharya, M. Orlita, C. Faugeras, D. Pashov, M. van Schilfgaarde, M. Potemski, M. Koperski, *Adv. Sci.* **2026**, *13*, e05834.

[225] K. Hwangbo, Q. Zhang, Q. Jiang, Y. Wang, J. Fonseca, C. Wang, G. M. Diederich, D. R. Gamelin, D. Xiao, J.-H. Chu, W. Yao, X. Xu, *Nat. Nanotechnol.* **2021**, *16*, 655.

[226] E. Ergeçen, B. Ilyas, D. Mao, H. C. Po, M. B. Yilmaz, J. Kim, J.-G. Park, T. Senthil, N. Gedik, *Nat. Commun.* **2022**, *13*, 98.

[227] R. T. Williams, K. S. Song, *J. Phys. Chem. Solids* **1990**, *51*, 679.

[228] S. Li, J. Luo, J. Liu, J. Tang, *J. Phys. Chem. Lett.* **2019**, *10*, 1999.

[229] K. Huang, A. Rhys, *Proc. R. Soc. Lond. Math. Phys. Sci.* **1950**, *204*, 406.

[230] A. M. Stoneham, *Philos. Mag. J. Theor. Exp. Appl. Phys.* **1977**, *36*, 983.

[231] Y. Yan, J. Tu, J. Liu, J. Wang, X. Yan, J. Tian, Z. Liu, *Adv. Funct. Mater.* **2026**, *36*, e28961.

[232] Y. Zhang, F. Wang, X. Feng, Z. Zhang, K. Liu, F. Xia, W. Liang, X. Hu, Y. Ma, H. Li, G. Xing, T. Zhai, *Adv. Funct. Mater.* **2022**, *32*, 2205757.

[233] H. Zhou, J. Zhou, S. Wang, P. Li, Q. Li, J. Xue, Z. Zhou, R. Wang, Y. Yu, Y. Weng, F. Zheng, Z. Li, S. Ju, L. Fang, L. You, *APL Mater.* **2022**, *10*, 061111.

[234] P. Fleury, R. Loudon, *Phys. Rev.* **1968**, *166*, 514.

[235] T. T. Mai, K. F. Garrity, A. McCreary, J. Argo, J. R. Simpson, V. Doan-Nguyen, R. V. Aguilar, A. R. H. Walker, *Sci. Adv.* **2021**, *7*, eabj3106.

[236] D. Jana, D. Vaclavkova, I. Mohelsky, P. Kapuscinski, C. W. Cho, I. Breslavetz, M. Białek, J.-P. Ansermet, B. A. Piot, M. Orlita, C. Faugeras, M. Potemski, *Sci. Rep.* **2024**, *14*, 17502.

[237] A. R. Wildes, B. Roessli, B. Lebech, K. W. Godfrey, *J. Phys. Condens. Matter* **1998**, *10*, 6417.

[238] W. Na, P. Park, S. Oh, J. Kim, A. Scheie, D. A. Tennant, H. C. Lee, J.-G. Park, H. Cheong, *ACS Nano* **2024**, *18*, 20482.

[239] J. J. Abraham, Y. Guo, Y. Shemerliuk, S. Selter, S. Aswartham, K. K. Bestha, L. T. Corredor, A. U. B. Wolter, O. Kataeva, L. Rogić, N. Somun, D. Pelc, O. Janson, J. van den Brink, B. Büchner, V. Kataev, A. Alfonsov, *Adv. Funct. Mater.* **2026**, *36*, e11057.

[240] S. Liu, A. G. Del Águila, D. Bhowmick, C. K. Gan, T. T. H. Do, M. Prosnikov, D. Sedmidubský, Z. Sofer, P. C. Christianen, P. Sengupta, *Phys. Rev. Lett.* **2021**, *127*, 097401.

[241] A. Pawbake, T. Pelini, A. Delhomme, D. Romanin, D. Vaclavkova, G. Martinez, M. Calandra, M.-A. Measson, M. Veis, M. Potemski, M. Orlita, C. Faugeras, *ACS Nano* **2022**, *16*, 12656.

[242] J. Luo, S. Li, Z. Ye, R. Xu, H. Yan, J. Zhang, G. Ye, L. Chen, D. Hu, X. Teng, *Nano Lett.* **2023**, *23*, 2023.

[243] J. Cui, E. V. Boström, M. Ozerov, F. Wu, Q. Jiang, J.-H. Chu, C. Li, F. Liu, X. Xu, A. Rubio, Q. Zhang, *Nat. Commun.* **2023**, *14*, 3396.

[244] D. Jana, D. Vaclavkova, R. K. Ulaganathan, R. Sankar, M. Orlita, C. Faugeras, M. Koperski, M. E. Zhitomirsky, M. Potemski, *Phys. Rev. B* **2025**, *112*, 165427.

[245] Y. Peng, Y. Ge, Z. Wang, K. Wang, K. Du, X. Wang, Y. Yang, *Magnon-mediated Radiation and Phonon-driven Quenching of Excitons in a Layered Semiconductor*, arXiv, **2026.**

[246] S. L. Gnatchenko, I. S. Kachur, V. G. Piryatinskaya, Yu. M. Vysochanskii, M. I. Gurzan, *Low Temp. Phys.* **2011**, *37*, 144.

[247] R. Oliva, E. Ritov, F. Horani, I. Etxebarria, A. K. Budniak, Y. Amouyal, E. Lifshitz, M. Guennou, *Phys. Rev. B* **2023**, *107*, 104415.

[248] O. Poizat, F. Fillaux, C. Sourisseau, *J. Solid State Chem.* **1988**, *72*, 283.

[249] O. Poizat, C. Sourisseau, *J. Solid State Chem.* **1985**, *59*, 371.

[250] Y. Mathey, R. Clement, J. P. Audiere, O. Poizat, C. Sourisseau, *Solid State Ion.* **1983**, *9–10*, 459.

[251] W. N. Cheng, R. Duan, M. Niu, X. Han, S. Huang, Y. Liang, J. Zhao, Z. Liu, J. Qiao, X. Zhao, *Nano Lett.* **2025**, *25*, 6244.

[252] D. Kumar, R. K. Ulaganathan, R. Kalaivanan, R. Sankar, M.-J. Seong, K.-Y. Choi, *Phys. Rev. Mater.* **2025**, *9*, 114002.

[253] D. Kumar, J. Khatua, N. T. Hoang, Y. Sim, R. K. Ulaganathan, R. Kalaivanan, R. Sankar, M.-J. Seong, K.-Y. Choi, *Npj 2D Mater. Appl.* **2025**, *9*, 87.

[254] K. Li, M. Yan, Y. Jin, Y. Jin, Y. Guo, E. Voloshina, Y. Dedkov, *J. Phys. Chem. Lett.* **2022**, *14*, 57.

[255] S. Selter, Y. Shemerliuk, M.-I. Sturza, A. U. B. Wolter, B. Büchner, S. Aswartham, *Phys. Rev. Mater.* **2021**, *5*, 073401.

[256] R. R. Rao, A. K. Raychaudhuri, *J. Phys. Chem. Solids* **1992**, *53*, 949.

[257] S. Lee, J. Park, Y. Choi, K. Raju, W.-T. Chen, R. Sankar, K.-Y. Choi, *Phys. Rev. B* **2021**, *104*, 174412.

[258] C. T. Trinh, N. Liu, R. Basnet, D. Upreti, R. Karkee, V. Chandrasekaran, A. C. Jones, M. T. Pettes, T. T. Mai, M. A. Susner, J. Hu, R. Rao, H. Htoon, *Adv. Sci.* **2026**, *13*, e17378.

[259] R. Basnet, D. Upreti, T. Patel, S. Karki Chhetri, G. Acharya, M. R. U. Nabi, M. M. Sharma, J. Sakon, M. Mortazavi, J. Hu, *Phys. Rev. B* **2024**, *109*, 184405.

[260] M. Cheng, Y.-S. Lee, A. K. Iyer, D. G. Chica, E. K. Qian, M. A. Shehzad, R. dos Reis, M. G. Kanatzidis, V. P. Dravid, *Inorg. Chem.* **2021**, *60*, 17268.

[261] M. Cheng, A. K. Iyer, X. Zhou, A. Tyner, Y. Liu, M. A. Shehzad, P. Goswami, D. Y. Chung, M. G. Kanatzidis, V. P. Dravid, *Inorg. Chem.* **2022**, *61*, 13719.

[262] M. Cheng, A. K. Iyer, A. P. Douvalis, S. M. Ribet, M. G. Kanatzidis, V. P. Dravid, *Chem. Mater.* **2023**, *35*, 1458.

[263] F. Wang, N. Mathur, A. N. Janes, H. Sheng, P. He, X. Zheng, P. Yu, A. J. DeRuiter, J. R. Schmidt, J. He, S. Jin, *Sci. Adv.* **2021**, *7*, eabj4086.

[264] T. Ying, T. Yu, Y. Qi, X. Chen, H. Hosono, *Adv. Sci.* **2022**, *9*, 2203219.

[265] H. Que, B. Li, L. Sun, P. Zhang, H. Jiang, X. Wang, K. Si, B. Gao, Q. He, Y. Jia, *Nat. Synth.* **2025**, *4*, 582.

[266] Yu. Vysochanskii, V. Stephanovich, V. Mytrovcij, O. Mykajlo, R. Yevych, M. Gurzan, *Ferroelectrics* **2002**, *267*, 397.

[267] Yu. Vysochanskii, R. Yevych, L. Beley, V. Stephanovich, V. Mytrovcij, O. Mykajlo, A. Molnar, M. Gurzan, *Ferroelectrics* **2003**, *284*, 161.

[268] A. Dziaugys, J. Banys, J. Macutkevic, R. Sobiestianskas, Y. Vysochanskii, *Phys. Status Solidi A* **2010**, *207*, 1960.

[269] B. L. Chittari, Y. Park, D. Lee, M. Han, A. H. MacDonald, E. Hwang, J. Jung, *Phys. Rev. B* **2016**, *94*, 184428.

[270] R. Samal, G. Sanyal, B. Chakraborty, C. S. Rout, *J. Mater. Chem. A* **2021**, *9*, 2560.

[271] H. Xiang, B. Xu, Y. Xia, J. Yin, Z. Liu, *RSC Adv.* **2016**, *6*, 89901.

[272] J. F. Nye, *Physical Properties of Crystals: Their Representation by Tensors and Matrices*, Oxford University Press, Oxford, New York, **1985**.

[273] M. A. Susner, A. Belianinov, A. Borisevich, Q. He, M. Chyasnavichyus, H. Demir, D. S. Sholl, P. Ganesh, D. L. Abernathy, M. A. McGuire, P. Maksymovych, *ACS Nano* **2015**, *9*, 12365.

[274] R. Selhorst, S. Lough, J. Jiang, B. S. Conner, J. T. Goldstein, A. N. Giordano, E. Rowe, M. Ishigami, R. Pachter, M. A. Susner, R. Rao, *Chem. Mater.* **2024**, *36*, 7822.

[275] B. Tang, W. Zhong, H. Zhang, Z. Zhang, X. Wang, B. Yue, T. Shi, X. Yu, H. Long, F. Hong, *Adv. Opt. Mater.* **2025**, *13*, 2500164.

[276] Y. Dedkov, E. Voloshina, *Small Sci.* **2025**, *5*, 2500307.

[277] A. E. Islam, M. A. Susner, J. Carpena-Núñez, T. C. Back, R. Rao, J. Jiang, R. Pachter, S. A. Tenney, J. J. Boeckl, B. Maruyama, *Carbon* **2020**, *166*, 446.

[278] R. Selhorst, Z. Yu, D. Moore, J. Jiang, M. A. Susner, N. R. Glavin, R. Pachter, M. Terrones, B. Maruyama, R. Rao, *ACS Nano* **2023**.

[279] Z. Li, F. Chen, *Appl. Phys. Rev.* **2017**, *4*.

[280] Z. Lin, B. R. Carvalho, E. Kahn, R. Lv, R. Rao, H. Terrones, M. E. Pimenta, M. Terrones, *2D Mater.* **2016**, *3*, 022002.

[281] E. Voloshina, Y. Dedkov, In *Reference Module in Chemistry, Molecular Sciences and Chemical Engineering*, Elsevier, **2026**.

[282] H. Xu, S. Wang, J. Ouyang, X. He, H. Chen, Y. Li, Y. Liu, R. Chen, J. Yang, *Sci. Rep.* **2019**, *9*, 15219.

[283] A. V. Gomonnai, Y. M. Azhniuk, Y. M. Vysochanskii, A. A. Kikineshi, M. Kis-Varga, L. Daroczy, I. P. Prits, I. M. Voynarovych, *J. Phys. Condens. Matter* **2003**, *15*, 6381.

[284] V. V. Poborchii, A. V. Kolobov, J. Caro, V. V. Zhuravlev, K. Tanaka, *Chem. Phys. Lett.* **1997**, *280*, 17.

[285] K. Nagata, K. Ishibashi, Y. Miyamoto, *Jpn. J. Appl. Phys.* **1981**, *20*, 463.

[286] A. Mushtaq, L. Clink, M. Y. Noor, C. Kuz, E. DeAngelis, R. Siebenaller, A. Fisher, D. Verma, R. C. Myers, B. S. Conner, M. A. Susner, E. Chowdhury, *J. Phys. Chem. Lett.* **2022**, *13*, 10513.

[287] X. Zhao, X. Yin, D. Liu, C. Huo, G.-Z. Dong, S. Chen, Z.-B. Liu, X.-Q. Yan, J.-G. Tian, *J. Phys. Chem. C* **2022**, *126*, 6837.

[288] T. Beechem, S. Graham, S. P. Kearney, L. M. Phinney, J. R. Serrano, *Rev. Sci. Instrum.* **2007**, *78*, 061301.

[289] C. Meng, P. Das, X. Shi, Q. Fu, K. Müllen, Z.-S. Wu, *Small Sci.* **2021**, *1*, 2000076.

[290] R. Rao, A. E. Islam, P. M. Campbell, E. M. Vogel, B. Maruyama, *2D Mater.* **2017**, *4*, 025058.

[291] B. Chakraborty, A. Bera, D. V. S. Muthu, S. Bhowmick, U. V. Waghmare, A. K. Sood, *Phys. Rev. B* **2012**, *85*, 161403(R).

[292] S. Pisana, M. Lazzeri, C. Casiraghi, K. S. Novoselov, A. K. Geim, A. C. Ferrari, F. Mauri, *Nat Mater* **2007**, *6*, 198.

[293] J.-L. Yang, H.-J. Wang, X.-G. Zhang, G. Lin, H. Liu, J.-Y. Wang, J. Hu, Y. Zhang, X. Qi, W. Cai, Y. Yang, H. Zhang, J.-F. Li, *ACS Nano* **2025**, *19*, 25170.

[294] A. K. Geim, I. V. Grigorieva, *Nature* **2013**, *499*, 419.

[295] C. Gong, X. Zhang, *Science* **2019**, *363*, eaav4450.

[296] C. H. Lui, Z. Ye, C. Ji, K.-C. Chiu, C.-T. Chou, T. I. Andersen, C. Means-Shively, H. Anderson, J.-M. Wu, T. Kidd, Y.-H. Lee, R. He, *Phys. Rev. B* **2015**, *91*, 165403.

[297] L. Ding, M. S. Ukhtary, M. Chubarov, T. H. Choudhury, F. Zhang, R. Yang, A. Zhang, J. A. Fan, M. Terrones, J. M. Redwing, T. Yang, M. Li, R. Saito, S. Huang, *IEEE Trans. Electron Devices* **2018**, *65*, 4059.

[298] C. Jin, J. Kim, J. Suh, Z. Shi, B. Chen, X. Fan, M. Kam, K. Watanabe, T. Taniguchi, S. Tongay, A. Zettl, J. Wu, F. Wang, *Nat. Phys.* **2017**, *13*, 127.

[299] Y. Sun, N. Guo, Y. Liu, X. Yao, X. Zhang, *Int. J. Quantum Chem.* **2025**, *125*, e70074.

[300] T. Xie, Q. Wang, H. Zhang, K. Acharya, J. Chen, C. Liu, Z. Song, S. A. Deitemyer, H. S. Arachchige, Q. Tan, *Nat. Nanotechnol.* **2026**, *21*, 366.

[301] S. Liang, Y. Ma, B. Xin, S. Siddique, C. Fox, O. Popova, S. M. Neumayer, P. Maksymovych, M. L. Chin, Y. Wang, *Nat. Electron.* **2026**, 1.

[302] N. Balke, S. M. Neumayer, J. A. Brehm, M. A. Susner, B. J. Rodriguez, S. Jesse, S. V. Kalinin, S. T. Pantelides, M. A. McGuire, P. Maksymovych, *ACS Appl. Mater. Interfaces* **2018**, *10*, 27188.

[303] C.-H. Ho, T. M. Herninda, L.-C. Chang, Y.-S. Hsu, C.-E. Hsu, A. M. Ummah, S.-J. Cheng, H.-C. Hsueh, *JACS Au* **2026**.

[304] Y. Li, D. K. J. Lee, P. Cai, Z. Zhang, P. Gorai, P. Canepa, *Sci. Data* **2024**, *11*, 105.

[305] G. Li, Y. Gao, D. Xie, L. Zhu, D. Shi, S. Zeng, W. Zhan, J. Chen, H. Shang, *Sci. Data* **2025**, *12*, 373.

[306] A. Taghizadeh, U. Leffers, T. G. Pedersen, K. S. Thygesen, *Nat. Commun.* **2020**, *11*, 3011.

[307] Q. Liang, S. Dwaraknath, K. A. Persson, *Sci. Data* **2019**, *6*, 135.

[308] L. Bastonero, N. Marzari, *Npj Comput. Mater.* **2024**, *10*, 55.